\pdfoutput=1
\documentclass[11pt]{article}
\usepackage{graphicx}
\usepackage{amssymb}
\usepackage{commath}
\usepackage{cancel}
\usepackage{amsmath}
\usepackage{xcolor}
\usepackage{tikz}
\usetikzlibrary{decorations.markings,decorations.pathmorphing}
\usepackage[export]{adjustbox}
\usepackage{subcaption}
\usepackage{slashed}
\usepackage{mathtools}
\usepackage{microtype}
\usepackage[colorlinks=true,citecolor=blue,linkcolor=blue,urlcolor=blue]{hyperref}
\newcommand{\beqa}{\begin{eqnarray}}
\newcommand{\eeqa}{\end{eqnarray}}
\usepackage[a4paper,top=22mm,bottom=23mm,left=22mm,right=22mm]{geometry}
\usepackage{titlesec}
\renewcommand{\arraystretch}{1.18}
\allowdisplaybreaks[2]

\titlespacing*{\section}{0pt}{13pt plus 3pt minus 2pt}{5.5pt plus 1.5pt}
\titlespacing*{\subsection}{0pt}{9.5pt plus 2pt minus 1.5pt}{4pt plus 1pt}
\titlespacing*{\paragraph}{0pt}{5pt plus 1pt}{0.6em}
\titleformat{\section}{\normalfont\large\bfseries}{\thesection}{0.6em}{}
\titleformat{\subsection}{\normalfont\normalsize\bfseries}{\thesubsection}{0.55em}{}

\makeatletter
\g@addto@macro\normalsize{%
  \setlength\abovedisplayskip{7pt plus 2pt minus 1.5pt}%
  \setlength\belowdisplayskip{7pt plus 2pt minus 1.5pt}%
  \setlength\abovedisplayshortskip{3.2pt plus 1pt}%
  \setlength\belowdisplayshortskip{4.5pt plus 1pt}%
}
\makeatother
\renewenvironment{thebibliography}[1]{%
  \begin{oldthebibliography}{#1}%
    \small
    \setlength{\itemsep}{2.2pt plus 0.5pt}%
    \setlength{\parskip}{0pt}%
}{\end{oldthebibliography}}

\def\slashed{\ds}

\def\ds#1{#1\kern-1ex\hbox{/}}
\def\dsh{h\kern-1.2ex /}

\newcommand{\bea}{\begin{eqnarray}}
\newcommand{\eea}{\end{eqnarray}}

\def\beq{\begin{equation}}
\def\eeq{\end{equation}}

\def\beqn{\begin{eqnarray}}
\def\eeqn{\end{eqnarray}}
\def\ba{\begin{eqnarray}}
\def\ea{\end{eqnarray}}

\newcommand{\kbf}{\mathbf{k}}

\DeclareMathOperator{\Tr}{Tr}

\title{\bfseries Radiative Axion Decay in Strongly Magnetized Neutron Stars at Finite Density and Temperature}
\author{Claudio Corian\`o$^{1,2,3}$\thanks{\texttt{claudio.coriano@unisalento.it}}\hspace{0.45em} and Leonardo Torcellini$^{1,2}$\\[0.6em]
{\small $^1$Dipartimento di Matematica e Fisica, Universit\`a del Salento,}\\
{\small Via Arnesano, 73100 Lecce, Italy}\\[0.2em]
{\small $^2$INFN Sezione di Lecce, Via Arnesano, 73100 Lecce, Italy}\\[0.2em]
{\small $^3$CNR--Nanotec, Institute of Nanotechnology, 73100 Lecce, Italy}}
\date{}

\begin{document}
\maketitle
\thispagestyle{empty}

\begin{abstract}
We compute the radiative decay $\chi\to\gamma\gamma$ of axions and
axion-like particles (ALPs) in strongly magnetized neutron stars at finite
temperature and chemical potential, combining the local Wess--Zumino vertex
and massive electron triangle coherently on physical photon dispersion
surfaces.  Two magnetized regimes are evaluated quantitatively within a
real-time framework (with zero-field thermal limits as normalization checks
and a formal $E\parallel B$ extension deferred to an appendix).  First, for a
massive ALP at rest with collinear photons in a degenerate magnetized gas
($T=0$), the density correction reduces to a finite Landau-orbital sum; in the
soft limit, the unpaired lowest Landau level blocks a fraction $v_{F,0}$ of
the vacuum anomaly, explaining the $98\%$ cancellation at $\mu_e = 5m_e$,
while neglected photon-vacuum derivatives shift the rate by only
$2\times 10^{-7}$.  Second, for a boosted ultralight ALP ($m_\chi \ll m_e$) in
a supercritical field ($B \sim 10^{14}\text{--}10^{15}\,\mathrm{G}$), we
compute tree-level, one-loop (1PI), and virtual-photon-mixing (1PR) widths
using Tsai vacuum polarization, Schwinger mixing, and finite-$T,\mu_e$
lowest-Landau-level (LLL) plasma responses.  Leading 1PR widths scale universally as
$(g_{\chi\gamma\gamma}^{\mathrm{eff}})^2$, whereas a shift-symmetric
photophobic coupling ($\rho=-1$) is dynamically screened.  Broken charge
conjugation opens a nondissipative, purely imaginary pure-LLL O+O channel in
Compton-opaque dense layers ($\tau_T \gg 1$, acting as local heating).  In the
thin vacuum magnetosphere, flat-space decay probabilities remain small
($P_{\gamma\gamma} \lesssim 2\times 10^{-13}$ at
$g_{\chi\gamma\gamma}^{\mathrm{eff}} = 5\times 10^{-11}\,\mathrm{GeV}^{-1}$,
with GR redshift factors up to $\sim 2\text{--}4\times$), giving sub-MeV fluxes
far below X-ray and gamma-ray limits.
\end{abstract}

\vspace{0.5em}

\newpage

\section{Introduction}
\label{sec:introduction}

Axions and axion-like particles (ALPs) provide a common language for several open questions in particle physics, astrophysics, and cosmology. The QCD axion arises from the Peccei--Quinn mechanism and dynamically relaxes the strong CP phase \cite{PecceiQuinn1977,Weinberg1978,Wilczek1978}. More general ALPs occur as pseudo-Nambu--Goldstone modes in ultraviolet completions, string compactifications, and extensions of the Standard Model containing anomalous Abelian gauge factors. Their small masses and suppressed interactions also make them well-motivated dark-matter candidates and sensitive probes of stellar interiors, compact objects, and the early Universe \cite{Preskill1983,AbbottSikivie1983,DineFischler1983,Marsh2016}.

A defining low-energy interaction is the coupling of a pseudoscalar field $\chi$ to a gauge-field topological density \cite{Wilczek1987}. For electromagnetism it may be written as
\begin{equation}
 \mathcal L_{\chi\gamma\gamma}=\frac{1}{4}g_{\chi\gamma\gamma}\,
 \chi F_{\mu\nu}\widetilde F^{\mu\nu},
 \qquad
 \widetilde F^{\mu\nu}=\frac{1}{2}\epsilon^{\mu\nu\rho\sigma}F_{\rho\sigma}.
 \label{eq:effective-alp-photon}
\end{equation}
Throughout this paper we use the metric $g^{\mu\nu}=\mathrm{diag}(1,-1,-1,-1)$
and the Levi-Civita convention $\epsilon^{0123}=+1$.  In a microscopic description this operator is tied to the anomalous axial Ward identity. If the fermions in the loop are massive, the anomaly term is accompanied by a pseudoscalar density,
\begin{equation}
 \partial_\mu J_5^\mu
 = -\frac{e^2}{8\pi^2}\,C_{\gamma}\,F_{\mu\nu}\widetilde F^{\mu\nu}
 + 2 i m\,\bar\psi\gamma_5\psi,
 \label{prima}
\end{equation}
where $C_\gamma$ collects charge and multiplicity factors (with $C_\gamma = Q_e^2 = 1$ for a single Dirac electron). The anomaly coefficient is protected by the Adler--Bardeen theorem \cite{Adler:1969er}, whereas the mass-dependent triangle form factor retains nontrivial kinematic information. The physical two-photon amplitude can therefore contain both a local anomalous term and a dispersive massive contribution.

The vacuum decay $\chi\to\gamma\gamma$ is well known, and its finite-temperature
and finite-density triangle corrections were analyzed in
Ref.~\cite{GuptaNayak1997}.  A surrounding medium
changes the loop amplitude. A heat bath selects a preferred four-velocity,
while a nonzero chemical potential produces unequal particle and antiparticle
occupation numbers.  An external magnetic field introduces the additional
scale $|q_fB|$, resolves the charged fermions into Landau levels, and makes the
amplitude dependent on the photon directions and polarizations relative to
$\mathbf B$.  A homogeneous electric field is more radical: it performs work
on charged particles and produces pairs, so a constant field extending for an
infinite time cannot be described by a stationary grand-canonical ensemble.
Thermal weights, Pauli blocking, Landau quantization, and background-induced
pair production must therefore be organized within one real-time framework.

The purpose of this work is to evaluate controlled magnetized extensions
directly at the level of the fermion triangle within one real-time framework.
We use the real-time finite-temperature propagator and decompose each internal
line into causal and statistical parts.  At $B=0$ this recovers the vacuum term
plus on-shell medium insertions (used in Secs.~\ref{sec: finite density contributions}--\ref{sec:finite-temperature-density-correction}
as zero-field normalization benchmarks consistent with Ref.~\cite{GuptaNayak1997}).
At $B\neq0$ the same separation applies level by level with the Ritus/Landau
structure \cite{Ritus1972} (while the non-equilibrium initial-value extension
to a simultaneous electric field $E\parallel B$, which is not evaluated
numerically here, is collected separately in Appendix~\ref{sec:appendix-EB}).
This organization separates three effects that should not be conflated: the
local anomaly, the dispersive background-field triangle, and the statistical
population of the available fermion states.  Our new quantitative results
consist of two complementary microscopic evaluations.  First, in
Sec.~\ref{sec:collinear-benchmark}, for a massive ALP at rest in a degenerate
magnetized electron gas at $T = 0$, we evaluate the collinear differential rate
into circular transverse modes with several occupied Landau orbitals and the
final photons placed on the dispersion surfaces of that same gas, together with
an analytic explanation of the strong vacuum--medium cancellation and a
quantitative derivative-expansion error budget.  Second, in
Sec.~\ref{sec:ns-ultralight-decay}, for a boosted ultralight ALP
($m_\chi \ll m_e$) traversing a strongly magnetized neutron star
($B \sim 10^{14}\text{--}10^{15}\,\mathrm{G}$), we evaluate the
polarization-resolved decay $\chi\to\gamma\gamma$ explicitly at tree level,
one-loop 1PI, and one-loop 1PR---retaining all-orders QED vacuum polarization,
finite-density and finite-temperature LLL plasma dispersion, converged
finite-$b$ Ritus sums, Pauli-blocking unscreening, the $C$-breaking pure-LLL
O+O channel, and 1PI+1PR unification---and translate the local rates into
opaque crustal deposition, vacuum dipole probabilities, and absolute photon
fluxes compared against X-ray and gamma-ray limits.  Sections~\ref{sec:neutron-star-realization},
\ref{sec:compact-object-emission}, \ref{sec:ultralight-anomalous-abelian}, and
\ref{sec:astrophysical-impact} place these calculations within the broader
neutron-star transport framework (with Sec.~\ref{sec:astrophysical-impact}
using vacuum widths and illustrative radial profiles as scale diagnostics for
heavier MeV-scale ALPs).

Our main model motivation is the axi-Higgs, a physical CP-odd scalar appearing in anomalous $U(1)$ extensions of the Standard Model. In this setting the two-photon amplitude receives both a Wess--Zumino contribution fixed by anomaly cancellation and a massive fermion-loop contribution determined by the pseudoscalar Yukawa couplings. Nevertheless, the derivation is deliberately expressed in a form that can be transferred to the QCD axion or to a generic ALP after replacing the relevant charges, multiplicities, and effective couplings.

\subsection{Previous work and the open three-point problem}
\label{subsec:previous-work-open-problem}

Several complementary approaches have established important parts of the
problem, but they do not yet provide the polarization-resolved decay of a
massive ALP into the physical photon modes of a magnetized plasma at arbitrary
$T$, $\mu$, and Landau-level occupation.  The fermion triangle in a constant
electromagnetic background was evaluated with world-line methods, which are
well suited to retaining the background to all orders, in
Ref.~\cite{HaackSchmidt1999}; that analysis also developed a
finite-temperature extension and identified nontrivial analytic-continuation
terms, but did not produce a finite-density, polarization-resolved decay rate
with the external photons placed on their magnetized-plasma dispersion
surfaces.  The off-shell pseudoscalar--two-photon interaction in a general
external electromagnetic field and the resulting field catalysis of the
radiative decay were studied in Ref.~\cite{Mikheev1999}, which is an essential
background-field result but does not include a populated medium or its photon
normal modes.

The medium contribution to pseudoscalar--photon mixing was formulated in
terms of the axial polarization tensor, with an explicit check of the
electromagnetic Ward identity, in Ref.~\cite{Ganguly2006}, and a field- and
plasma-induced effective pseudoscalar--photon coupling was subsequently used to
calculate a two-photon probability for a familon in
Ref.~\cite{MikheevNarynskaya2006}.  Their explicit diphoton result
assumes
\begin{equation}
 |eB|\gg\mu_e^2\gg T^2,m_e^2,
 \qquad 2\mu_e>\omega_\chi\gg T,
 \label{eq:MN-domain}
\end{equation}
so that the electrons occupy the lowest Landau level, the familon is treated
as massless, the effective coupling becomes momentum independent, and only
one photon-polarization channel is kinematically available.  In particular,
the local three-point interaction is reconstructed from a two-point
pseudoscalar--photon transition only after taking this constant-coupling
limit.  The full axial-vector--vector--vector (AVV) three-point function away
from this limit remains a distinct object.

On the propagation side, the retarded photon self-energy $\Pi_R^{\mu\nu}$ in a
magnetized plasma was derived with real-time finite-temperature field theory
and diagonalized in its long-wavelength form to determine the anisotropic
normal modes in classical, degenerate, and relativistic regimes in
Ref.~\cite{BrahmaSchutz2024} (complementing earlier magnetized-atmosphere and
vacuum-resonance analyses \cite{LaiHo2002,LaiHo2003}).  That calculation supplies the
two-point response needed for the final photon states; it does not calculate
the AVV decay vertex or the direct diphoton width.  Modern neutron-star
applications require this plasma response to be supplemented by the QED
vacuum-polarization contribution in the external field.  The complete
retarded tensor entering the mode equation is therefore
\begin{equation}
 \Pi_R^{\mu\nu}(p;B,T,\mu_e)
 =\Pi_{R,\mathrm{vac}}^{\mu\nu}(p;B)
 +\Pi_{R,\mathrm{med}}^{\mu\nu}(p;B,T,\mu_e),
 \label{eq:vacuum-medium-photon-self-energy}
\end{equation}
where the first term denotes the particle-free magnetized vacuum response
($T=0$, $\mu_e=0$ at fixed $B\neq 0$), which produces magnetic vacuum
birefringence and photon splitting in the appropriate kinematic domain
\cite{Adler1971}.  Throughout this work we distinguish carefully between the
\emph{field-free vacuum} ($B=0$, $T=0$, $\mu_e=0$) and the
\emph{particle-free magnetized vacuum} ($B\neq 0$, $T=0$, $\mu_e=0$), where
virtual fermion pairs are dressed by the magnetic field while real particle
occupations vanish.  Its inclusion
is especially important in supercritical neutron-star magnetic fields and is
conceptually separate from the medium-dependent AVV vertex derived here.
Modern neutron-star studies have instead concentrated on resonant one-photon
conversion, plasma refraction, and ray tracing
\cite{Hook2018,Witte2021,McDonald2023}.  Those analyses concern the term
$\chi F^{\rm ext}\widetilde f$ and must be distinguished from the direct
two-photon term $\chi f\widetilde f$.  Existing astrophysical constraints on
massive ALPs produced in hot neutron-star matter likewise propagate the ALP
using its vacuum decay width once it leaves the star; resolving the magnetized
finite-density decay vertex and physical photon phase space inside the dense
stellar layers is the problem addressed here.

The general problem is therefore the intersection of these developments: the
retarded, anomaly-consistent AVV vertex at finite $T$ and $\mu$, evaluated
with arbitrary Landau-level occupation and projected on the physical photon
normal modes of the same medium.  This is the quantity required for a
controlled in-medium diphoton rate.  Section~\ref{sec:collinear-benchmark}
evaluates its collinear, dispersive sector for a massive ALP beyond an
occupied-lowest-level description.  The comparison with earlier work is made
through the photon-mode projection, the zero-field limit, and the distinction
between occupied and virtual Landau orbitals.

\subsection{General ALP parameterization and scope of the calculation}
\label{subsec:alp-scope}

For the astrophysical application we treat $\chi$ as a generic ALP, so its
mass and its photon and electron couplings are independent parameters.  The
minimal interactions may be written as
\begin{equation}
 \mathcal L_{\rm ALP}\supset
 \frac{1}{4}g_{\chi\gamma\gamma}\chi F_{\mu\nu}
 \widetilde F^{\mu\nu}
 +i g_{\chi e}\chi\bar e\gamma_5e .
 \label{eq:general-ALP-lagrangian}
\end{equation}
The first term is the local contribution, whereas the second generates the
mass-dependent electron triangle.  For the decay
$\chi(k)\to\gamma(p,\lambda_1)\gamma(q,\lambda_2)$ with ALP four-momentum
$k^\mu=(\omega_\chi(\mathbf k),\mathbf k)=p^\mu+q^\mu$, the amplitude into two
local photon eigenmodes is schematically
\begin{align}
 \mathcal M_{\lambda_1\lambda_2}
 =&\;\varepsilon_{\lambda_1\mu}^{*}(p)
 \varepsilon_{\lambda_2\nu}^{*}(q)
 \bigg[g_{\chi\gamma\gamma}
 \epsilon^{\mu\nu\alpha\beta}p_\alpha q_\beta
 + i\,e^2 g_{\chi e}\,
 \mathcal V_R^{\mu\nu}(k,p,q;B,T,\mu_e)\bigg] .
 \label{eq:ALP-retarded-mode-amplitude}
\end{align}
The physical vertex $\mathcal V_R^{\mu\nu}$ is a retarded combination of
closed-time-path (CTP) components.  Its construction must preserve
\begin{equation}
 p_\mu\mathcal V_R^{\mu\nu}=0,
 \qquad q_\nu\mathcal V_R^{\mu\nu}=0,
 \label{eq:retarded-AVV-Ward-objectives}
\end{equation}
and must implement an anomaly subtraction consistent with the definition of
$g_{\chi\gamma\gamma}$, so that the local operator and the fermion loop are
not double counted.  The Ritus representation below organizes the contour
kernel; its $11$ component alone does not specify the physical retarded
vertex.  The dispersive spectral continuation used in
Sec.~\ref{sec:collinear-benchmark} makes this distinction explicit in a
domain without open fermion cuts.  The
pole residues and, where necessary, the damping widths belong to the same
projection.  The lowest-Landau-level and zero-field expressions are limiting
checks, not starting assumptions.

\subsection{Observable content of the full vertex}
\label{subsec:observable-effects-program}

Several observable effects disappear or collapse to a single scalar coupling
in the approximations summarized above.  The first is a
polarization-dependent threshold.  The two final photons satisfy
\begin{equation}
 \omega_\chi(\mathbf k)=\omega_{\lambda_1}(\mathbf p;B,T,\mu_e)
 +\omega_{\lambda_2}(\mathbf q;B,T,\mu_e),
 \qquad \mathbf k=\mathbf p+\mathbf q .
 \label{eq:mode-dependent-threshold}
\end{equation}
For a weakly coupled neutral ALP, in-medium self-energy corrections to
$\omega_\chi(\mathbf k)=\sqrt{\mathbf k^2+m_\chi^2}$ are of order
$O(g_{\chi\gamma\gamma}^2,g_{\chi e}^2)$ and are negligible compared with the
$O(\alpha)$ electromagnetic modifications of the photon dispersion relations
$\omega_{\lambda_i}(\mathbf p_i;B,T,\mu_e)$.  Because the magnetized-plasma gaps and dispersion relations depend on
$\lambda$ and on the angle to $\mathbf B$, one polarization pair may be open
while another remains forbidden.  The threshold is therefore a surface for
each propagating pair of modes, rather than a condition involving one
isotropic plasma mass.  The heat-bath velocity and $F_{\mu\nu}$ also provide
independent tensors in the AVV vertex, so the rest-frame decay is anisotropic.
The corresponding differential observable is
\begin{equation}
 \frac{d\Gamma_{\lambda_1\lambda_2}}
 {d\cos\theta_B},
 \qquad
 \cos\theta_B=\widehat{\mathbf p}\!\cdot\!\widehat{\mathbf B},
 \label{eq:anisotropic-decay-observable}
\end{equation}
and receives angular dependence from both the matrix element and the
mode-dependent phase space.

For a generic ALP, $g_{\chi\gamma\gamma}$ and $g_{\chi e}$ are independent
and their relative sign is physical.  Equation~\eqref{eq:ALP-retarded-mode-amplitude}
therefore permits constructive enhancement as well as cancellations.  Since
the loop form factors differ between photon modes and can become complex,
the locations of these cancellation points are functions of $B$, $T$,
$\mu_e$, the photon polarizations, and the emission angle.  Thus the local and
loop amplitudes must be combined coherently.  The exact Landau representation
also contains denominators associated with
transitions $n\to n'$.  Resonant structure can appear when an external photon
energy approaches $|E_{n'}-E_n|$.  Its selection rules and regulating widths
are polarization dependent, information absent from a momentum-independent
local coupling.  At zero temperature the highest occupied electron Landau
level is
\begin{equation}
 n_{\max}=
 \left\lfloor
 \frac{\mu_e^2-m_e^2}{2|eB|}
 \right\rfloor,
 \qquad \mu_e\geq m_e .
 \label{eq:nmax-Landau-occupancy}
\end{equation}
As $B$ or $\mu_e$ varies, a Landau level crosses the Fermi surface and the
vertex can develop nonanalytic cusps or oscillatory behavior, smoothed by
nonzero temperature and damping.  When a medium cut or Landau transition
becomes kinematically accessible,
$\mathcal V_R^{\mu\nu}$ acquires an absorptive part.  The phase affects its
interference with the local operator and can produce unequal populations of
the two photon-mode channels.  A useful diagnostic is
\begin{equation}
 \mathcal A_{\rm pol}=
 \frac{\Gamma_{11}-\Gamma_{22}}
 {\Gamma_{11}+\Gamma_{22}},
 \label{eq:polarization-asymmetry}
\end{equation}
to be studied together with
$d\Gamma/d\cos\theta_B$.  Here the labels $1$ and $2$ denote the two local propagating eigenmodes
followed continuously through the parameter space: for propagation parallel to
$\mathbf B$ (Sec.~\ref{sec:collinear-benchmark}) they correspond to the two
circularly polarized modes ($\sigma=\pm$), whereas for oblique propagation in a
strongly magnetized plasma (Sec.~\ref{sec:ns-ultralight-decay}) they correspond
to the linear ordinary (O-mode, $\parallel$) and extraordinary (X-mode,
$\perp$) eigenmodes.

\subsection{Neutron-star application: a magnetized ALP decay photosphere}
\label{subsec:ALP-decay-photosphere}

The natural application is a strongly magnetized neutron-star crust,
atmosphere, or proto-neutron-star envelope.  Locally, the environment is
specified by slowly varying profiles
\begin{equation}
 B=B(r),\qquad T=T(r),\qquad \mu_e=\mu_e(r),
 \label{eq:ns-profiles}
\end{equation}
with the fermion and photon response evaluated in the local rest frame.  The use of equilibrium Kubo--Martin--Schwinger (KMS) relations requires local
equilibration on scales shorter than the profile-variation scale.  A streaming, pair-producing pulsar
gap does not satisfy this condition and instead belongs to the explicitly
nonequilibrium Schwinger--Keldysh problem discussed later.

For a light QCD axion, resonant conversion in the magnetosphere normally
dominates over spontaneous diphoton decay \cite{Hook2018,Witte2021}.  A
generic ALP is different because $m_\chi$ and $g_{\chi\gamma\gamma}$ are not
tied to one decay constant.  Its direct diphoton channel can be relevant in
the X-ray or gamma-ray regime and can be blocked in the dense interior by the
photon gaps before opening farther out.  For an ALP at rest in the local
frame, define the opening radius by
\begin{equation}
 m_\chi=
 \min_{\lambda_1,\lambda_2}
 \left[
 \omega_{\lambda_1}(\mathbf 0;r_{\rm open})
 +\omega_{\lambda_2}(\mathbf 0;r_{\rm open})
 \right].
 \label{eq:decay-opening-radius}
\end{equation}
More generally the minimum is taken over momenta obeying local momentum
conservation.  Different polarization pairs can therefore open at different
radii.

In a radial Wentzel--Kramers--Brillouin (WKB) treatment, the probability for an
ALP entering the layer at
$r_{\rm in}$ to produce two photons that escape is schematically
\begin{align}
 P_{\gamma\gamma}=
 &\sum_{\lambda_1,\lambda_2}
 \int_{r_{\rm in}}^{\infty}dr\,
 \frac{\Gamma_{\lambda_1\lambda_2}(r)}
 {\gamma_\chi(r)v_\chi(r)}
 \exp\!\left[-\tau_{\gamma_1}(r)-\tau_{\gamma_2}(r)\right]
 \nonumber\\
 &\times
 \exp\!\left[-\int_{r_{\rm in}}^{r}dr'\,
 \frac{\Gamma_\chi(r')}
 {\gamma_\chi(r')v_\chi(r')}\right] .
 \label{eq:decay-photosphere-probability}
\end{align}
The first exponential is the mode-dependent photon escape probability; the
second is the survival probability of the parent ALP.  Curved-space redshift,
ray bending, and the rotation of the local polarization basis can be added
after the local decay kernel has been determined.

Equations~\eqref{eq:decay-opening-radius} and
\eqref{eq:decay-photosphere-probability} define a magnetized ALP decay
photosphere: a shell-like region in which a particular polarization channel
first becomes kinematically available while the resulting photons are already
able to escape.  The program is to compute, one by one, the opening surfaces,
the polarization-resolved angular distributions, the local--loop
interference pattern, the cyclotron resonances, the Fermi-surface cusps, and
the absorptive polarization asymmetry, and then fold the resulting kernel
with representative neutron-star envelope and dipole profiles.  This observable
is distinct from the conventional axion conversion surface and directly tests
the in-medium diphoton vertex developed in this work.

The paper is organized as follows. After summarizing the vacuum decay
amplitudes and widths in Sec.~\ref{sec:vacuum-two-photon},
Sec.~\ref{sec:rtf-propagator} derives the real-time fermion propagator and
fixes our contraction conventions.  Section~\ref{sec:axion-external-fields}
formulates the equilibrium magnetized Ritus propagator and contour vertex
(with the unevaluated non-equilibrium $E\parallel B$ extension placed in
Appendix~\ref{sec:appendix-EB}).  Sections~\ref{sec: finite density contributions}
and \ref{sec:finite-temperature-density-correction} review the zero-field
finite-temperature and finite-density limits used as normalization checks.
Section~\ref{sec:collinear-benchmark} presents our first magnetized evaluation:
the collinear Landau-level benchmark for a massive ALP at rest, including an
analytic derivation of the $98\%$ cancellation and a derivative-expansion
error budget.  Sections~\ref{sec:neutron-star-realization}--\ref{sec:ultralight-anomalous-abelian}
outline the broader neutron-star photosphere geometry, stellar production
channels, and anomalous Abelian axi-Higgs motivation.
Section~\ref{sec:ns-ultralight-decay} presents our second magnetized
evaluation: the boosted ultralight ALP decay in a strongly magnetized neutron
star at tree level, one-loop one-particle-irreducible (1PI), and
one-particle-reducible (1PR) virtual-photon-mixing level, including
finite-density and finite-temperature effects, dipole and general-relativistic
transport, and absolute photon fluxes compared with X-ray and gamma-ray bounds.
Section~\ref{sec:astrophysical-impact} summarizes illustrative massive-ALP
transfer scales, and Appendices~\ref{sec:integral-computations}--\ref{sec:appendix-EB}
collect the zero-field scalar integrals, strong-field susceptibility and
1PI+1PR derivations (including the symmetry proof of the charge-conjugation-breaking
ordinary-mode O+O phase), and the formal $E\parallel B$ CTP extension.

\section{Vacuum decay into two photons}
\label{sec:vacuum-two-photon}

\begin{figure}[t]
\centering
\begin{tikzpicture}[
  photon line/.style={decorate,
    decoration={snake,amplitude=1.2pt,segment length=6pt}}]
  \coordinate (ain) at (-5.0,0);
  \coordinate (wz) at (-3.2,0);
  \coordinate (g1) at (-1.1,1.15);
  \coordinate (g2) at (-1.1,-1.15);
  \draw[very thick] (ain)--(wz);
  \draw[photon line] (wz)--(g1);
  \draw[photon line] (wz)--(g2);
  \fill (wz) circle (1.7pt);
  \node[left=2pt] at (ain) {$\chi(k)$};
  \node[right=2pt] at (g1) {$\gamma(p,\lambda_1)$};
  \node[right=2pt] at (g2) {$\gamma(q,\lambda_2)$};
  \node[align=center] at (-3.2,-1.75)
    {(a) local $\chi F\widetilde F$ vertex\\(tree level)};

  \node at (-0.10,0) {$+$};

  \coordinate (bin) at (1.20,0);
  \coordinate (v1) at (2.75,0);
  \coordinate (v2) at (4.30,1.15);
  \coordinate (v3) at (4.30,-1.15);
  \coordinate (h1) at (6.15,1.15);
  \coordinate (h2) at (6.15,-1.15);
  \draw[very thick] (bin)--(v1);
  \draw[very thick,line join=round,
    postaction={decorate},decoration={markings,
      mark=at position 0.16 with {\arrow{>}},
      mark=at position 0.49 with {\arrow{>}},
      mark=at position 0.82 with {\arrow{>}}}]
    (v1)--(v2)--(v3)--cycle;
  \draw[photon line] (v2)--(h1);
  \draw[photon line] (v3)--(h2);
  \fill (v1) circle (1.45pt);
  \fill (v2) circle (1.45pt);
  \fill (v3) circle (1.45pt);
  \node[left=2pt] at (bin) {$\chi(k)$};
  \node[above right=-1pt] at (h1) {$\gamma(p,\lambda_1)$};
  \node[below right=-1pt] at (h2) {$\gamma(q,\lambda_2)$};
  \node at (3.70,0) {$f$};
  \node[align=center] at (3.7,-1.75)
    {(b) charged-fermion triangle\\(one loop)};
\end{tikzpicture}
\caption{The two contributions to $\chi\to\gamma\gamma$: the local
Wess--Zumino vertex and the massive charged-fermion triangle.  The fermion
loop is represented by one continuous oriented line.}
\label{chi_decay}
\end{figure}
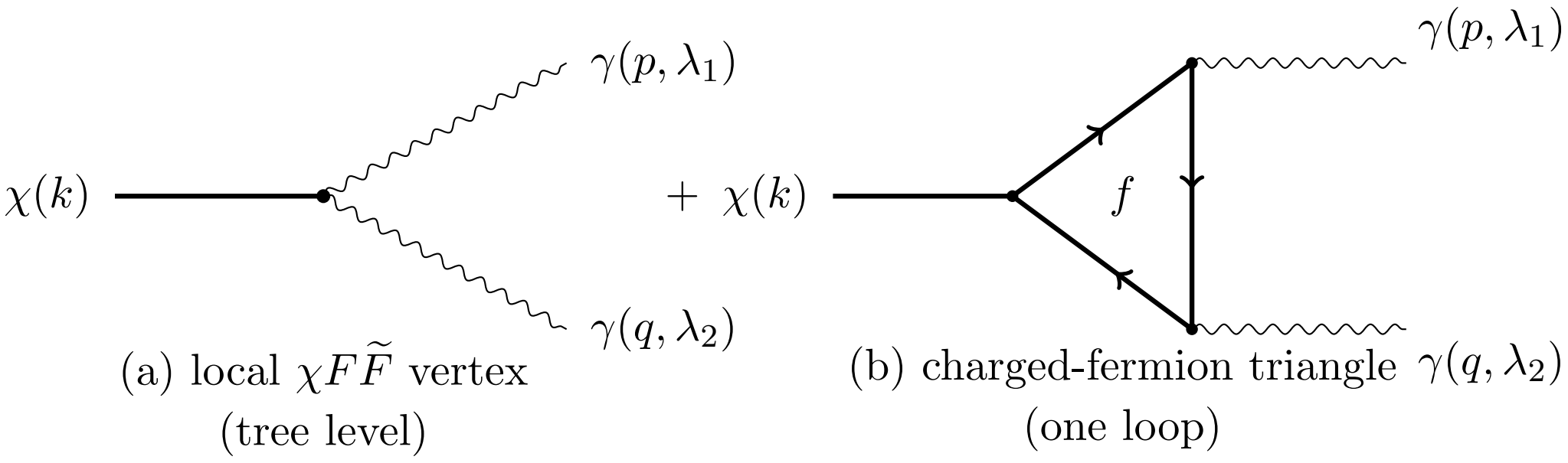

We restrict the vacuum discussion to
\begin{equation}
 \chi(k)\longrightarrow\gamma(p,\lambda_1)\gamma(q,\lambda_2),
 \qquad k=p+q,\qquad p^2=q^2=0.
 \label{eq:vacuum-photon-kinematics}
\end{equation}
The amplitude has two contributions: the local Wess--Zumino interaction and
the mass-dependent triangle of electrically charged fermions.  Their coherent
sum is displayed in Fig.~\ref{chi_decay}.

\subsection{Local two-photon vertex}

Throughout this paper we adhere to the single coupling convention introduced in
Eq.~\eqref{eq:effective-alp-photon},
\begin{equation}
 \mathcal L_{\chi\gamma\gamma}
 =\frac{1}{4}g_{\chi\gamma\gamma}
 \chi F_{\mu\nu}\widetilde F^{\mu\nu}
 \label{eq:section2-coupling-convention}
\end{equation}
(note that some references absorb the factor of $1/4$ into a rescaled coupling
$g_{\chi\gamma\gamma}/4$).  In this convention the local tensor amplitude is
\begin{equation}
 \mathcal M_{\rm WZ}^{\mu\nu}(p,q)
 =g_{\chi\gamma\gamma}
 \epsilon^{\mu\nu\alpha\beta}p_\alpha q_\beta.
 \label{eq:section2-WZ-amplitude}
\end{equation}
An overall Feynman phase is omitted because it is common to both
contributions and drops out of the decay width.

\subsection{Massive charged-fermion triangle}

Let the pseudoscalar Yukawa interaction be
\begin{equation}
 \mathcal L_{\chi\bar f f}=i g_{\chi f}\chi\bar f\gamma_5 f.
 \label{eq:section2-pseudoscalar-Yukawa}
\end{equation}
For a fermion of mass $m_f$, electric charge $eQ_f$, and color multiplicity
$N_c(f)$, the two on-shell photon vertices reduce to the same transverse
pseudotensor as the local interaction:
\begin{equation}
 \mathcal M_{\rm loop}^{\mu\nu}(p,q)
 =g_{\chi\gamma\gamma}^{\rm(loop)}(m_\chi^2)
 \epsilon^{\mu\nu\alpha\beta}p_\alpha q_\beta,
 \label{pseudo}
\end{equation}
where
\begin{equation}
 g_{\chi\gamma\gamma}^{\rm(loop)}(m_\chi^2)
 =\sum_{f\,{\rm charged}}
 \frac{N_c(f)(eQ_f)^2g_{\chi f}}{4\pi^2m_f}\,
 \tau_f f(\tau_f),
 \qquad
 \tau_f=\frac{4m_f^2}{m_\chi^2}.
 \label{eq:section2-loop-coupling}
\end{equation}
The pseudoscalar triangle function is
\begin{equation}
 f(\tau)=
 \begin{cases}
 \displaystyle \arcsin^2\!\left(\frac{1}{\sqrt\tau}\right),
     & \tau\geq1,\\[0.8em]
 \displaystyle -\frac14\left[
 \log\!\left(\frac{1+\sqrt{1-\tau}}{1-\sqrt{1-\tau}}\right)
 -i\pi\right]^2,
     & 0<\tau<1.
 \end{cases}
 \label{eq:section2-triangle-function}
\end{equation}
It is real below the pair threshold $m_\chi<2m_f$ and develops the usual
absorptive part when $m_\chi>2m_f$.  Only charged fermions contribute;
neutral fermions are absent from the sum in
Eq.~\eqref{eq:section2-loop-coupling}.

\subsection{Coherent amplitude and decay width}

Define the vacuum effective coupling
\begin{equation}
 g_{\chi\gamma\gamma}^{\rm eff}(m_\chi^2)
 =g_{\chi\gamma\gamma}
 +g_{\chi\gamma\gamma}^{\rm(loop)}(m_\chi^2).
 \label{eq:section2-effective-coupling}
\end{equation}
The complete polarization amplitude is
\begin{equation}
 \mathcal M^{\lambda_1\lambda_2}
 =\varepsilon^{*(\lambda_1)}_\mu(p)
  \varepsilon^{*(\lambda_2)}_\nu(q)
  g_{\chi\gamma\gamma}^{\rm eff}
  \epsilon^{\mu\nu\alpha\beta}p_\alpha q_\beta.
 \label{eq:section2-total-amplitude}
\end{equation}
For an unpolarized axion at rest,
\begin{equation}
 \sum_{\lambda_1,\lambda_2}
 \left|\mathcal M^{\lambda_1\lambda_2}\right|^2
 =\frac12m_\chi^4
 \left|g_{\chi\gamma\gamma}^{\rm eff}\right|^2.
 \label{eq:section2-polarization-sum}
\end{equation}
Including the $1/2!$ symmetry factor for the identical photons gives
\begin{equation}
 \boxed{
 \Gamma(\chi\to\gamma\gamma)
 =\frac{m_\chi^3}{64\pi}
 \left|g_{\chi\gamma\gamma}
 +\sum_{f\,{\rm charged}}
 \frac{N_c(f)(eQ_f)^2g_{\chi f}}{4\pi^2m_f}
 \tau_f f(\tau_f)\right|^2 .}
 \label{eq:ChiGammaGammaOrdinary}
\end{equation}
The purely local limit is therefore
\begin{equation}
 \Gamma_{\rm WZ}(\chi\to\gamma\gamma)
 =\frac{m_\chi^3}{64\pi}
 g_{\chi\gamma\gamma}^2.
 \label{eq:section2-local-width}
\end{equation}

\section{Real-time fermion propagator at finite temperature and density}
\label{sec:rtf-propagator}

Before discussing the medium correction to the triangle diagram, we derive the
fermion propagator and fix our conventions.  This is important because two
closely related objects are both commonly called the thermal propagator: the
time-ordered contraction, which contains the factor $i$ of the Feynman rule,
and a reduced Green function obtained after factoring out that $i$.  Their
on-shell medium terms consequently appear with different signs.  The
derivation below follows the operator form of the real-time formalism and is
equivalent to the contour construction for a degenerate Fermi gas
\cite{GreinerQED}, as well as to the closed-time-path treatments of
Refs.~\cite{Kobes1985,Landsman1987,Elmfors1994}.

\subsection{Grand-canonical ensemble and mode expansion}

In the rest frame $u^\mu=(1,\mathbf 0)$ of the medium, the equilibrium density
operator is
\begin{equation}
 \rho_{\beta,\mu}=Z^{-1}\exp[-\beta(H-\mu Q)],
 \qquad Z=\Tr\exp[-\beta(H-\mu Q)],
 \label{eq:grand-canonical-density}
\end{equation}
where $\beta=1/T$ and $Q$ is the conserved fermion number.  Throughout this
section $k^\mu$ denotes the single-fermion four-momentum (whereas in the decay
kinematics of Secs.~\ref{sec:vacuum-two-photon},
\ref{sec:axion-external-fields}, and \ref{sec:ns-ultralight-decay}, $k^\mu$
denotes the external ALP momentum and $\ell^\mu$ the internal loop momentum),
with $E_{\kbf}=\sqrt{\kbf^2+m^2}$.  The free Dirac field is expanded as
\begin{equation}
 \psi(x)=\sum_s\int\frac{d^3\kbf}{(2\pi)^3\sqrt{2E_{\kbf}}}
 \left[b_s(\kbf)u_s(\kbf)e^{-ik\cdot x}
 +d_s^\dagger(\kbf)v_s(\kbf)e^{ik\cdot x}\right],
 \qquad k^0=E_{\kbf},
 \label{eq:thermal-mode-expansion}
\end{equation}
with spin sums
\begin{equation}
 \sum_s u_s(k)\bar u_s(k)=\slashed{k}+m,
 \qquad
 \sum_s v_s(k)\bar v_s(k)=\slashed{k}-m.
 \label{eq:thermal-spin-sums}
\end{equation}
The only nonvanishing statistical averages needed below are
\begin{align}
 \langle b_s^\dagger(\kbf)b_{s'}(\kbf')\rangle
 &=(2\pi)^3\delta_{ss'}\delta^{(3)}(\kbf-\kbf')n_+(E_{\kbf}),
 &n_+(E)&=\frac{1}{e^{\beta(E-\mu)}+1},\nonumber\\
 \langle d_s^\dagger(\kbf)d_{s'}(\kbf')\rangle
 &=(2\pi)^3\delta_{ss'}\delta^{(3)}(\kbf-\kbf')n_-(E_{\kbf}),
 &n_-(E)&=\frac{1}{e^{\beta(E+\mu)}+1},
 \label{eq:particle-antiparticle-distributions}
\end{align}
together with $\langle bb^\dagger\rangle=1-n_+$ and
$\langle dd^\dagger\rangle=1-n_-$.  Thus particles and antiparticles carry
opposite chemical potentials, as required by their opposite charges.

\subsection{Time-ordered component}

Let
\begin{equation}
 \mathcal S_{11}(x)\equiv
 \langle T\psi(x)\bar\psi(0)\rangle_{\beta,\mu}
 \label{eq:def-S11}
\end{equation}
denote the physical time-ordered contraction.  Direct substitution of
Eq.~\eqref{eq:thermal-mode-expansion} gives
\begin{align}
 \mathcal S_{11}(x)=\int\frac{d^3\kbf}{(2\pi)^3 2E_{\kbf}}
 \Big\{&\theta(x^0)\big[(1-n_+)(\slashed{k}+m)e^{-ik\cdot x}
 +n_-(\slashed{k}-m)e^{ik\cdot x}\big]\nonumber\\
 &-\theta(-x^0)\big[n_+(\slashed{k}+m)e^{-ik\cdot x}
 +(1-n_-)(\slashed{k}-m)e^{ik\cdot x}\big]\Big\}.
 \label{eq:S11-coordinate}
\end{align}
Using the Fourier representations of the step functions, or equivalently
subtracting the vacuum contraction and converting the two mass-shell branches
to a four-dimensional integral, one obtains
\begin{equation}
 \boxed{\mathcal S_{11}(k)=
 \frac{i(\slashed{k}+m)}{k^2-m^2+i0}
 -2\pi(\slashed{k}+m)\delta(k^2-m^2)N_F(k)}\,,
 \label{eq:S11-thermal}
\end{equation}
where
\begin{equation}
 N_F(k)=\theta(k^0)n_+(E_{\kbf})+\theta(-k^0)n_-(E_{\kbf}).
 \label{eq:NF-definition}
\end{equation}
The negative sign in the second term of Eq.~\eqref{eq:S11-thermal} is the
fermionic Pauli-blocking contribution.

It is often convenient to define a reduced kernel $S_F$ by
$\mathcal S_{11}=iS_F$.  In that convention the identical result reads
\begin{equation}
 S_F(k)=(\slashed{k}+m)
 \left[\frac{1}{k^2-m^2+i0}
 +2\pi i\delta(k^2-m^2)N_F(k)\right].
 \label{eq:reduced-thermal-kernel}
\end{equation}
The plus sign multiplying $2\pi i$ in Eq.~\eqref{eq:reduced-thermal-kernel}
is therefore not in conflict with the minus sign in
Eq.~\eqref{eq:S11-thermal}.  Equation~\eqref{eq:reduced-thermal-kernel} is the
convention used in the Fermi-gas contour derivation of Ref.~\cite{GreinerQED}
and in our previous finite-density analysis \cite{Coriano2024}.

\subsection{Closed-time-path matrix and KMS check}

The complete real-time theory doubles the fields on the forward and backward
branches of the time contour.  With
$\mathcal S_{ab}=\langle T_C\psi_a\bar\psi_b\rangle$, the remaining components
in the convention of Eq.~\eqref{eq:def-S11} are
\begin{align}
 \mathcal S_{22}(k)&=-\frac{i(\slashed{k}+m)}{k^2-m^2-i0}
 -2\pi(\slashed{k}+m)\delta(k^2-m^2)N_F(k),\nonumber\\
 \mathcal S_{12}(k)&=2\pi(\slashed{k}+m)\delta(k^2-m^2)
 \left[\theta(-k^0)(1-n_-)-\theta(k^0)n_+\right],\nonumber\\
 \mathcal S_{21}(k)&=2\pi(\slashed{k}+m)\delta(k^2-m^2)
 \left[\theta(k^0)(1-n_+)-\theta(-k^0)n_-\right].
 \label{eq:ctp-fermion-matrix}
\end{align}
They obey the fermionic Kubo--Martin--Schwinger (KMS) relation
\begin{equation}
 \mathcal S_{12}(k)=-e^{-\beta(k^0-\mu)}\mathcal S_{21}(k),
 \label{eq:fermion-kms}
\end{equation}
which provides a useful check on the relative particle and antiparticle
weights.  In general, the physical retarded three-point vertex $\mathcal V_R^{\mu\nu}$
is a causal combination of contour components rather than the $11$ component
alone \cite{Kobes1985,Landsman1987}.  However, in kinematic domains strictly
below all fermion pair-production and Landau-damping cuts (such as $0 < m_\chi < 2m$
on vacuum photon shells $p^2 = q^2 = 0$ in
Secs.~\ref{sec: finite density contributions}--\ref{sec:finite-temperature-density-correction},
or the gapped collinear domain \eqref{eq:collinear-no-cut-condition} in
Sec.~\ref{sec:collinear-benchmark}), all absorptive cuts vanish and we take the
dispersive part of the $11$ three-point vertex in Eq.~\eqref{eq:S11-thermal}
to represent the dispersive retarded vertex.  A general closed-time-path proof
of this equality for the three-point function is outside our scope; in the
magnetized evaluations below, the resulting amplitudes are checked explicitly
through the vector Ward identities and direct Euclidean Matsubara summation.
The full matrix formulation remains essential whenever intermediate cuts open
or coincident on-shell distributions appear.

\subsection{Degenerate limit and the meaning of the chemical potential}

For fixed $\mu>0$, the zero-temperature limit is
\begin{equation}
 n_+(E)\xrightarrow[T\to0]{}\theta(\mu-E),
 \qquad n_-(E)\xrightarrow[T\to0]{}0.
 \label{eq:zero-T-Fermi-limit}
\end{equation}
Consequently,
\begin{equation}
 \boxed{\mathcal S_{11}(k)=
 \frac{i(\slashed{k}+m)}{k^2-m^2+i0}
 -2\pi(\slashed{k}+m)\delta(k^2-m^2)
 \theta(k^0)\theta(\mu-k^0)}\,.
 \label{eq:S11-zero-T-density}
\end{equation}
For a massive fermion the medium term has support only when $\mu>m$; the
Fermi momentum is $k_F=\sqrt{\mu^2-m^2}$.  In the massless limit this becomes
$k_F=\mu$.  One may alternatively include $\mu\bar\psi\gamma^0\psi$ in the
quadratic action, shifting the energy variable to $\bar k^\mu=k^\mu-\mu u^\mu$.
This is equivalent to the ensemble formulation above after the corresponding
energy shift and phase redefinition, but the shifted-pole and unshifted-pole
conventions should not be mixed in a single calculation.

\section{Axion decay in an external magnetic field at finite temperature and density}
\label{sec:axion-external-fields}

We now use the real-time construction to formulate
$\chi(k)\to\gamma(p,\lambda_1)\gamma(q,\lambda_2)$ in an external
magnetic field at finite temperature $T$ and chemical potential $\mu_f$ (with
$E=0$).  The central point is that a static magnetic field and an electric
field have different physical status.  A homogeneous magnetic field does no
work, so the charged-fermion ensemble may be stationary and KMS equilibrium
may be imposed.  A homogeneous electric field accelerates charges and creates
pairs; the corresponding initial-value problem on a closed time path is
deferred to Appendix~\ref{sec:appendix-EB}.

\subsection{Equilibrium fermion propagator in a magnetic field at finite \texorpdfstring{$T$}{T} and \texorpdfstring{$\mu$}{mu}}
\label{subsec:B-propagator-for-decay}

Take $\mathbf B=B\hat{\mathbf z}$ and define, for a fermion of electric charge
$eQ_f$,
\begin{equation}
 b_f=|eQ_fB|,\qquad s_f=\operatorname{sgn}(eQ_fB),\qquad
 E_{f,n}(p_z)=\sqrt{p_z^2+m_f^2+2b_fn}.
 \label{eq:paper-Landau-levels}
\end{equation}
Using subscripts for the CTP branch indices $a,b\in\{1,2\}$ (matching
Sec.~\ref{sec:rtf-propagator}), the exact Ritus representation of every
closed-time-path component is
\begin{equation}
\mathcal S_{f,B;ab}(X,Y)=
 \sum_{n=0}^{\infty}\int\frac{dp^0\,dp_y\,dp_z}{(2\pi)^3}\,
 E^{(f)}_{n,p}(X)(\slashed{\bar p}_{f,n}+m_f)
 \Delta_{f,n;ab}(p^0,p_z)\bar E^{(f)}_{n,p}(Y),
\label{eq:paper-Ritus-CTP}
\end{equation}
which follows equivalently from exact Furry-picture modes or
from Ritus diagonalization \cite{Elmfors1994,Kuznetsov2011}, with
\begin{equation}
 \bar p_{f,n}^{\,\mu}=(p^0,0,-s_f\sqrt{2b_fn},p_z),\qquad
 x_{f,n}=(p^0)^2-p_z^2-m_f^2-2b_fn.
 \label{eq:paper-Ritus-momentum}
\end{equation}
The Ritus matrices contain the normalized oscillator functions and the spin
projectors
\begin{equation}
 {\cal P}^{(f)}_{\pm}
 =\frac{1}{2}\left(1\pm i s_f\gamma^1\gamma^2\right),\qquad
 E^{(f)}_{n,p}\sim I_{n,p_y}{\cal P}^{(f)}_+
 +I_{n-1,p_y}{\cal P}^{(f)}_- ,
 \label{eq:paper-Ritus-projectors}
\end{equation}
with $I_{-1}=0$.  Hence only one spin projector survives in the lowest
Landau level.  The physical time-ordered scalar kernel is
\begin{equation}
 \boxed{\Delta_{f,n;11}(p^0,p_z)=
 \frac{i}{x_{f,n}+i0}
 -2\pi N_{F,f}(p^0)\delta(x_{f,n})},
 \label{eq:paper-B-thermal-kernel}
\end{equation}
where
\begin{equation}
 N_{F,f}(p^0)=
 \theta(p^0)n_F(p^0-\mu_f)
 +\theta(-p^0)n_F(-p^0+\mu_f).
 \label{eq:paper-B-occupation}
\end{equation}
Equations~\eqref{eq:paper-Ritus-CTP}--\eqref{eq:paper-B-occupation}
separate the problem cleanly.  Landau levels, spin, and gauge covariance
belong to the spectral part, whereas $T$ and $\mu_f$ determine how those
states are populated.

In coordinate space every component has the same Schwinger phase,
\begin{equation}
 \mathcal S_{f,B;ab}(X,Y)=
 e^{i\Phi_f(X,Y)}\widetilde{\mathcal S}_{f,B;ab}(X-Y).
 \label{eq:paper-Schwinger-phase}
\end{equation}
In a triangle the product of phases is
\begin{equation}
 e^{i[\Phi_f(Z,X)+\Phi_f(X,Y)+\Phi_f(Y,Z)]},
 \label{eq:paper-closed-phase}
\end{equation}
which is the gauge-invariant flux through the closed fermion loop.  It must
not be deleted line by line.  The closed product is precisely what restores
translation invariance of the neutral three-point vertex.

\subsection{Equilibrium magnetized axion--photon--photon vertex at finite \texorpdfstring{$T$}{T} and \texorpdfstring{$\mu$}{mu}}
\label{subsec:B-triangle}

For the pseudoscalar interaction
$\mathcal L_{\chi\bar f f}=i g_{\chi f}\chi\bar f\gamma_5 f$, define the
closed-time-path triangle kernel with contour indices $a,b,c\in\{1,2\}$ by
\begin{align}
 {\cal V}^{\mu\nu}_{f,B;abc}(p,q)
 =\int d^4X\,d^4Y\,e^{ip\cdot X+iq\cdot Y}
 \Tr\big[&
 \gamma_5\mathcal S_{f,B;ab}(0,X)\gamma^\mu
 \mathcal S_{f,B;bc}(X,Y)\gamma^\nu
 \mathcal S_{f,B;ca}(Y,0)\big]\nonumber\\
 &+\{p,\mu,b\leftrightarrow q,\nu,c\}.
 \label{eq:paper-coordinate-B-triangle}
\end{align}
This coordinate-space expression is exact and fixes the phase routing
unambiguously.  Substitution of Eq.~\eqref{eq:paper-Ritus-CTP} converts it
into a sum over three Landau indices.  It is useful to introduce the generic
Ritus overlap
\begin{equation}
 {\cal J}^{\Gamma}_{nm}(k_\perp)=
 \int dx\,e^{-ik_xx}\,
 \bar E^{(f)}_{n,\ell_y}(x)\Gamma
 E^{(f)}_{m,\ell_y+k_y}(x).
 \label{eq:paper-Ritus-photon-vertex}
\end{equation}
Here $\Gamma=\gamma^\mu$ or $\gamma^\nu$ at a photon vertex and
$\Gamma=\gamma_5$ at the axion vertex.
Before carrying out the guiding-centre integrations and forming the causal
contour combination, the schematic Landau-index structure of the all-branch-1
component is
\begin{align}
 {\cal V}^{\mu\nu}_{f,B;111}(p,q)
 =&\sum_{n_1,n_2,n_3=0}^{\infty}
 \int\frac{d\ell^0\,d\ell_z\,d\ell_y}{(2\pi)^3}
 \Tr\Big[
 (\slashed{\bar\ell}_{n_1}+m_f)
 {\cal J}^{\gamma^\mu}_{n_1n_2}(p_\perp)
 (\slashed{\overline{\ell+p}}_{n_2}+m_f)\nonumber\\
 &\hspace{22mm}\times
 {\cal J}^{\gamma^\nu}_{n_2n_3}(q_\perp)
 (\slashed{\overline{\ell+k}}_{n_3}+m_f)
 {\cal J}^{\gamma_5}_{n_3n_1}(-k_\perp)\Big]\nonumber\\
 &\times
 \Delta_{f,n_1;11}(\ell)\,
 \Delta_{f,n_2;11}(\ell+p)\,
 \Delta_{f,n_3;11}(\ell+k)
 +\{p,\mu\leftrightarrow q,\nu\},
 \label{eq:paper-Landau-triangle}
\end{align}
where $k=p+q$ and each scalar kernel is given by
Eq.~\eqref{eq:paper-B-thermal-kernel}.  The three fermion momenta are
$\ell$, $\ell+p$, and $\ell+k$, so their differences at the vertices are
$p$, $q$, and $k=p+q$.  The guiding-centre factors suppressed in this
schematic expression and the physical contour combination must be restored
before numerical evaluation.  Section~\ref{sec:collinear-benchmark} performs
that reduction explicitly for vanishing transverse external momentum.

Expanding each factor in Eq.~\eqref{eq:paper-B-thermal-kernel} as
\begin{equation}
 \Delta_{f,n;11}=\Delta_{f,n;11}^{\mathrm{vac}}
 +\Delta_{f,n;11}^{\mathrm{med}},
 \qquad
 \Delta_{f,n;11}^{\mathrm{vac}}=\frac{i}{x_{f,n}+i0},
 \qquad
 \Delta_{f,n;11}^{\mathrm{med}}=-2\pi N_{F,f}(p^0)\delta(x_{f,n}),
 \label{eq:paper-B-vac-med-split}
\end{equation}
where $\mathrm{vac}$ denotes the particle-free ($T=0$, $\mu_f=0$) magnetized
propagator at fixed $B$ and $\mathrm{med}$ denotes the on-shell finite-$T,\mu_f$
statistical insertion, organizes the triangle into zero, one, two, and three
statistical insertions, exactly as at $B=0$.  However, the zero-field proof that all double- and
triple-insertion terms vanish cannot simply be imported: distinct Landau
levels have different mass shells, and their support must be tested after the
level sums and vertex selection rules are included.

The full amplitude projected on physical photon modes is
\begin{equation}
 {\cal M}^{\lambda_1\lambda_2}_{B,T,\mu}
 =\varepsilon^{*(\lambda_1)}_\mu(p)
 \varepsilon^{*(\lambda_2)}_\nu(q)
 \left[
 g_{\chi\gamma\gamma}\epsilon^{\mu\nu\alpha\beta}p_\alpha q_\beta
 +\sum_f i g_{\chi f}(eQ_f)^2
 {\cal V}^{\mu\nu}_{f,B;R}(p,q)\right],
 \label{eq:paper-full-B-amplitude}
\end{equation}
where the causal retarded contour combination of
Eq.~\eqref{eq:paper-coordinate-B-triangle} is given in the real-time $1\text{--}2$
basis \cite{Kobes1985,Landsman1987} by
\begin{equation}
 {\cal V}^{\mu\nu}_{f,B;R}(p,q)
 =\sum_{b,c=1}^{2}(-1)^{b+c}\,{\cal V}^{\mu\nu}_{f,B;1bc}(p,q)
 ={\cal V}^{\mu\nu}_{f,B;111}
 -{\cal V}^{\mu\nu}_{f,B;112}
 -{\cal V}^{\mu\nu}_{f,B;121}
 +{\cal V}^{\mu\nu}_{f,B;122},
 \label{eq:paper-B-retarded-combination}
\end{equation}
which vanishes identically in coordinate space unless the axion vertex is the
latest time point and reduces to the dispersive part of
${\cal V}^{\mu\nu}_{f,B;111}$ strictly below all fermion pair-production and
Landau-damping cuts.
The background permits additional transverse tensors constructed from
$F_{\mu\nu}$, $\widetilde F_{\mu\nu}$, the heat-bath velocity, and the external
momenta.  Consequently the answer is generally polarization dependent and
cannot be represented by a single scalar multiplying
$\epsilon^{\mu\nu\alpha\beta}p_\alpha q_\beta$.  Gauge invariance requires
\begin{equation}
 p_\mu{\cal V}^{\mu\nu}_{f,B;R}=0,\qquad
 q_\nu{\cal V}^{\mu\nu}_{f,B;R}=0,
 \label{eq:paper-B-Ward-check}
\end{equation}
which test both the Landau-level truncation and the Schwinger phases.

\subsection{Equilibrium decay rate in a magnetic field at finite \texorpdfstring{$T$}{T} and \texorpdfstring{$\mu$}{mu}}

If the photons are treated as quasiparticles with dispersion
$\omega_\lambda(\mathbf p)$ and pole residue $Z_\lambda(\mathbf p)$, define
the single-photon phase-space measure
\begin{equation}
 d\Phi_{\gamma,\lambda}(p)=
 \frac{Z_\lambda(\mathbf p)\,d^3\mathbf p}
 {(2\pi)^3\,2\omega_\lambda(\mathbf p)}.
 \label{eq:paper-photon-phase-space}
\end{equation}
For a stationary axion mode of energy $\omega_\chi$ the equilibrium rate is
\begin{align}
 \Gamma_{\chi\to\gamma\gamma}(B,T,\mu)
 =&\frac{1}{2\omega_\chi}\frac{1}{2!}
 \sum_{\lambda_1,\lambda_2}
 \int d\Phi_{\gamma,\lambda_1}(p)d\Phi_{\gamma,\lambda_2}(q)\,
 (2\pi)^4\delta^{(4)}(k-p-q)\nonumber\\
 &\times[1+n_B(\omega_{\lambda_1})]
 [1+n_B(\omega_{\lambda_2})]
 \left|{\cal M}^{\lambda_1\lambda_2}_{B,T,\mu}\right|^2 .
 \label{eq:paper-B-decay-rate}
\end{align}
The factors $1+n_B$ describe Bose-stimulated photon emission, so
Eq.~\eqref{eq:paper-B-decay-rate} gives the \emph{forward} decay rate
$\Gamma_{\chi\to\gamma\gamma}$.  In a thermal photon bath where the inverse
coalescence channel $\gamma\gamma\to\chi$ also operates, the \emph{net
relaxation (equilibration) rate} entering a kinetic Boltzmann equation is the
difference $\Gamma_{\mathrm{net}} = \Gamma_{\chi\to\gamma\gamma} - \Gamma_{\gamma\gamma\to\chi}$,
which replaces the product $(1+n_{B,1})(1+n_{B,2})$ in
Eq.~\eqref{eq:paper-B-decay-rate} by
\begin{equation}
 \left[1 + n_B(\omega_{\lambda_1})\right]\left[1 + n_B(\omega_{\lambda_2})\right]
 - n_B(\omega_{\lambda_1})\,n_B(\omega_{\lambda_2})
 = 1 + n_B(\omega_{\lambda_1}) + n_B(\omega_{\lambda_2}).
 \label{eq:paper-net-relaxation-factor}
\end{equation}
When photon dispersion is neglected, $Z_\lambda=1$ and
$\omega_\lambda=|\mathbf p|$; for an axion at rest the usual two-body phase
space is recovered, but the matrix element remains anisotropic through
$\mathbf B$.  A calculation that includes the fermionic field dependence in
the loop while using vacuum photon phase space is a controlled leading
approximation only when photon polarization effects in the medium are small.

\subsection{Reduction to the field-free vacuum, thermal bath, and magnetized limits}
\label{subsec:explicit-B-width}

We now specialize Eq.~\eqref{eq:paper-B-decay-rate} across three progressively
richer regimes---the field-free vacuum ($B=T=\mu=0$), an isotropic thermal
photon bath ($B=\mu=0$, $T>0$), and a magnetized medium ($B\neq 0$, $T,\mu$)---before
evaluating the magnetized triangle explicitly in
Secs.~\ref{sec:collinear-benchmark} and \ref{sec:ns-ultralight-decay}.  It is useful first to separate
a purely kinematic fact from the loop calculation.  Write the electromagnetic
field as the sum of a prescribed classical background and the quantized photon
field,
\begin{equation}
 F_{\mu\nu}=F^{\rm ext}_{\mu\nu}+f_{\mu\nu}.
\end{equation}
Then the local interaction in Eq.~\eqref{eq:effective-alp-photon} becomes
\begin{equation}
 \frac{g_{\chi\gamma\gamma}}{4}\chi F\widetilde F
 =\frac{g_{\chi\gamma\gamma}}{4}\chi f\widetilde f
 +\frac{g_{\chi\gamma\gamma}}{2}\chi F^{\rm ext}\widetilde f
 +\frac{g_{\chi\gamma\gamma}}{4}\chi
 F^{\rm ext}\widetilde F^{\rm ext}.
 \label{eq:paper-background-split}
\end{equation}
The first term is the direct two-photon vertex and is unchanged by the
background.  The second produces axion--photon conversion, while the last is a
background source for the axion.  Thus a classical field changes the direct
two-photon decay only through the charged-particle loop and through the
propagation and phase space of the final photons.  These effects have been
studied with complementary proper-time and world-line methods
\cite{HaackSchmidt1999,Mikheev1999}; the real-time construction above also
keeps the state and its statistical population explicit.

With our uniform convention \eqref{eq:effective-alp-photon}, in the field-free
vacuum ($B=T=\mu=0$) with vacuum photon dispersion and no fermion-loop
correction, the polarization sum for an axion at rest is
\begin{equation}
 \sum_{\lambda_1,\lambda_2}
 \left|{\cal M}^{\lambda_1\lambda_2}_{\rm WZ}\right|^2
 =\frac{1}{2}g_{\chi\gamma\gamma}^2 m_\chi^4.
 \label{eq:paper-WZ-polarization-sum}
\end{equation}
The symmetry factor for the identical photons then gives the benchmark result
\begin{equation}
\boxed{\Gamma_0(\chi\to\gamma\gamma)=
 \frac{g_{\chi\gamma\gamma}^2 m_\chi^3}{64\pi}.}
 \label{eq:paper-explicit-vacuum-width}
\end{equation}
Equivalently, the rest-frame lifetime is
\begin{equation}
 \tau_0=\Gamma_0^{-1}
 =4.19\times10^{36}\ {\rm yr}\,
 \left(\frac{10^{-12}\ {\rm GeV}^{-1}}
 {g_{\chi\gamma\gamma}}\right)^2
 \left(\frac{10^{-5}\ {\rm eV}}{m_\chi}\right)^3.
 \label{eq:paper-explicit-vacuum-lifetime}
\end{equation}
In an isotropic thermal photon bath at $B=\mu=0$ and $T>0$, still neglecting
photon refraction, the forward
decay rate with stimulated emission and the net relaxation rate (after
subtracting inverse coalescence $\gamma\gamma\to\chi$) are, respectively,
\begin{equation}
 \Gamma_{0,T}^{\rm fwd}=\Gamma_0
 \left[1+n_B\!\left(\frac{m_\chi}{2}\right)\right]^2,
 \qquad
 \Gamma_{0,T}^{\rm net}=\Gamma_0
 \left[1+2n_B\!\left(\frac{m_\chi}{2}\right)\right].
 \label{eq:paper-explicit-thermal-width}
\end{equation}

Finally, in a magnetized medium ($B\neq 0$, $T$, $\mu$) with $\mathbf B$ along
the $z$ axis, let $\theta$ be the angle between the first photon and
$\mathbf B$.  With vacuum photon kinematics the fully
field-corrected result reduces to the one-dimensional angular integral
\begin{equation}
 \boxed{
 \Gamma_B=\frac{1}{64\pi m_\chi}
 \int_{-1}^{1}d(\cos\theta)
 \sum_{\lambda_1,\lambda_2}
 \left|{\cal M}^{\lambda_1\lambda_2}_{\rm WZ}
       +\Delta{\cal M}^{\lambda_1\lambda_2}_{B,T,\mu}(\theta)
 \right|^2
 \left[1+n_B\!\left(\frac{m_\chi}{2}\right)\right]^2 ,}
 \label{eq:paper-explicit-B-angular-width}
\end{equation}
where
\begin{equation}
 \Delta{\cal M}^{\lambda_1\lambda_2}_{B,T,\mu}
 =\varepsilon^{*(\lambda_1)}_\mu
  \varepsilon^{*(\lambda_2)}_\nu
  \sum_f i g_{\chi f}(eQ_f)^2
  {\cal V}^{\mu\nu}_{f,B;R}.
 \label{eq:paper-explicit-B-loop-amplitude}
\end{equation}
Equation~\eqref{eq:paper-explicit-B-angular-width} is a phase-space reduction,
not an evaluation of the general magnetic vertex.  The latter requires a
convergent Landau sum and a specified causal continuation.  Setting the loop term to zero
immediately reproduces Eq.~\eqref{eq:paper-explicit-vacuum-width}.  If photon
refraction is appreciable, one must instead use
Eq.~\eqref{eq:paper-B-decay-rate}; in particular, the two photon energies need
not both equal $m_\chi/2$.

When a parallel electric field $\mathbf E\parallel\mathbf B$ is also present
(as in a charge-starved pulsar gap), time-translation invariance and global KMS
equilibrium break down due to Schwinger pair production; the corresponding
closed-time-path initial-value formulation is summarized separately in
Appendix~\ref{sec:appendix-EB} and is not evaluated numerically in the present
work.

\section{Zero-temperature finite-density correction (\texorpdfstring{$B = E = 0$}{B = E = 0})}
\label{sec: finite density contributions}

As a zero-field normalization benchmark ($B = E = 0$, $T = 0$, $\mu > 0$,
following Ref.~\cite{GuptaNayak1997}), we now isolate the density correction to
Eq.~\eqref{eq:ChiGammaGammaOrdinary}.  In this section and in
Sec.~\ref{sec:finite-temperature-density-correction} we restrict the medium
formulas to $0<m_\chi<2m$ on vacuum photon shells ($p^2=q^2=0$), so that no
fermion pair or Landau-damping cut is open; as noted in
Sec.~\ref{sec:rtf-propagator}, we take the dispersive part of the $11$
three-point vertex to represent the dispersive retarded vertex in this
cut-free subthreshold domain (checked via Ward identities and Matsubara
summation in the magnetized benchmark).  Above that threshold the statistical
cuts and causal contour combinations must be retained explicitly.  Denoting the
internal fermion loop momentum by $\ell^\mu$ (distinct from the external ALP
momentum $k^\mu = p^\mu + q^\mu$), Eq.~\eqref{eq:S11-zero-T-density} splits
into its field-free vacuum and degenerate-medium scalar parts as
\begin{equation}
 \mathcal S_{11}(\ell)=i(\slashed{\ell}+m)
 \big[\bar S_{\rm vac}(\ell)+\bar S_{\rm med}^{(0)}(\ell,\mu)\big],
 \qquad
 \bar S_{\rm vac}(\ell)=\frac{1}{\ell^2-m^2+i0},
 \label{eq:section5-scalar-split}
\end{equation}
with the zero-temperature on-shell density insertion
\begin{equation}
 \bar S_{\rm med}^{(0)}(\ell,\mu)=2\pi i\,\delta(\ell^2-m^2)
 \theta(\ell^0)\theta(\mu-\ell^0).
 \label{eq:section5-density-insertion}
\end{equation}
Substituting Eq.~\eqref{eq:section5-scalar-split} into the fermion triangle
yields the scalar loop integral
\begin{equation}
 \mathcal I(q,p)
 =\sum_{\alpha_1,\alpha_2,\alpha_3\in\{\mathrm{vac},\mathrm{med}\}}
 \int\frac{\dif^4 \ell}{(2\pi)^4}\,
 \bar S_{\alpha_1}(\ell)\bar S_{\alpha_2}(\ell+q)\bar S_{\alpha_3}(\ell-p)
 \equiv \mathcal I_{\rm vac}(q,p) + \mathcal I_{\rm med}(q,p),
 \label{eq:section5-scalar-I-def}
\end{equation}
where $\mathcal I_{\rm vac}$ is the pure vacuum term and $\mathcal I_{\rm med}$
collects all terms containing at least one on-shell medium insertion
$\bar S_{\rm med}^{(0)}$.  After taking the Dirac trace and adding the crossed
graph, the medium part of the triangle retains the unique zero-field tensor
structure
\begin{align}
 {\cal V}^{\mu\nu}_{\rm med}(p,q)
 &=4m\,\epsilon^{\mu\nu\alpha\beta}p_\alpha q_\beta
 \big[\mathcal I_{\rm med}(p,q)+\mathcal I_{\rm med}(q,p)\big]\nonumber\\
 &=8m\,\epsilon^{\mu\nu\alpha\beta}p_\alpha q_\beta\,
 \mathcal I_{\rm med}(q,p),
 \label{eq:section5-medium-tensor}
\end{align}
where the second line uses the exchange symmetry of the on-shell result.

For an axion at rest we take
\begin{equation}
 p=(\omega,0,0,\omega),\qquad
 q=(\omega,0,0,-\omega),\qquad
 \omega=\frac{m_\chi}{2}.
 \label{eq:section5-rest-kinematics}
\end{equation}
For these subthreshold vacuum-photon kinematics ($p^2 = q^2 = 0$,
$0 < m_\chi < 2m$), every term in Eq.~\eqref{eq:section5-scalar-I-def}
containing two or three on-shell medium insertions vanishes identically by
kinematics: placing two adjacent fermion lines on shell,
$\ell^2 = m^2$ and $(\ell - p)^2 = m^2$, requires
$2\ell\cdot p = p^2 = 0$, which has no solution for a massive on-shell fermion
($\ell^0 = \sqrt{\boldsymbol\ell^2 + m^2} > |\boldsymbol\ell|$) and a null
photon ($p^0 = |\mathbf p| > 0$) because
$\ell\cdot p = \omega(E_\ell - |\boldsymbol\ell|\cos\vartheta) > 0$.  Likewise,
putting the two lines adjacent to the axion vertex on shell,
$\ell^2 = m^2$ and $(\ell - k)^2 = m^2$, requires $2m_\chi E_\ell = m_\chi^2$
and hence $E_\ell = m_\chi/2 < m$, which is impossible for $m_\chi < 2m$.
Moreover, when $\mu \le m$ at $T=0$, the step function $\theta(\mu - \ell^0)$
has empty support on $\ell^0 = E_\ell \ge m$, so $\mathcal I_{\rm med} = 0$.

The full vacuum scalar triangle and the three surviving single-insertion
integrals are collected in Appendix~\ref{sec:integral-computations}.  The
result needed in the main text is simply
\begin{equation}
 \mathcal I_{\rm med}
 = J_0^{(0)}(\omega,\mu) + J_-^{(0)}(\omega,\mu) + J_+^{(0)}(\omega,\mu),
 \label{eq:section5-medium-sum}
\end{equation}
where $J_0^{(0)}, J_-^{(0)}, J_+^{(0)}$ (corresponding to the three energy
shifts $0, -\omega, +\omega$ in the propagators) are given in
Eqs.~\eqref{eq:app-zero-T-results}.

For a charged fermion $f$, the corresponding correction to the polarization
amplitude is
\begin{equation}
 \Delta{\cal M}^{\lambda_1\lambda_2}_{\rm med}
 =\varepsilon^{*(\lambda_1)}_\mu(p)
  \varepsilon^{*(\lambda_2)}_\nu(q)\,
  i g_{\chi f}(eQ_f)^2{\cal V}^{\mu\nu}_{\rm med}(p,q).
 \label{eq:section5-medium-amplitude}
\end{equation}
It must be added coherently to the local and vacuum-loop terms in
Eq.~\eqref{eq:section2-total-amplitude}; the decay width then follows from
the same two-body phase space.  This form makes the separation between the
vacuum amplitude and the finite-density correction explicit and avoids
repeating elementary integral reductions in the body of the paper.

\section{Finite-temperature finite-density correction (\texorpdfstring{$B = E = 0$}{B = E = 0})}
\label{sec:finite-temperature-density-correction}

At nonzero temperature (still in the zero-field normalization benchmark
$B = E = 0$) both particle and antiparticle populations contribute.
Equation~\eqref{eq:S11-thermal} gives
\begin{align}
 \mathcal S_{11}(\ell)={}&\frac{i(\slashed{\ell}+m)}{\ell^2-m^2+i0}
 -2\pi(\slashed{\ell}+m)\delta(\ell^2-m^2)
 \left[n_+(E_{\boldsymbol\ell})\theta(\ell^0)
       +n_-(E_{\boldsymbol\ell})\theta(-\ell^0)\right],
 \label{eq:S11-used-finite-T}
\end{align}
where $n_\pm(E)=[e^{\beta(E\mp\mu)}+1]^{-1}$.  Factoring
$\mathcal S_{11}=i(\slashed{\ell}+m)(\bar S_{\rm vac}+\bar S_{\rm med})$, the
finite-temperature statistical kernel generalizing
Eq.~\eqref{eq:section5-density-insertion} is
\begin{equation}
 \bar S_{\rm med}(\ell;T,\mu)=2\pi i\,\delta(\ell^2-m^2)
 \left[n_+(E_{\boldsymbol\ell})\theta(\ell^0)
       +n_-(E_{\boldsymbol\ell})\theta(-\ell^0)\right].
 \label{eq:finite-T-statistical-kernel}
\end{equation}

For the rest-frame on-shell kinematics of
Eq.~\eqref{eq:section5-rest-kinematics}, the complete medium scalar factor is
\begin{equation}
 \mathcal I_{\rm med}(T,\mu)
 = J_0(\omega;T,\mu) + J_-(\omega;T,\mu) + J_+(\omega;T,\mu),
 \label{eq:finite-T-medium-sum}
\end{equation}
with the three reduced single-insertion integrals quoted in
Eqs.~\eqref{eq:app-finite-T-results}.  All two- and three-insertion terms
vanish by the same kinematic proof given below
Eq.~\eqref{eq:section5-rest-kinematics} in
Sec.~\ref{sec: finite density contributions}, since $\ell\cdot p \neq 0$ and
$E_\ell = m_\chi/2 < m$ remain forbidden for both positive- and
negative-energy on-shell fermions when $0 < m_\chi < 2m$.  The thermal
correction has the tensor structure in Eq.~\eqref{eq:section5-medium-tensor}
and must again be added coherently to the local and vacuum-loop amplitudes
before squaring.  In the limit $T\to0$ at fixed $\mu>0$,
$n_+(E)\to\theta(\mu-E)$ and $n_-(E)\to0$, so that
Eq.~\eqref{eq:finite-T-medium-sum} reduces continuously to
Eq.~\eqref{eq:section5-medium-sum}.

The cancellation between the three residues is conveniently made explicit
by introducing $\omega=m_\chi/2$ and the normalized loop factor
\begin{equation}
 F(T,\mu)=F_0
 -m^2\int_m^\infty dE\,
 \frac{2\operatorname{arcosh}(E/m)}{E(E^2-\omega^2)}
 \big[n_+(E)+n_-(E)\big],\qquad
 F_0=\frac{4m^2}{m_\chi^2}f\!\left(\frac{4m^2}{m_\chi^2}\right).
 \label{eq:zero-field-combined-form-factor}
\end{equation}
The combined vacuum and medium scalar triangle is
$\mathcal I = -i F/(32\pi^2 m^2)$, and substituting this into
Eqs.~\eqref{eq:section5-medium-tensor} and \eqref{eq:section5-medium-amplitude}
yields the electron contribution to the effective photon coupling
$e^2 g_{\chi e} F/(4\pi^2 m)$ (matching the sign and normalization of
Eq.~\eqref{eq:section2-loop-coupling}).  This is a zero-field normalization result,
consistent with the earlier thermal analysis \cite{GuptaNayak1997}, rather
than a new magnetic-field approximation.  At $T=0$ and $\mu>m$ its soft limit is
\begin{equation}
 F(0,\mu)\big|_{m_\chi\to0}
 =1-v_F+\frac{m^2}{\mu^2}\operatorname{arctanh}v_F,
 \qquad v_F=\sqrt{1-\frac{m^2}{\mu^2}} .
 \label{eq:zero-field-soft-degenerate-check}
\end{equation}
It tends to one as the Fermi sea empties.  The separate insertion integrals
must reproduce Eq.~\eqref{eq:zero-field-combined-form-factor}; in particular,
their apparent $1/\omega^2$ terms cancel.

\section{Evaluated collinear magnetized benchmark at \texorpdfstring{$T = 0$}{T = 0} and finite density (\texorpdfstring{$E = 0$}{E = 0})}
\label{sec:collinear-benchmark}

A useful first evaluation of the magnetized triangle isolates a purely
magnetic background ($E = 0$, $B \neq 0$) at zero temperature ($T = 0$) and
finite electron chemical potential ($\mu_e > m_e$), keeping full electron
degeneracy and Landau quantization while fixing the external geometry.  We take
an ALP at rest and two photons propagating along opposite directions of the
magnetic field,
\begin{equation}
 k_\chi=(M,\mathbf0),\qquad
 p=(\omega_+,0,0,\kappa),\qquad
 q=(\omega_-,0,0,-\kappa),\qquad
 M=m_\chi=\omega_++\omega_- .
 \label{eq:collinear-geometry}
\end{equation}
The subscripts $\sigma = \pm$ on the photon energies denote circular spin about
the fixed $z$ axis (the parallel-propagation specialization of the general
photon eigenmode index $\lambda$), not helicity about each photon's direction.
The two energies need not coincide.  We use a homogeneous, collisionless
electron gas at $T=0$ ($E=0$) with a static neutralizing background.  The
result below is a local differential rate for the two transverse circular modes
at $\theta_B=0$; $\Gamma$ in this section denotes that channel.
Longitudinal-plasmon channels, an angular integration, and a stellar escape
model are not included in this benchmark.

\subsection{Spectral reduction and occupied-orbital support}

Let $m=m_e$, $b_B=|eB|$ (with the dimensionless field ratio $b = b_B/m_e^2$
used in Sec.~\ref{sec:ns-ultralight-decay} and
Appendix~\ref{sec:appendix-ns-details}), and
$s_e = \operatorname{sgn}(q_e B)$ (matching $s_f$ in
Eq.~\eqref{eq:paper-Landau-levels} for $f=e$, with $q_e=-e$ for electrons).
In a basis of real harmonic-oscillator functions the orbital Landau Hamiltonian
$H_n(\ell)$, the pseudoscalar matrix $A$, the Landau-level spin-degeneracy
projector $D_n$, and the energy projectors $Q_n^\eta(\ell)$ are
\begin{align}
 H_n(\ell)&=\alpha_3\ell-s_e\alpha_2\sqrt{2b_B n}+\beta m,
 & A&=i\beta\gamma_5,\nonumber\\
 Q_n^\eta(\ell)&=\frac12\left(1+\eta\frac{H_n(\ell)}{E_n(\ell)}\right)D_n,
 & E_n(\ell)&=\sqrt{m^2+\ell^2+2b_B n},
 \label{eq:collinear-spectral-projectors}
\end{align}
where $\alpha_i=\gamma^0\gamma^i$, $\beta=\gamma^0$, and the spin-degeneracy
projector is $D_0=\mathcal P_+$ in the spin-polarized lowest Landau level and
$D_n=1$ for $n\geq1$.  Thus $Q_0^\eta$ has rank one and the higher-level
projectors have rank two.  The Hamiltonian resolvent takes the spectral form
\begin{equation}
 G_n(z,\ell)=\sum_{\eta=\pm}\frac{Q_n^\eta(\ell)}{z-\eta E_n(\ell)}.
 \label{eq:collinear-resolvent}
\end{equation}
Since $\{A,H_n\}=0$, the pseudoscalar connects opposite energy signs at the
same Landau orbital.

In the collinear kinematics ($p_\perp=q_\perp=0$), transverse momentum
conservation collapses the three Ritus overlaps in
Eq.~\eqref{eq:paper-Landau-triangle} so that the axion vertex is strictly
diagonal in the Landau index ($n_1=n_3\equiv n$), while each transverse photon
vertex connects adjacent orbitals ($n_2\equiv r = n\pm 1$).  For $i=1,2$,
define the orbital current-overlap matrix
\begin{equation}
 J^i_{nr}=\sum_{a,c=0}^{1}
 \mathcal P_a\alpha_i\mathcal P_c\,
 \delta_{n-a,r-c},\qquad
 \mathcal P_0=\mathcal P_+,\quad\mathcal P_1=\mathcal P_-,
 \label{eq:collinear-current-vertex}
\end{equation}
with terms containing a negative oscillator index omitted.
The transverse current flips spin relative to $q_eB$, so only $r=n\pm1$
survives.  In particular, $\mathcal P_+\alpha_{1,2}\mathcal P_+=0$: retaining
only virtual LLL propagators would remove this transverse decay channel.  Even
in the quantum limit with only the LLL occupied, the adjacent unoccupied
orbital is required as a virtual state.

Evaluating the contour frequency integral over $\ell^0$ before the longitudinal
momentum integral over $\ell$ isolates the occupied-state poles.  Introducing
the three signed intermediate fermion energies
\begin{equation}
 \mathcal E_1 = \eta E_n(\ell), \qquad
 \mathcal E_2 = \zeta E_r(\ell+\kappa), \qquad
 \mathcal E_3 = \eta' E_n(\ell),
 \label{eq:collinear-signed-energies}
\end{equation}
and the zero-temperature occupation change relative to the particle-free
magnetized vacuum, $\delta f(x) = \theta(x)\theta(\mu_e - x)$, partial
fractions yield the three-propagator finite-density frequency-residue kernel
\begin{align}
 W_3(\mathcal E_1,\mathcal E_2,\mathcal E_3)={}&
 \frac{\delta f(\mathcal E_1)}{(\mathcal E_1+\omega_+-\mathcal E_2)(\mathcal E_1+M-\mathcal E_3)}
 +\frac{\delta f(\mathcal E_2)}{(\mathcal E_2-\omega_+-\mathcal E_1)(\mathcal E_2+\omega_--\mathcal E_3)}\nonumber\\
 &+\frac{\delta f(\mathcal E_3)}{(\mathcal E_3-M-\mathcal E_1)(\mathcal E_3-\omega_--\mathcal E_2)}.
 \label{eq:collinear-three-residue-kernel}
\end{align}
The finite-density part of the transverse triangle tensor, with the coupling
factor $e^2g_{\chi e}$ factored out, is therefore
\begin{align}
 \Delta V_{ij}={}&\frac{b_B}{4\pi^2}
 \sum_{n\geq0}\sum_{r=n\pm1}\sum_{\eta,\zeta,\eta'}
 \int d\ell\,
 \operatorname{tr}\!\left[
 A Q_n^\eta(\ell)J^i_{nr}Q_r^\zeta(\ell+\kappa)
 J^j_{rn}Q_n^{\eta'}(\ell)\right]W_3(\mathcal E_1,\mathcal E_2,\mathcal E_3)\nonumber\\
 &+\{i\leftrightarrow j,\ \omega_+\leftrightarrow\omega_-,\
       \kappa\leftrightarrow-\kappa\} .
 \label{eq:collinear-density-triangle}
\end{align}
Here $\eta'=-\eta$ is the only nonzero contribution.  The prefactor
$b_B/(4\pi^2)$ is the guiding-centre degeneracy $b_B/(2\pi)$ times the
longitudinal measure $d\ell/(2\pi)$; no additional spin degeneracy is to be
inserted into the trace.

For the first and third residues the integration is restricted to
$|\ell|<k_{F,n}$, whereas for the middle residue it is
$|\ell+\kappa|<k_{F,r}$, with level Fermi momenta and maximum occupied index
(denoted $n_{\max}$ in Eq.~\eqref{eq:nmax-Landau-occupancy})
\begin{equation}
 k_{F,n}^2=\mu_e^2-m^2-2b_B n,
 \qquad
 N\equiv n_{\max}=\left\lfloor\frac{\mu_e^2-m^2}{2b_B}\right\rfloor .
 \label{eq:collinear-kFn-N}
\end{equation}
Every density term therefore has an occupied
orbital at or below $N$ and a virtual neighbour at or below $N+1$.
The density sum is consequently finite in this geometry.  This is a support
statement, not an assumption that all virtual fermions are occupied.

We evaluate the dispersive continuation of the frequency sum in a domain
where no fermion pair-creation or cyclotron cut is open.  Requiring that none
of the energy denominators in Eq.~\eqref{eq:collinear-three-residue-kernel}
(or in its negative-energy vacuum counterpart below) vanish on the integration
support yields the sufficient cut-free conditions
\begin{equation}
 M<2m,\qquad
 2b_B>2\mu_e\omega_\sigma+2k_{F,0}\kappa
       +|\omega_\sigma^2-\kappa^2|,\qquad \sigma=\pm .
 \label{eq:collinear-no-cut-condition}
\end{equation}
Here $M < 2m$ forbids pair creation ($2E_n \ge 2m > M$), while the second
inequality bounds $|E_r(\ell\pm\kappa) - E_n(\ell)| > \omega_\sigma$ on the
occupied support ($E_n \le \mu_e$, $|\ell| \le k_{F,0}$) and thereby excludes
adjacent-level cyclotron poles.
In this domain the causal boundary values agree in their dispersive part;
the result does not rely on identifying an arbitrary $11$ component with a
retarded vertex across an open cut.  A temporal or longitudinal current
preserves the orbital index, whereas a single transverse current changes it.
The mixed components $V_{0i}$ and $V_{3i}$ with $i=1,2$ therefore vanish.
The vector Ward constraints on this transverse collinear amplitude follow
from the exact selection rule.  This argument does not establish a Ward
identity for an arbitrary oblique truncation.

The particle-free magnetized vacuum tensor $V_{ij}^{\rm vac}$ is given by the
identical orbital sum \eqref{eq:collinear-density-triangle} upon replacing
$W_3(\mathcal E_1,\mathcal E_2,\mathcal E_3)$ by the Dirac-sea kernel
$W_3^{\rm vac}(\mathcal E_1,\mathcal E_2,\mathcal E_3)$ obtained with
$\delta f(x)\to\theta(-x)$:
\begin{align}
 V_{ij}^{\rm vac}={}&\frac{b_B}{4\pi^2}
 \sum_{n\geq0}\sum_{r=n\pm1}\sum_{\eta,\zeta,\eta'}
 \int d\ell\,
 \operatorname{tr}\!\left[
 A Q_n^\eta(\ell)J^i_{nr}Q_r^\zeta(\ell+\kappa)
 J^j_{rn}Q_n^{\eta'}(\ell)\right]W_3^{\rm vac}(\mathcal E_1,\mathcal E_2,\mathcal E_3)\nonumber\\
 &+\{i\leftrightarrow j,\ \omega_+\leftrightarrow\omega_-,\
       \kappa\leftrightarrow-\kappa\} .
 \label{eq:collinear-vacuum-triangle}
\end{align}
Its orbital sum is infinite and must be treated separately from the finite
density support.  Rotation invariance about $\mathbf B$ imposes
$\Delta V_{22}=\Delta V_{11}$ and $\Delta V_{21}=-\Delta V_{12}$, while charge
conjugation additionally forces $V_{11}^{\rm vac}=V_{22}^{\rm vac}=0$ and
$V_{21}^{\rm vac}=-V_{12}^{\rm vac}$.  Contracting the total tensor
$V_{ij} = V_{ij}^{\rm vac} + \Delta V_{ij}$ with the outgoing circular
polarization vectors $\boldsymbol\epsilon_+^*$ and $\boldsymbol\epsilon_-^*$ of
Eq.~\eqref{eq:collinear-circular-proj} below gives
\begin{equation}
 \epsilon_{+i}^*\,V_{ij}\,\epsilon_{-j}^*
 = \frac12\left(V_{11} + V_{22} + i V_{12} - i V_{21}\right)
 = i\left(V_{12}^{\rm vac} + \Delta V_{12} - i\Delta V_{11}\right),
 \label{eq:collinear-circular-projection-step}
\end{equation}
which motivates the dimensionless projected form factors
\begin{equation}
 F_B^{\rm vac}=\frac{4\pi^2m}{\kappa M}V_{12}^{\rm vac},\qquad
 \Delta F_{+-}=\frac{4\pi^2m}{\kappa M}
       \left(\Delta V_{12}-i\Delta V_{11}\right).
 \label{eq:collinear-projected-form-factors}
\end{equation}
The phase convention is fixed independently by the field-free vacuum limit
\begin{equation}
 V_{12}(B=0)=\frac{\kappa M}{4\pi^2 m}\,F_0,
 \qquad
 F_0 = \tau f(\tau).
 \label{eq:collinear-B0-phase}
\end{equation}
For large axion orbital $n$, each heavy level has effective mass
$M_n^2 = m^2 + 2b_B n$ and contributes an anomaly-normalized term proportional
to $2b_B m^2/M_n^4 = a_0/(n+a_0)^2 + O(n^{-3})$, where $a_0=m^2/(2b_B)$.
Summing the tail analytically from $n = N_v + 1$ to $\infty$ yields the
trigamma remainder $a_0\psi_1(N_v+1+a_0)$, which we add after explicit
summation through $N_v$ and check by increasing $N_v$.

\subsection{Photon dispersion and the differential rate}

The final photons must be calculated in the same electron ensemble.
Their density-dependent transverse self-energy follows from the two-residue
sum
\begin{align}
 \Pi^{\rm med}_{ij}(\omega,\kappa)
 ={}&\frac{e^2 b_B}{4\pi^2}\sum_{n,r=n\pm1}\sum_{\eta,\zeta}
 \int d\ell\,
 \operatorname{tr}\!\left[Q_n^\eta J^i_{nr}Q_r^\zeta J^j_{rn}\right]
 \left[\frac{\delta f(\mathcal E_1)}{\mathcal E_1+\omega-\mathcal E_2}
       +\frac{\delta f(\mathcal E_2)}{\mathcal E_2-\omega-\mathcal E_1}\right],
 \label{eq:collinear-photon-self-energy}
\end{align}
with $\mathcal E_1=\eta E_n(\ell)$ and $\mathcal E_2=\zeta E_r(\ell+\kappa)$.
The circular eigenvectors and projected eigenvalues are
\begin{equation}
 \boldsymbol\epsilon_\sigma=\frac{1}{\sqrt 2}\,(1,i\sigma,0),
 \qquad
 \Pi^{\rm med}_\sigma=\Pi^{\rm med}_{11}+i\sigma\Pi^{\rm med}_{12}.
 \label{eq:collinear-circular-proj}
\end{equation}
This finite-density construction is
consistent with the normal-mode approach of Ref.~\cite{BrahmaSchutz2024}.
It also obeys the uniform-vector-potential check
$\Pi^{\rm med}_{ij}(0,0)=0$ and the low-frequency Hall relation
\begin{equation}
 \lim_{\omega\to0}\frac{i\Pi^{\rm med}_{12}(\omega,0)}{\omega}
 =s_e\frac{e^2 n_e}{b_B},\qquad
 n_e=\frac{b_B}{2\pi^2}\sum_{n=0}^{N}(2-\delta_{n0})k_{F,n}.
 \label{eq:collinear-Hall-check}
\end{equation}

We retain the photon vacuum response to leading order in photon derivatives,
but to all orders in the constant field, through the renormalized
Euler--Heisenberg action \cite{Schwinger1951,Adler1971}:
\begin{align}
 \mathcal L_1(B)&=-\frac{m^4}{8\pi^2}
 \int_0^\infty\frac{dt}{t^3}e^{-t}
 \left[b t\coth(b t)-1-\frac{(b t)^2}{3}\right],
 &b&=\frac{b_B}{m^2},\nonumber\\
 K(B)&=1-\frac{1}{B}\frac{\partial\mathcal L_1}{\partial B}.
 \label{eq:collinear-vacuum-photon-kinetic}
\end{align}
For propagation exactly parallel to $\mathbf B$ this multiplies the common
transverse Maxwell operator.  Denoting the inverse photon dispersion function
by $\mathcal D_\sigma$ (distinct from the dressed photon propagator $D_\parallel$
in Sec.~\ref{sec:ns-ultralight-decay}), the mode equations used here are
\begin{equation}
 \mathcal D_\sigma(\omega,\kappa)
 =K(B)(\omega^2-\kappa^2)-\Pi^{\rm med}_\sigma(\omega,\kappa)=0,
 \qquad \omega_+(\kappa)+\omega_-(\kappa)=M .
 \label{eq:collinear-photon-shells}
\end{equation}
The pole residues and outward group velocities are
\begin{equation}
 Z_\sigma=\left.\frac{2\omega}{\partial_\omega \mathcal D_\sigma}\right|_{\mathcal D_\sigma=0},
 \qquad
 v_\sigma=\left.-\frac{\partial_\kappa \mathcal D_\sigma}
                         {\partial_\omega \mathcal D_\sigma}\right|_{\mathcal D_\sigma=0}.
 \label{eq:collinear-residues-velocities}
\end{equation}
The approximation in Eq.~\eqref{eq:collinear-vacuum-photon-kinetic} concerns
the photon vacuum two-point function only.  The triangle and the electron
density part of the photon response retain their full frequency dependence.
Higher photon-derivative corrections and collision widths are not included.

Let $g_L=e^2g_{\chi e}/(4\pi^2m)$ and
$\rho=g_{\chi\gamma\gamma}/g_L$.  For real couplings the allowed
opposite-spin amplitude is
\begin{equation}
 \mathcal M_{+-}=i g_L\kappa M
 \left[\rho+F_B^{\rm vac}+\Delta F_{+-}\right].
 \label{eq:collinear-circular-amplitude}
\end{equation}
The reversed assignment has the same modulus by Bose symmetry and parity.
Rotation about the field forbids the equal-spin pair in this geometry.
Consequently this benchmark gives one photon in each circular eigenmode; it
does not establish an independent same-mode polarization asymmetry.

The radial phase-space delta function supplies $1/(v_++v_-)$.
After the identical-particle factor and the two allowed assignments are
combined, Eq.~\eqref{eq:paper-B-decay-rate} gives
\begin{equation}
 \left.\frac{d\Gamma}{d\Omega}\right|_{\theta_B=0}
 =\frac{\kappa^2Z_+Z_-}{32\pi^2M\omega_+\omega_-(v_++v_-)}
       |\mathcal M_{+-}|^2 .
 \label{eq:collinear-differential-rate}
\end{equation}
Using the zero-field vacuum width, including the same local and Yukawa
couplings, define
\begin{align}
 R_\parallel
 &\equiv\frac{4\pi}{\Gamma_{\rm vac}}
     \left.\frac{d\Gamma}{d\Omega}\right|_{\theta_B=0}
 =\mathcal P_B
   \frac{|\rho+F_B^{\rm vac}+\Delta F_{+-}|^2}{|\rho+F_0|^2},\nonumber\\
 \mathcal P_B
 &=\frac{8\kappa^4Z_+Z_-}{M^2\omega_+\omega_-(v_++v_-)}.
 \label{eq:collinear-rate-ratio}
\end{align}
The factor $\mathcal P_B$ isolates the photon propagation and phase-space
effect.  It tends to unity for vacuum photon modes.  Equation
\eqref{eq:collinear-rate-ratio} is a differential ratio and must not be used
as an angle-integrated magnetized lifetime.

\subsection{Numerical evaluation and interference}

We use the CODATA physical QED coupling $\alpha=1/137.035999084$
\cite{Tiesinga2021CODATA} and take
\begin{equation}
 \mu_e=5m_e,\qquad M=0.4m_e,\qquad b_B=5m_e^2 .
 \label{eq:collinear-reference-point}
\end{equation}
This corresponds to $B\simeq2.2\times10^{14}\,\mathrm G$ and
$M\simeq0.204\,\mathrm{MeV}$.  The occupied orbitals are $n=0,1,2$,
with $k_{F,n}/m_e=\sqrt{24},\sqrt{14},2$.
Solving the two photon shells yields
\begin{align}
 \frac{\omega_+}{m_e}&=0.162856,&
 \frac{\omega_-}{m_e}&=0.237144,&
 \frac{\kappa}{m_e}&=0.203795,\nonumber\\
 Z_+&=0.74822,&Z_-&=1.12079,&
 (v_+,v_-)&=(0.93038,0.96247).
 \label{eq:collinear-reference-modes}
\end{align}
Both residues and group velocities are positive.  The sufficient cyclotron
gap in Eq.~\eqref{eq:collinear-no-cut-condition} has a minimum margin
$5.62m_e^2$, and the axion is below the pair threshold.  The photon virtualities
satisfy $|p_\parallel^2|,|q_\parallel^2|<0.016m_e^2$, specifying the derivative
hierarchy used for the photon vacuum response.

The evaluated vacuum and density form factors are
\begin{equation}
 F_B^{\rm vac}=1.02238104,\qquad
 \Delta F_{+-}=-1.00364546,\qquad
 F_B^{\rm vac}+\Delta F_{+-}=0.01873558,
 \label{eq:collinear-reference-form-factors}
\end{equation}
whereas $F_0=1.01362531$ and $\mathcal P_B=0.98939$.
The density correction decomposes by its occupied orbital as
\begin{equation}
 (\Delta F_0,\Delta F_1,\Delta F_2)
 =(-1.00510273,\ 0.00113835,\ 0.00031892).
 \label{eq:collinear-occupied-decomposition}
\end{equation}
The higher occupied orbitals contribute only a small fraction of the full
density correction, but they act on a residual amplitude already reduced by
a $98\%$ vacuum--density cancellation.

This near-complete cancellation between $F_B^{\rm vac}$ and the occupied-LLL
term $\Delta F_0$ has a simple analytic origin in the soft-mass limit.  In the
limit $M\to 0$ at any nonzero magnetic field $b_B>0$ and $\mu_e>m_e$, every
higher Landau orbital $n\ge 1$ is doubly spin-degenerate ($\mathcal P_+$ and
$\mathcal P_-$) and couples symmetrically to both adjacent virtual levels
$r=n\pm 1$ with opposite chiral weights in $V_{12}$, so its soft anomaly
contribution cancels identically.  Only the unpaired lowest Landau level
($n=0$, spin-polarized onto $\mathcal P_+$ with no $r=-1$ partner) carries the
soft axial anomaly, and its occupied Fermi sea $|\ell|<k_{F,0}$ blocks the
exact fraction $v_{F,0}=k_{F,0}/\mu_e$ of the unit vacuum limit
$F_B^{\rm vac}(M\to 0)=1$:
\begin{equation}
 \lim_{M\to 0}\Delta F_0
 = -\int_0^{k_{F,0}}\frac{m_e^2\,dp_z}{(p_z^2+m_e^2)^{3/2}}
 = -\frac{k_{F,0}}{\mu_e}
 = -v_{F,0}
 = -\sqrt{1-\frac{m_e^2}{\mu_e^2}},
 \qquad
 \lim_{M\to 0}\Delta F_{n\ge 1} = 0,
 \label{eq:collinear-soft-cancellation}
\end{equation}
leaving the soft residual
\begin{equation}
 \lim_{M\to 0}\left(F_B^{\rm vac}+\Delta F_{+-}\right)
 = 1 - v_{F,0}
 = \frac{m_e^2}{\mu_e(\mu_e + k_{F,0})}.
 \label{eq:collinear-soft-residual}
\end{equation}
At the reference point $\mu_e = 5m_e$, Eq.~\eqref{eq:collinear-soft-residual}
gives $1-v_{F,0} = 1-\sqrt{24}/5 = 0.020204$ (verified numerically to
$7\times 10^{-9}$), accounting directly for the $98\%$
cancellation observed at $M=0.4m_e$ (where finite-$M$ dispersion shifts the
residual slightly from $0.02020$ to $0.01874$ and induces small positive
$O(M^2/b_B)$ terms in $\Delta F_1$ and $\Delta F_2$).  At the same photon
shells, retaining only $\Delta F_0$ would give $R_\parallel=2.87\times10^{-4}$
for $\rho=0$; including all occupied orbitals gives $3.38\times10^{-4}$, an
increase of about $18\%$.  The occupied-LLL partial sum is a diagnostic of the
vertex, not an alternative equilibrium calculation in which the higher occupied
electrons have been removed from the photon response.

The dependence on the independent local coupling is substantial:
\begin{equation}
 R_\parallel\simeq
 \begin{cases}
 3.38\times10^{-4},&\rho=0,\\
 0.253,&\rho=1,\\
 3.99,&\rho=-2.
 \end{cases}
 \label{eq:collinear-reference-rate-results}
\end{equation}
Thus the loop-only channel is strongly suppressed, whereas the relative sign
of a local interaction can reverse the trend when the comparison is made to
the corresponding coherent vacuum amplitude.  The local-operator-only
limit is $R_\parallel=\mathcal P_B$; the photon phase-space effect is about
one percent at this point.  There is no universal field enhancement or
suppression independent of the model's two couplings.

\begin{figure}[tbp]
 \centering
 \includegraphics[width=0.85\textwidth]{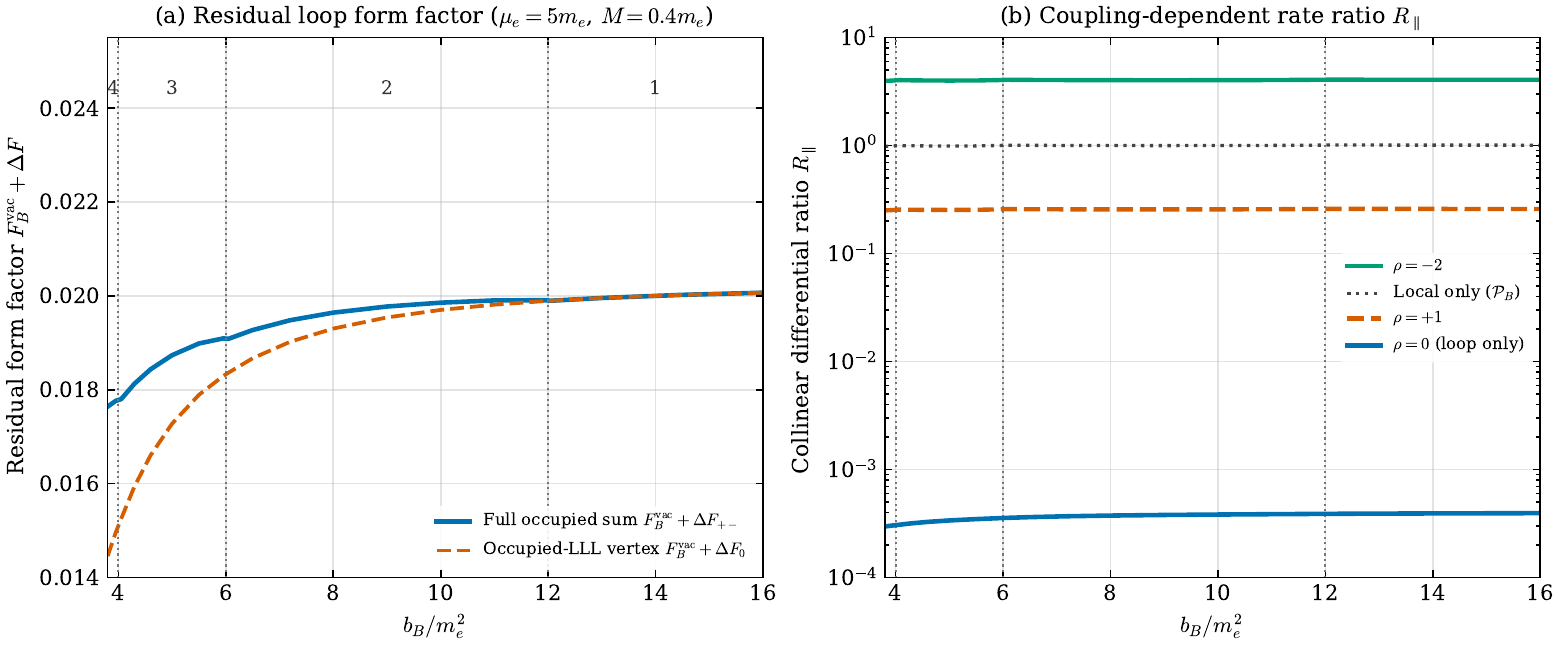}
 \caption{Evaluated collinear benchmark at $T=0$, $\mu_e=5m_e$, and
 $m_\chi=0.4m_e$.  Panel (a) shows the residual loop form factor on the
 physical circular photon shells.  The dashed curve keeps only the occupied
 LLL contribution to the density vertex, with the full vacuum triangle and
 the same photon modes retained.  Panel (b) shows the differential ratio
 in Eq.~\eqref{eq:collinear-rate-ratio} for three local-to-loop coupling
 ratios and for the purely local limit.  Dotted vertical lines mark
 $b_B/m_e^2=4,6,12$, where an orbital reaches the Fermi surface; the numbers
 above panel (a) give the occupied-orbital count away from the crossings.
 The curves are local microscopic rates, not escaping stellar fluxes.}
 \label{fig:collinear-evaluated-benchmark}
\end{figure}

Figure~\ref{fig:collinear-evaluated-benchmark} follows the same calculation
over $3.8\leq b_B/m_e^2\leq16$, resolving up to four occupied orbitals.
The changes of slope at orbital depopulation are obtained from the finite
occupation support rather than inserted into a continuum density ansatz.
All points satisfy Eq.~\eqref{eq:collinear-no-cut-condition}.
The numerical checks include an independent three-dimensional zero-field
triangle, the oscillator-space Hamiltonian and photon overlaps, Bose and
parity transformations, field reversal, the static photon response
($|\Pi_{ij}^{\rm med}(0,0)| < 2\times 10^{-18}$), and the Hall relation
(verified to $10^{-8}$).  At the reference point increasing the density
quadrature from 96 to 192 nodes changes the projected form factor by less than
$10^{-14}$.  Increasing the vacuum cutoff from 256 to 512 after the stated
tail correction changes $F_B^{\rm vac}$ by $2.4\times10^{-9}$.

Because $R_\parallel(\rho=0) \propto |F_B^{\rm vac}+\Delta F_{+-}|^2$ sits on
a $98\%$ cancellation, it is essential to quantify the truncation error from
neglecting higher photon derivatives rather than relying on numerical
convergence checks alone.  Crucially, the triangle amplitudes $F_B^{\rm vac}$
and $\Delta F_{+-}$ and the medium photon self-energy $\Pi^{\rm med}_{ij}$
retain their full frequency and momentum dependence with \emph{no} derivative
truncation; the leading-derivative approximation enters \emph{solely} through
the vacuum photon kinetic factor $K(B) = 1 - c_1(b)$ in
Eq.~\eqref{eq:collinear-vacuum-photon-kinetic}.  Replacing $K(B)$ by the
all-orders-in-$p_\parallel^2$ Tsai vacuum polarization
$K_{\rm Tsai}(p_\parallel^2; b_B)$ for parallel propagation ($p_\perp=0$)
\cite{Tsai1974} at the reference virtualities
$p_\parallel^2 = -0.01501\,m_e^2$ and $q_\parallel^2 = +0.01471\,m_e^2$ yields
\begin{equation}
 K_{\rm Tsai}(p_\parallel^2; b_B) - K(B) = -1.02\times 10^{-6},
 \qquad
 K_{\rm Tsai}(q_\parallel^2; b_B) - K(B) = +1.00\times 10^{-6}.
 \label{eq:collinear-tsai-shift}
\end{equation}
Re-solving the photon shells and re-evaluating $F_B^{\rm vac}$, $\Delta F_{+-}$,
and $\mathcal P_B$ with $K_{\rm Tsai}$ (after analytically cancelling the
removable inter-Landau pole in the combined vacuum-triangle denominators) shifts
the residual form factor $F_B^{\rm vac}+\Delta F_{+-}$ by only
$-5.6\times 10^{-10}$ relative ($\delta F_B^{\rm vac} = -9.64\times 10^{-10}$,
$\delta\Delta F_{+-} = +9.54\times 10^{-10}$) and shifts $R_\parallel(\rho=0)$
by $+2.1\times 10^{-7}$ relative (coming primarily from
$\delta\mathcal P_B/\mathcal P_B = +2.1\times 10^{-7}$).  The one-loop
derivative-expansion error is therefore completely negligible even across the
$98\%$ cancellation.  The leading neglected physics beyond this collisionless
one-loop benchmark consists instead of two-loop QED radiative corrections and
collisional damping.  We estimate the two-loop correction to the
$O(M^2/m_e^2)$ dispersive remainder as
$O[(\alpha/\pi)(M^2/12m_e^2)] \sim 3\times 10^{-5}$ in amplitude (roughly
$0.3\%$ in $R_\parallel(\rho=0)$).  Note that the Fermi-sea blocking term
$1-v_{F,0}$ is a finite-density medium response rather than a vacuum anomaly
coefficient protected by the Adler--Bardeen theorem; a full two-loop evaluation
of this medium response is left for future work, while collisional broadening
requires a finite-width spectral treatment outside the collisionless limit.

\section{Neutron-star realization of the magnetized ALP decay photosphere}
\label{sec:neutron-star-realization}

To connect the microscopic vertices with compact-object phenomenology, this
section and Sec.~\ref{sec:compact-object-emission} outline the general
transport framework for massive ALPs in neutron stars (distinct from the
explicitly evaluated microscopic benchmarks of
Secs.~\ref{sec:collinear-benchmark} and \ref{sec:ns-ultralight-decay}).  The
appropriate target is a generic ALP, for which $m_\chi$,
$g_{\chi\gamma\gamma}$, and $g_{\chi e}$ are independent parameters.  For a
light QCD axion the spontaneous diphoton lifetime is generally too long to
compete with resonant magnetospheric conversion.  By contrast, a heavier ALP
can be produced in a neutron-star environment, cross a dense layer without
decaying, and decay after one or more polarization channels become
kinematically available.

\subsection{Physical domains and validity of the local-equilibrium treatment}

Three neutron-star domains are particularly relevant \cite{Lai2001,HardingLai2006}.
A cold outer crust or envelope has a degenerate electron population and exhibits
strong Landau quantization \cite{Lai2001}.  A strongly magnetized neutron-star
atmosphere combines a supercritical magnetic field with a rapidly falling
electron density and supplies the cleanest setting for a stationary decay
photosphere \cite{LaiHo2002,LaiHo2003}.  A newly born proto-neutron star is
hotter and can produce heavier ALPs efficiently
\cite{Hanhart2001,ForeReddy2020,Jaeckel2018,Diamond2023Fireball}, although its
profiles evolve on cooling timescales and may require an explicitly
time-dependent treatment.  Whereas earlier neutron-star and supernova ALP
analyses \cite{Jaeckel2018,Hook2018,Witte2021,McDonald2023,Diamond2023Fireball}
produce ALPs through Primakoff conversion, bremsstrahlung, or photon
coalescence and let them convert or decay in vacuum outside the star, our
extension resolves the decay while the ALP is still crossing magnetized
finite-density plasma layers.

The equilibrium real-time propagator may be used locally when the microscopic
equilibration length is shorter than the scale on which $B(r)$, $T(r)$, and
$\mu_e(r)$ vary.  It is therefore appropriate in a quasi-stationary envelope
or atmosphere.  A charge-starved gap or a streaming pair cascade is not a KMS
state; there the distribution functions must be evolved with the
Schwinger--Keldysh construction of Appendix~\ref{sec:appendix-EB}.

\subsection{Polarization-dependent opening surfaces}

Let $k^\mu_{\rm loc}(r)=(E_{\chi,\rm loc}(r),\mathbf k_{\rm loc}(r))$ be the
ALP four-momentum in a local orthonormal frame, with
$E_{\chi,\rm loc}=\omega_\chi(\mathbf k_{\rm loc})$.  Substituting the radial
profiles of Eq.~\eqref{eq:ns-profiles} into the mode dispersion relations of
Eq.~\eqref{eq:mode-dependent-threshold} via
$\omega_\lambda(\mathbf p;r)\equiv\omega_\lambda(\mathbf p;B(r),T(r),\mu_e(r))$
and enforcing local three-momentum conservation
$\mathbf q=\mathbf k_{\rm loc}-\mathbf p$, we define for each pair of photon
eigenmodes the threshold function
\begin{equation}
 E_{\mathrm{th},\lambda_1\lambda_2}
 (r,\mathbf k_{\rm loc})=
 \min_{\mathbf p}
 \left[
 \omega_{\lambda_1}(\mathbf p;r)
 +\omega_{\lambda_2}(\mathbf k_{\rm loc}-\mathbf p;r)
 \right],
 \label{eq:NS-threshold-function}
\end{equation}
where the minimization runs over all allowed photon three-momenta $\mathbf p$
(reducing to Eq.~\eqref{eq:decay-opening-radius} once the minimum is also taken
over mode pairs in the rest frame $\mathbf k_{\rm loc}=\mathbf 0$), and the
dispersions and polarization vectors follow from the eigenvalues and
eigenvectors of the magnetized photon self-energy \cite{BrahmaSchutz2024}.  The channel-dependent opening radius is determined
by
\begin{equation}
 E_{\chi,\rm loc}(r_{\rm open}^{\lambda_1\lambda_2})
 =
 E_{\mathrm{th},\lambda_1\lambda_2}
 (r_{\rm open}^{\lambda_1\lambda_2},\mathbf k_{\rm loc}).
 \label{eq:NS-channel-opening-radius}
\end{equation}
The $11$, $12$, and $22$ channels need not open at the same radius.  The
decay region is consequently a set of nested, polarization-selective shells,
not a single scalar-plasma threshold.

The local input to transport is
\begin{equation}
 \Gamma_{\lambda_1\lambda_2}^{\rm loc}
 =\Gamma_{\lambda_1\lambda_2}^{\rm loc}
 \left(r,E_{\chi,\rm loc},\theta_{\chi B}\right),
 \label{eq:NS-local-mode-rate}
\end{equation}
obtained from Eq.~\eqref{eq:paper-B-decay-rate} with the normal-mode
dispersion, residues, and polarization vectors evaluated at the same local
values of $B$, $T$, and $\mu_e$.  This avoids combining a magnetized loop with
an inconsistent vacuum or isotropic phase space.

\subsection{Landau-level structure, interference, and resonances}

The zero-temperature occupation boundary varies along the trajectory as
\begin{equation}
 n_{\max}(r)=
 \left\lfloor
 \frac{\mu_e^2(r)-m_e^2}{2|eB(r)|}
 \right\rfloor .
 \label{eq:NS-nmax-profile}
\end{equation}
Using $B_c=m_e^2/|e|=4.414\times10^{13}\ {\rm G}$, a field
$B=10^{15}\ {\rm G}$ gives $n_{\max}\simeq8$ at $\mu_e=10\ {\rm MeV}$ but
$n_{\max}\simeq8.4\times10^2$ at $\mu_e=100\ {\rm MeV}$
(see Fig.~\ref{fig:astrophysical-impact-benchmarks}(a)).  Discrete
Fermi-surface crossings are therefore most visible in the outer crust and
atmosphere, whereas the deep interior approaches the many-level continuum.
Finite temperature, collisions, and radial gradients smooth the ideal
zero-temperature cusps.

The exact Landau representation also contains transitions between levels
$n$ and $n'$.  When a photon energy approaches $|E_{n'}-E_n|$, the
dispersive triangle can develop a cyclotron feature whose strength and
selection rule depend on the photon mode.  A consistent calculation must
attach a physical damping width to the resonant denominators.  In addition,
the total amplitude is the coherent sum of the local
$g_{\chi\gamma\gamma}$ term and the $g_{\chi e}$-dependent triangle.  Their
relative phase can generate an enhanced shell or a mode-dependent
cancellation, which we refer to as a polarization blind shell.  Absorptive
Landau cuts turn these cancellations into complex, angle-dependent
structures rather than zeros of a single real coupling.

\subsection{Polarized escape, rotation, and general relativity}

Production does not guarantee observability.  A photon emitted in mode
$\lambda$ accumulates an optical depth
\begin{equation}
 \tau_\lambda(E_\gamma,r)=
 \int_r^\infty d\ell\,
 \left[
 \kappa_{\mathrm{abs},\lambda}^{\rm sc}
 +\kappa_{\mathrm{abs},\lambda}^{\rm split}
 +\kappa_{\mathrm{abs},\lambda}^{\rm pair}
 \right],
 \label{eq:NS-polarized-optical-depth}
\end{equation}
where the attenuation coefficients $\kappa_{\mathrm{abs},\lambda}$ (distinct
from the photon momentum $\kappa$ of Sec.~\ref{sec:collinear-benchmark})
describe scattering, magnetic photon splitting, and one-photon pair creation.
The last two processes have strongly polarization-dependent escape energies in
supercritical neutron-star fields \cite{Hu2019}.
Equation~\eqref{eq:decay-photosphere-probability} should therefore be evaluated
mode by mode, with the decay shell required both to be open and to lie outside
the corresponding opacity surface.

A useful escaped polarization asymmetry is
\begin{equation}
 {\cal A}_{\rm pol}^{\rm esc}
 =\frac{P_{11}^{\rm esc}-P_{22}^{\rm esc}}
 {P_{11}^{\rm esc}+P_{22}^{\rm esc}},
 \label{eq:NS-escaped-polarization-asymmetry}
\end{equation}
which need not equal the local asymmetry \eqref{eq:polarization-asymmetry}.
Evaluating ${\cal A}_{\rm pol}^{\rm esc}$ quantitatively requires a full
general-relativistic polarized radiative-transfer calculation incorporating
vacuum-resonance mode conversion, Faraday rotation, magnetic photon splitting,
and Comptonization across a self-consistent magneto-thermal crust and
atmosphere; we leave that transport calculation to future work and evaluate
the microscopic local production polarization explicitly in the boosted
ultralight benchmark of Sec.~\ref{sec:ns-ultralight-decay}
(Table~\ref{tab:ns-density-benchmarks} and
Fig.~\ref{fig:ns-polarization-spectra}(b)).  For a rotating star the natural
differential observable is
\begin{equation}
 \frac{dP_{\gamma\gamma}^{\rm esc}}
 {dE_\gamma\,d\cos\theta_B\,d\phi_{\rm rot}},
 \label{eq:NS-phase-resolved-observable}
\end{equation}
because the line of sight samples different values of
$\theta_{\chi B}$ and a changing polarization basis.  Refraction and
ray-tracing techniques developed for conversion surfaces
\cite{Witte2021,McDonald2023} can be adapted to the two outgoing rays, but the
source term is now the local one-to-two decay rate.  Gravitational redshift,
light bending, possible trapping of slow ALPs, and parallel transport of the
polarization vectors complete the mapping to an observer at infinity.

\subsection{Benchmark strongly magnetized neutron-star calculation}

A controlled first application for a strongly magnetized neutron star
($B_\star = 10^{14}\text{--}10^{15}\,\mathrm{G}$ \cite{Lai2001,HardingLai2006})
uses the leading exterior stationary dipole profile
\begin{equation}
 B(r,\vartheta)=B_\star
 \left(\frac{R_\star}{r}\right)^3
 \sqrt{1+3\cos^2\vartheta},
 \qquad
 R_\star=12\ {\rm km},\qquad
 B_\star=10^{14}\text{--}10^{15}\ {\rm G},
 \label{eq:NS-benchmark-dipole}
\end{equation}
together with parameterized atmosphere profiles $T(r)$ and $\mu_e(r)$ and a
prescribed incident ALP distribution.  While a pure centered dipole supplies
the standard reference geometry for exterior neutron-star magnetospheres, near
the stellar surface ($r \simeq R_\star$, where most of the decay probability
accumulates) higher-order crustal multipoles, magnetospheric twists and
currents, and general-relativistic dipole amplification introduce $O(1)$
modifications that should be included in source-specific modeling
\cite{HardingLai2006}.  This setup separates the decay transfer
function from the model-dependent production rate.  Primakoff production,
photon coalescence, or electron processes proportional to $g_{\chi e}$ can be
folded in subsequently without changing the local decay kernel.

The local photon eigenmodes and their pole residues determine the external
states.  A converged Landau sum then gives
$\Gamma_{\lambda_1\lambda_2}^{\rm loc}$ after both vector Ward identities
have been verified.  The three opening surfaces expose Fermi-level cusps,
cyclotron features, and interference blind shells.  Propagating both photons
with their polarization-dependent optical depths, including redshift and ray
bending, maps this local information to the observer.  Comparison with
isotropic-plasma, vacuum-photon, and local-coupling approximations quantifies
which parts of the signal are genuinely produced by the magnetized medium.
The primary outputs are
$r_{\rm open}^{11,12,22}$,
$dP_{\gamma\gamma}^{\rm esc}/dr$,
$\mathcal A_{\rm pol}^{\rm esc}$, and the phase-resolved spectrum in
Eq.~\eqref{eq:NS-phase-resolved-observable}.  Together they define an
observable magnetized ALP decay photosphere and distinguish the calculation
from conventional one-to-one axion--photon conversion.

\section{Axion production and emission from neutron stars}
\label{sec:compact-object-emission}

The preceding section treated the incident ALP distribution as an external
input.  A prediction for a neutron star requires a second calculation: the
local production spectrum must be propagated out of the dense interior and
then convolved with the in-medium decay probability.  In
a generic ALP theory this step introduces nucleon couplings in addition to the
electron and photon couplings already present in
Eq.~\eqref{eq:general-ALP-lagrangian},
\begin{equation}
 \mathcal L_{\rm source}\supset
 i\chi\sum_{N=n,p}g_{\chi N}\bar N\gamma_5N
 +i g_{\chi e}\chi\bar e\gamma_5e
 +\frac{1}{4}g_{\chi\gamma\gamma}\chi F_{\mu\nu}\widetilde F^{\mu\nu}.
 \label{eq:compact-object-source-lagrangian}
\end{equation}
The three coupling sectors populate the ALP phase space through different
microscopic reactions and need not be related for a generic massive ALP.

For a local process ${\cal P}:i\to f+\chi$, the differential source in the
fluid rest frame has the invariant kinetic form
\begin{align}
 \frac{d\dot n_\chi^{({\cal P})}}{d^3\mathbf k}
 ={}&\frac{1}{2E_\chi(2\pi)^3S_{\cal P}}
 \int\prod_{i}d\Pi_i\prod_f d\Pi_f\,
 (2\pi)^4\delta^{(4)}\!\left(\sum_i p_i-\sum_f p_f-k\right)\nonumber\\
 &\times \overline{|{\cal M}_{\cal P}|^2}
 \prod_i f_i\prod_f(1\pm f_f),
 \label{eq:compact-object-production-rate}\\
 d\Pi_j={}&\frac{d^3\mathbf p_j}{(2\pi)^3\,2E_j}.
 \nonumber
\end{align}
Here $S_{\cal P}$ is the identical-particle symmetry factor and the final
sign is positive for bosons and negative for fermions.  Equation
\eqref{eq:compact-object-production-rate} defines a source function
${\cal S}_\chi(x,k)$ after summing over reactions.  Detailed balance fixes the
inverse rates and is essential when the ALP mean free path is not large
compared with the size of the source.

In a mature neutron star, nucleon--nucleon bremsstrahlung,
$N+N\to N+N+\chi$, is the standard core source when $g_{\chi N}$ is present.
Its normalization is sensitive to nucleon degeneracy, effective masses,
short-range correlations, and multiple scattering; an uncorrected
one-pion-exchange estimate can overstate the emissivity by a substantial
factor under protoneutron-star conditions
\cite{Hanhart2001}.  Once neutrons or protons become superfluid, ordinary
bremsstrahlung is suppressed by the pairing gaps, while pair breaking and
formation provide an additional channel near the critical temperature
\cite{KellerSedrakian2012}.  Electron--ion bremsstrahlung in the degenerate neutron-star crust is the
corresponding source for an electron-coupled ALP, for which a treatment valid
at arbitrary degeneracy and finite ALP mass is available
\cite{CarenzaLucente2021}.  For the light QCD axion these processes primarily
remove energy from the star because the vacuum diphoton lifetime is enormous;
the decay photosphere considered here instead targets generic massive ALPs or
field- and density-catalyzed boosted ultralight axions for which production and
decay can both occur on neutron-star scales.

The hottest neutron-star sources are newly born proto-neutron stars formed in
core-collapse supernovae.  At temperatures of tens of MeV, nucleon
bremsstrahlung produces a broad thermal spectrum.  If thermal pions are
abundant in hot dense nuclear matter \cite{ForeReddy2020}, the reaction
$\pi^-+p\to n+\chi$ provides an additional, harder component whose size is a
diagnostic of the uncertain pion population at supranuclear density.
Independently, $g_{\chi\gamma\gamma}$ produces ALPs through Primakoff
scattering and photon coalescence.  The latter becomes important for masses
comparable with the plasma temperature and enters core-collapse
proto-neutron-star analyses of heavy ALPs \cite{Jaeckel2018,Diamond2023Fireball}.

Production alone does not determine the escaping luminosity.  Define the ALP
absorption optical depth along an outward ray by
\begin{equation}
 \tau_\chi^{\rm abs}(E_\chi,r)=
 \int_r^\infty d\ell\,
 \frac{\Gamma_\chi^{\rm abs}(E_\chi,\ell)}{v_\chi(E_\chi,\ell)}.
 \label{eq:ALP-absorption-optical-depth}
\end{equation}
For $\tau_\chi^{\rm abs}\ll1$ the ALPs free-stream and the volume emissivity
is the appropriate source.  At larger couplings the inverse reactions trap
them; the emergent spectrum is then controlled by an energy-dependent
axionsphere defined, conventionally, by
$\tau_\chi^{\rm abs}(E_\chi,r_\chi)=2/3$.  The same in-medium corrections that
alter the production rate alter the axionsphere and its decoupling
temperature, so a vacuum one-pion-exchange opacity is not a consistent
substitute for the corrected rate \cite{Hanhart2001}.

Gravity provides a second filter.  In a static metric
$ds^2=-e^{2\Phi(r)}dt^2+g_{rr}dr^2+r^2d\Omega^2$, the conserved energy is
\begin{equation}
 E_\infty=e^{\Phi(r)}E_{\chi,\rm loc}.
 \label{eq:ALP-gravitational-redshift}
\end{equation}
A massive ALP reaches infinity only when $E_\infty\geq m_\chi$ in the absence
of further scattering.  The sub-escape part of the spectrum can remain bound
to the remnant and decay on much longer time scales, producing delayed heating
or photons rather than a prompt burst.  This possibility is particularly
relevant when $m_\chi$ is comparable with the protoneutron-star temperature
\cite{Bose2026BoundALP}.  It is distinct from microscopic trapping: a particle
may have a mean free path larger than the stellar radius and nevertheless be
gravitationally bound.

The source and the decay photosphere are joined by a compact transfer
equation.  With ${\cal P}^{\rm esc}_{\lambda_1\lambda_2}(x,k)$ denoting the
mode-resolved probability in Eq.~\eqref{eq:decay-photosphere-probability}, now
evaluated along the ray launched from $x$, the escaped event rate is
schematically
\begin{align}
 \dot N_{\gamma\gamma}^{\rm esc}(t_\infty)
 ={}&\int_{\Sigma_t}d^3x\sqrt{\gamma}
 \int\frac{d^3\mathbf k}{(2\pi)^3}
 {\cal S}_\chi(x,k)\,
 e^{-\tau_\chi^{\rm abs}(x,k)}
 \Theta(E_\infty-m_\chi)
 \sum_{\lambda_1,\lambda_2}
 {\cal P}^{\rm esc}_{\lambda_1\lambda_2}(x,k),
 \label{eq:source-to-diphoton-transfer}
\end{align}
where the local-to-asymptotic time and energy redshifts are understood in the
definitions of the source and observed rate.  This formula displays the new
physical separation: the production kernel fixes where and with what spectrum
ALPs are born; the absorption and gravitational factors determine which ALPs
reach the outer layers; and the magnetized decay kernel fixes where each
polarization channel opens and whether both photons escape.

Within the neutron-star population, two evolutionary stages play complementary
roles.  A hot, newly born proto-neutron star maximizes the thermal production
rate and supplies MeV-scale ALP energies across a strongly magnetized, rapidly
evolving envelope.  A mature, strongly magnetized neutron star is colder and
carries a smaller thermal core luminosity, but its ordered supercritical field
and quasi-stationary outer crust and atmosphere provide a far cleaner
polarization and finite-density analyzer.

The resulting observable is not simply an additional cooling luminosity.  A
source concentrated in an opaque core can feed an outer decay shell in which
the two photon modes open at different radii.  The convolution in
Eq.~\eqref{eq:source-to-diphoton-transfer} can therefore produce a prompt or
delayed spectrum with energy-dependent polarization, angular anisotropy, and
shell structure.  This source-to-decay transfer function is the natural
extension of existing proto-neutron-star and supernova calculations, which
generally apply vacuum decay only after the ALP has left the star.

\section{Ultralight axi-Higgs emission in anomalous Abelian models}
\label{sec:ultralight-anomalous-abelian}

The ultralight regime requires a reorganization of the observable problem.
For the massive ALPs considered above, a finite decay length can place the
diphoton vertex inside a stellar envelope or magnetosphere.  When
$m_\chi$ lies in the sub-eV range, the $m_\chi^3$ suppression of the vacuum
width makes the particle effectively stable on compact-object and often on
cosmological length scales.  Production in the hot or degenerate source can
nevertheless remain efficient because the energy of a thermally emitted ALP
is set by the temperature or a Fermi-surface energy transfer, not by its rest
mass.  The relevant chain is then production, free streaming or trapping,
and possible one-to-one conversion into a photon rather than local decay into
two photons.

This separation is particularly natural in anomalous Abelian extensions of
the Standard Model.  In a minimal notation, let $B_\mu$ be the gauge field of
an anomalous $U(1)_B$ and let the Stueckelberg field $\theta_b$ shift so that
\begin{equation}
 \mathcal L_{B,\theta_b}\supset
 \frac12(\partial_\mu\theta_b - M_1 B_\mu)^2
 +\frac{\theta_b}{4M_1}\sum_I C_I F^I_{\mu\nu}\widetilde F_I^{\mu\nu}
 +\mathcal L_{\rm GCS}.
 \label{eq:anomalous-U1-stueckelberg-sector}
\end{equation}
The Wess--Zumino coefficients $C_I$, together with the generalized
Chern--Simons terms, cancel the gauge variation of the chiral fermion
determinant.  After symmetry breaking, $\theta_b$ mixes with the phases of the
charged Higgs fields, leaving one or more gauge Goldstone modes and, in the
minimal case, one physical CP-odd particle, the axi-Higgs
\cite{CorianoIrgesMorelli2008,CorianoGuzzi2010}.  This is a particle in the
spectrum and must not be identified with the anomaly pole of a current
correlator.

The essential mixing can be displayed with one Higgs phase $\eta$ and vacuum
expectation value $v_\phi$.  Defining
\begin{equation}
 \mu_B=g_Bq_\phi v_\phi,
 \qquad M_B=\sqrt{M_1^2+\mu_B^2},
 \qquad
 G=\frac{M_1\theta_b+\mu_B\eta}{M_B},
 \qquad
 \chi=\frac{\mu_B\theta_b-M_1\eta}{M_B},
 \label{eq:axi-Higgs-rotation}
\end{equation}
the field $G$ is absorbed by the massive vector while $\chi$ is gauge
invariant and remains physical.  The two-Higgs construction has a larger
orthogonal rotation but the same structure.  A gauge-invariant periodic
interaction may be parameterized by
\begin{equation}
 V_{\rm br}(\chi)=\Lambda_{\rm br}^4
 \left[1-\cos\!\left(\frac{\chi}{\sigma_\chi}\right)\right],
 \qquad
 \sigma_\chi=\frac{v_\phi M_1}{M_B},
 \qquad
 m_\chi^2=\frac{\Lambda_{\rm br}^4}{\sigma_\chi^2}.
 \label{eq:axi-Higgs-periodic-mass}
\end{equation}
The amplitude $\Lambda_{\rm br}^4$ is determined by the dynamics that break
the residual shift symmetry, whereas the anomaly coefficients and mixing
angles determine the gauge couplings.  Consequently $m_\chi$ is not fixed by
$g_{\chi\gamma\gamma}$ as it is for the QCD axion.  An ultralight mass can
therefore coexist with Wess--Zumino and fermionic interactions that are large
enough to be tested astrophysically
\cite{CorianoGuzzi2010,CorianoGaugedAxion2010,CorianoLionetti2026}.

For a general neutral-sector rotation, write the physical field as
\begin{equation}
 \chi = O_{b\chi}\theta_b + \sum_i O_{i\chi}\eta_i .
 \label{eq:axi-Higgs-general-rotation}
\end{equation}
In the convention of
Eq.~\eqref{eq:general-ALP-lagrangian}, its leading visible couplings have the
schematic microscopic form
\begin{equation}
 g_{\chi\gamma\gamma}^{\rm WZ}
 =\frac{O_{b\chi}C_{\gamma\gamma}}{M_1},
 \qquad
 g_{\chi f}=m_f\sum_i\frac{c_{fi}O_{i\chi}}{v_i},
 \label{eq:axi-Higgs-effective-couplings}
\end{equation}
where $C_{\gamma\gamma}$ includes the rotation from gauge to photon mass
eigenstates and $c_{fi}$ specifies the phase in the fermion mass operator.
Quark couplings must subsequently be matched to nucleon matrix elements.
Equation~\eqref{eq:axi-Higgs-effective-couplings} is not an additional local
approximation to the amplitude: the Wess--Zumino term must still be combined
coherently with the mass-dependent triangle using the same anomaly-routing
prescription as in Sec.~\ref{sec:vacuum-two-photon}.  Stellar bounds therefore
constrain physical combinations of $M_1$, the anomaly coefficients, the Higgs
vacuum expectation values, and the mixing matrix rather than
$m_\chi$ alone.

For $m_\chi\ll T$ the source function introduced in
Eq.~\eqref{eq:compact-object-production-rate} approaches its massless
phase-space limit.  The local energy emissivity is
\begin{equation}
 Q_\chi(x)=\int\frac{d^3\mathbf k}{(2\pi)^3}
 E_\chi\,{\cal S}_\chi(x,k)
 =Q_{NN}^{\rm brems}+Q_{\rm PBF}+Q_{eI}^{\rm brems}
 +Q_{\rm Prim}+\cdots,
 \label{eq:ultralight-total-emissivity}
\end{equation}
up to corrections of order $m_\chi^2/E_\chi^2$.  Nucleon bremsstrahlung and pair breaking and formation (PBF) probe the matched
quark and nucleon couplings;
electron--ion bremsstrahlung probes the Higgs-phase component of
$g_{\chi e}$; and Primakoff production probes the completed photon vertex.
These processes underlie isolated neutron-star cooling constraints on light
pseudoscalars \cite{KellerSedrakian2012,Buschmann2022}.  If the anomalous
vector is much heavier than the temperature and chemical potential, it is
integrated out and only suppressed higher-dimensional source operators
remain.  A light vector portal would instead have to be retained as a
propagating in-medium degree of freedom and lies beyond the single-ALP
transport problem considered here.

For a spherically symmetric background, a convenient redshifted luminosity is
\begin{equation}
 L_\chi^\infty
 =4\pi\int dr\,r^2\sqrt{g_{rr}}\,e^{2\Phi(r)}
 Q_\chi(r)\,e^{-\tau_\chi^{\rm abs}(r)}.
 \label{eq:ultralight-redshifted-luminosity}
\end{equation}
The two factors of $e^{\Phi}$ account for energy redshift and time dilation.
In the free-streaming regime this luminosity provides an additional cooling
channel.  At larger couplings, inverse bremsstrahlung and inverse Primakoff
processes drive the system toward an axion decoupling sphere, and the escaping
spectrum is set by that decoupling layer.  Since a thermally emitted ultralight ALP is
relativistic, gravitational binding is negligible for the bulk of this
spectrum, in contrast to the massive low-velocity component discussed in
Sec.~\ref{sec:compact-object-emission}.

\begin{figure}[tbp]
 \centering
 \includegraphics[width=0.95\textwidth]{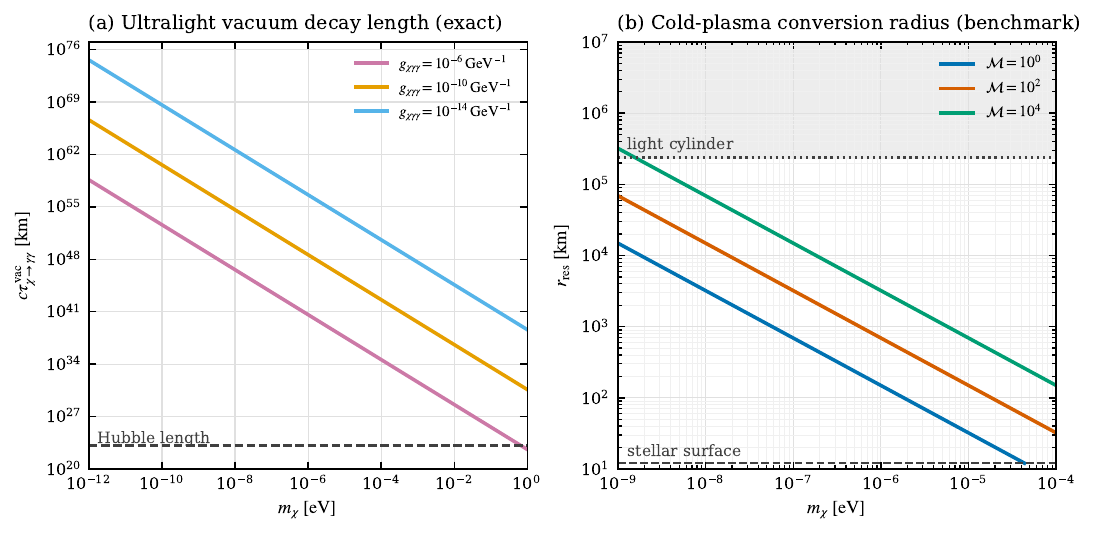}
 \caption{Diagnostics for an ultralight axi-Higgs.  Panel (a) shows the exact
 vacuum proper decay length from the local diphoton operator.  Even a large
 benchmark coupling gives a cosmological length through most of the sub-eV
 range.  Panel (b) shows a cold-plasma conversion benchmark obtained from
 $\omega_p=m_\chi$ and
 $n_e(r)={\cal M}n_{\rm GJ}(R_\star)(R_\star/r)^3$, where ${\cal M}$ is the
 magnetospheric pair multiplicity and $n_{\rm GJ}$ is the Goldreich--Julian
 charge density, with $B_\star=10^{14}\,\mathrm G$, $P=5\,\mathrm s$, and
 $R_\star=12\,\mathrm{km}$.  The shaded region lies outside the light
 cylinder.  The conversion radii are illustrative: a realistic magnetized
 calculation must use the mode-dependent polarization tensor, vacuum
 polarization, radiation fields, and absorption.}
 \label{fig:ultralight-anomalous-u1-diagnostics}
\end{figure}

Figure~\ref{fig:ultralight-anomalous-u1-diagnostics}(a) shows why the
vacuum-width diphoton photosphere is not the appropriate ultralight observable
in an unmagnetized or rest-frame plasma.  In addition to the enormous vacuum
lifetime, an isotropic dense plasma forbids the rest-frame decay into two
propagating modes because $m_\chi$ lies below the sum of their plasma gaps.
(As demonstrated explicitly in Sec.~\ref{sec:ns-ultralight-decay}, however,
supercritical QED vacuum birefringence $n_{\parallel,\perp} > 1$ in a strongly
magnetized neutron star reverses the dispersion sign for a boosted ultralight
axion above the plasma--QED crossover $\omega_{\mathrm{cr}}$, reopening
on-shell $\chi\to\gamma\gamma$ decay even as $m_\chi\to 0$.)  In the
isotropic/unmagnetized plasma domain, one photon leg can instead be supplied
coherently by the macroscopic magnetic field, producing axion--photon mixing
\cite{RaffeltStodolsky1988}.  The retarded mixing kernel is
\begin{equation}
 \Pi_{\chi\gamma}^{\mu}(k;r)
 =g_{\chi\gamma\gamma}^{\rm WZ}
 \widetilde F_{\rm ext}^{\mu\nu}(r)k_\nu
 +\Pi_{\chi\gamma,\rm loop}^{\mu}
   (k;B(r),T(r),\mu_e(r)),
 \label{eq:ultralight-retarded-mixing-kernel}
\end{equation}
where the second term is obtained from the same anomaly-consistent fermion
sector used for the diphoton vertex in
Eq.~\eqref{eq:paper-coordinate-B-triangle} (with its explicit all-Landau-level
and finite-density LLL evaluation given in
Sec.~\ref{subsec:ns-dipole-comparison},
Eqs.~\eqref{eq:ns-Pi-1to1}--\eqref{eq:ns-geff-1to1}).  It contains the
density, Landau-level, and absorptive information that is lost when the
interaction is replaced by a vacuum constant.

To obtain the spatial propagation equation from the coupled Klein--Gordon and
Maxwell equations along a ray parameterized by path length $s$,
\begin{align}
 \left(\partial_s^2 + \omega^2 - m_\chi^2\right)\chi
 &= -\varepsilon_{\lambda\mu}^{*}\,\Pi_{\chi\gamma}^{\mu}\,A_\lambda,
 \nonumber\\
 \left(\partial_s^2 + \omega^2 - \Pi_\lambda\right)A_\lambda
 &= -\varepsilon_{\lambda\mu}\,\Pi_{\chi\gamma}^{\mu *}\,\chi,
 \label{eq:ultralight-coupled-wave-eqs}
\end{align}
we work in the relativistic WKB approximation ($\omega \gg m_\chi$ and
$\omega^2 \gg |\operatorname{Re}\Pi_\lambda|$, with background profiles varying
slowly over a wavelength $\omega^{-1}$).  Factoring out the fast carrier wave
$(A_\lambda,\chi)\propto e^{-i\omega(t-s)}$ replaces
$\partial_s^2 + \omega^2 \simeq 2i\omega\,\partial_s$
\cite{RaffeltStodolsky1988,LaiHo2002,Witte2021}.  Retaining only the photon
eigenmode $\lambda$ coupled to $\chi$ (the O-mode in a strong magnetic field,
neglecting mode-mode mixing with the orthogonal X-mode away from vacuum--plasma
polarization crossings) yields the non-Hermitian two-level propagation problem
\begin{equation}
 i\frac{d}{ds}
 \begin{pmatrix}A_\lambda\\ \chi\end{pmatrix}
 =
 \begin{pmatrix}
 -\operatorname{Re}\Pi_\lambda/(2\omega)-i\Gamma_\lambda/2
 &\Delta_{\chi\lambda}\\
 \Delta_{\chi\lambda}^{*}
 &-m_\chi^2/(2\omega)-i\Gamma_\chi/2
 \end{pmatrix}
 \begin{pmatrix}A_\lambda\\ \chi\end{pmatrix},
 \qquad
 \Delta_{\chi\lambda}
 =\frac{\varepsilon_{\lambda\mu}^{*}
 \Pi_{\chi\gamma}^{\mu}}{2\omega},
 \label{eq:ultralight-mixing-evolution}
\end{equation}
where $\Gamma_\lambda = -\operatorname{Im}\Pi_\lambda/\omega$ and $\Gamma_\chi$
are the local photon-mode and ALP damping (absorption) widths along the ray.
The resonance condition is therefore
\begin{equation}
 m_\chi^2=\operatorname{Re}\Pi_\lambda(\omega,\mathbf k;r),
 \label{eq:ultralight-mode-resonance}
\end{equation}
not simply $m_\chi=\omega_p$ in a magnetized anisotropic plasma.  In the
weak-damping, isolated-crossing limit, write
$\Delta_\chi=-m_\chi^2/(2\omega)$ and
$\Delta_\lambda=-\operatorname{Re}\Pi_\lambda/(2\omega)$.  The local
conversion probability then takes the Landau--Zener form
\begin{equation}
 P_{\chi\to\gamma_\lambda}
 \simeq1-\exp\!\left[-\frac{2\pi|\Delta_{\chi\lambda}|^2}
 {|d(\Delta_\chi-\Delta_\lambda)/ds|_{\rm res}}\right],
 \label{eq:ultralight-Landau-Zener}
\end{equation}
with the full density-matrix evolution required for overlapping resonances or
strong damping.  Figure~\ref{fig:ultralight-anomalous-u1-diagnostics}(b)
illustrates only the cold isotropic estimate.  Strong-field neutron-star
radiation and QED vacuum polarization can create additional resonances even for
very light masses \cite{Bondarenko2023}, while the exact finite-density loop
can shift the mixing, generate phases, and produce mode-dependent cancellation
points.

This regime leads to a clear hierarchy of neutron-star observables.  In
isolated neutron stars, invisible free streaming changes the cooling curve; in
newly born proto-neutron stars it modifies the burst energy budget; and in
strongly magnetized neutron stars the escaping ALP flux may reconvert into a
phase-dependent, polarized photon signal or decay directly through strong-field
and finite-density catalysis.  The photon energy in these channels tracks the
energy of the emitted ALP, typically keV to MeV for thermal production, and not
the ultralight rest mass.  Radio lines at $\omega\simeq m_\chi$ instead
describe conversion of a cold dark-matter or coherent misalignment population
and are a separate source problem \cite{Hook2018,Witte2021}.  This distinction
prevents thermal emission from being incorrectly interpreted as monochromatic
radiation at the Compton frequency.

The anomalous Abelian model can therefore be tested through the map
\begin{equation}
 \{M_1,g_Bq_\phi v_\phi,C_I,O_{i\chi},\Lambda_{\rm br}\}
 \longrightarrow
 \{m_\chi,g_{\chi\gamma\gamma},g_{\chi e},g_{\chi N}\},
 \label{eq:ultralight-microscopic-map}
\end{equation}
using Eqs.~\eqref{eq:axi-Higgs-periodic-mass} and
\eqref{eq:axi-Higgs-effective-couplings}, followed by both the cooling
luminosity and the magnetospheric transfer functions.  The central payoff is a
unified anomaly-consistent treatment: the heavy regime tests the two-photon
decay kernel, whereas the ultralight regime tests both the
one-background-photon limit and, for boosted axions in a strongly magnetized
neutron-star envelope and magnetosphere, the QED-birefringence- and
finite-density-catalyzed two-photon decay evaluated explicitly at tree level
and one loop in the next section.

\section{Ultralight ALP decay in strongly magnetized neutron stars: tree level, one loop, and finite-density effects}
\label{sec:ns-ultralight-decay}

Section~\ref{sec:ultralight-anomalous-abelian} showed that an ultralight
pseudoscalar at rest has a cosmologically long diphoton lifetime in vacuum,
because its rest-frame width scales as $m_\chi^3$.  In a strongly magnetized
neutron star, where the surface magnetic field
$B_\star \sim 10^{14}\text{--}10^{15}\,\mathrm{G}$ exceeds the critical
Schwinger field $B_c = m_e^2/|e| = 4.414\times 10^{13}\,\mathrm{G}$, the
kinematics change qualitatively whenever the ultralight ALP is relativistic
($\omega_\chi \gg m_\chi$), as is automatically the case for thermal emission
from a neutron-star crust, core, or newly born proto-neutron-star interior.
Because one-loop QED vacuum polarization renders magnetized photons subluminal
($n_\lambda > 1$, so their four-momenta are spacelike), the radiative decay
$\chi(k)\to\gamma(p,\lambda_1)+\gamma(q,\lambda_2)$ becomes kinematically open
even in the strict massless limit $m_\chi \to 0$
\cite{Mikheev1999,MikheevNarynskaya2006,HaackSchmidt1999}.

In this section we evaluate the decay of a boosted ultralight ALP in a
strongly magnetized neutron star explicitly at both tree level and one loop,
placing the finite-density and finite-temperature electron-plasma contributions
on equal footing with all-orders QED vacuum birefringence.  We retain the
finite-$b$ Landau structure of the one-particle-irreducible (1PI) electron
triangle, compute the self-consistent finite-frequency Tsai vacuum polarization
and lowest-Landau-level (LLL) plasma dispersion at finite $\mu_e$ and $T$,
evaluate the charge-conjugation-breaking pure-LLL O+O channel at finite
$\omega_\chi$ and $T$, and unify the 1PI triangle with both collinear and
non-collinear one-particle-reducible (1PR) virtual-photon-mixing channels
$\chi\to\gamma_\parallel^*\to\gamma\gamma$.  We frame the model dependence
explicitly in terms of the low-energy effective diphoton coupling
$g_{\chi\gamma\gamma}^{\mathrm{eff}}$, separate Compton-opaque dense crustal
layers (local energy deposition) from the optically thin dipole magnetosphere
(including Adler photon splitting, varying dipole pitch angle, Schwarzschild
general-relativistic compactness, and surface condensation caveats), and
compare the resulting absolute photon luminosities and fluxes against existing
hard-X-ray and gamma-ray neutron-star bounds.

\subsection{Neutron-star photon eigenmodes: all-orders QED vacuum polarization and finite-density plasma dispersion}
\label{subsec:ns-photon-modes}

Consider a constant background magnetic field $\mathbf B = B\hat{\mathbf z}$
parameterized by the dimensionless intensity ratio
\begin{equation}
 b \equiv \frac{|eB|}{m_e^2} = \frac{B}{B_c}.
 \label{eq:ns-b-def}
\end{equation}
Below the electron--positron pair threshold ($\omega\sin\theta < 2m_e$, where
$\theta$ is the propagation angle relative to $\mathbf B$), the static vacuum
photon response is governed to all orders in $b$ by the renormalized
Euler--Heisenberg effective Lagrangian \cite{Schwinger1951,Adler1971},
\begin{equation}
 \mathcal L_{\mathrm{tot}} = -\mathcal F + \mathcal L_1(\mathcal F,\mathcal G),
 \label{eq:ns-Ltot}
\end{equation}
written in terms of the two electromagnetic invariants
\begin{equation}
 \mathcal F = \frac{1}{4}F_{\mu\nu}F^{\mu\nu} = \frac{1}{2}\!\left(\mathbf B^2 - \mathbf E^2\right),
 \qquad
 \mathcal G = \frac{1}{4}F_{\mu\nu}\widetilde F^{\mu\nu} = -\mathbf E\cdot\mathbf B.
 \label{eq:ns-invariants}
\end{equation}
Expanding $\mathcal L_{\mathrm{tot}}$ to quadratic order in the radiation field
$f_{\mu\nu}$ around the purely magnetic background defines three
field-dependent susceptibilities:
\begin{equation}
 c_1(b) = \left.\frac{\partial\mathcal L_1}{\partial\mathcal F}\right|_{\mathbf E=0},
 \qquad
 c_2(b) = \left.\frac{\partial^2\mathcal L_1}{\partial\mathcal F^2}\right|_{\mathbf E=0},
 \qquad
 c_3(b) = \left.\frac{\partial^2\mathcal L_1}{\partial\mathcal G^2}\right|_{\mathbf E=0}.
 \label{eq:ns-eh-derivatives}
\end{equation}
Their proper-time integral representations are collected in
Appendix~\ref{sec:appendix-ns-details}.  In the weak-field regime ($b \ll 1$),
they reduce to the classic quartic coefficients
\begin{equation}
 c_1(b) \simeq \frac{2\alpha}{45\pi}\,b^2,
 \qquad
 B^2 c_2(b) \simeq \frac{4\alpha}{45\pi}\,b^2,
 \qquad
 B^2 c_3(b) \simeq \frac{7\alpha}{45\pi}\,b^2.
 \label{eq:ns-eh-weak}
\end{equation}
In the supercritical neutron-star regime ($b \gg 1$), the two birefringence
parameters separate cleanly:
\begin{equation}
 B^2 c_2(b) \longrightarrow \frac{\alpha}{3\pi},
 \qquad
 B^2 c_3(b) \simeq \frac{\alpha}{3\pi}\,b.
 \label{eq:ns-eh-strong}
\end{equation}
Whereas $B^2 c_2$ saturates at $O(\alpha/\pi)$, the parallel-electric
susceptibility $B^2 c_3$ grows linearly with $B/B_c$.

In the outer crust, atmosphere, or envelope of a strongly magnetized neutron
star, the cyclotron scale $\omega_B = b m_e$ lies in the multi-MeV range, well
above the sub-MeV photon energies of interest.  Transverse electron motion is
therefore suppressed, and the leading plasma polarization tensor aligns with
the same longitudinal eigenvector as the $c_3$ vacuum contribution.  The
covariant inverse photon propagator takes the diagonal form
\begin{align}
 \mathcal D^{\mu\nu}(p) ={}& -\left[1 - c_1(b)\right]\!\left(p^2 g^{\mu\nu} - p^\mu p^\nu\right)
 + c_2(b)\,\left(F^{\mathrm{ext}} p\right)^\mu \left(F^{\mathrm{ext}} p\right)^\nu
 \nonumber\\
 &+ \left[c_3(b) - \frac{\omega_{p,\mathrm{eff}}^2(\omega,\theta)}{B^2 \omega^2}\right]
 \left(\widetilde F^{\mathrm{ext}} p\right)^\mu \left(\widetilde F^{\mathrm{ext}} p\right)^\nu,
 \label{eq:ns-covariant-inv-prop}
\end{align}
where the self-consistent magnetized plasma frequency follows from the soft
limit of the real-time electron bubble derived in
Appendix~\ref{sec:appendix-ns-details}.  At zero temperature with occupied
Landau levels $0 \le n \le n_{\max}$, the perpendicular plasma frequency is
\begin{equation}
 \omega_p^2(\mu_e, b)
 = \frac{2\alpha}{\pi}\,b\,m_e^2
 \sum_{n=0}^{n_{\max}} (2 - \delta_{n0})\,v_{F,n},
 \qquad
 v_{F,n} = \sqrt{1 - \frac{m_e^2 + 2|eB|n}{\mu_e^2}},
 \label{eq:ns-multi-LL-wp}
\end{equation}
which in the strongly quantizing LLL domain ($\mu_e^2 < m_e^2 + 2|eB|$,
extending up to $\mu_e = 3.48\,\mathrm{MeV}$ at $B = 10^{15}\,\mathrm{G}$)
simplifies to
\begin{equation}
 \omega_p^2(\mu_e, b) = \frac{2\alpha}{\pi}\,b\,v_F\,m_e^2,
 \qquad
 n_e = \frac{b\,m_e^2\,k_F}{2\pi^2},
 \qquad
 k_F = \sqrt{\mu_e^2 - m_e^2},
 \label{eq:ns-LLL-wp}
\end{equation}
with Fermi velocity $v_F = k_F/\mu_e$.  At oblique angles and finite photon
energy or temperature, the LLL medium bubble \eqref{eq:appB-B0-med} supplies
the dispersive replacement
\begin{equation}
 \omega_{p,\mathrm{eff}}^2(\omega,\theta; B, T, \mu_e)
 = -\frac{2\alpha b\,m_e^2}{\pi\sin^2\theta}\,
 \Delta\mathcal I_{\mathrm{LLL}}^{\mathrm{med}}(\omega,\omega\cos\theta; T, \mu_e),
 \label{eq:ns-wp-eff-exact}
\end{equation}
which at $T = 0$ and $\omega \ll m_e$ reduces to the relativistic longitudinal
plasma response
\begin{equation}
 \omega_{p,\mathrm{eff}}^2(\omega\to 0,\theta; B, T=0, \mu_e)
 = \frac{\omega_p^2}{1 - v_F^2\cos^2\theta}.
 \label{eq:ns-wp-eff-soft}
\end{equation}

Up to $O(\omega^2/\omega_B^2)$ corrections, the two spacelike physical
polarization eigenvectors of Eq.~\eqref{eq:ns-covariant-inv-prop} are
\begin{align}
 \varepsilon_\perp^\mu(p) &= \frac{\left(F^{\mathrm{ext}} p\right)^\mu}{B\,p_\perp}
 = \frac{1}{p_\perp}\left(0,\, p_y,\, -p_x,\, 0\right),
 \label{eq:ns-eps-perp}\\[4pt]
 \varepsilon_\parallel^\mu(p) &= \frac{\left(\widetilde F^{\mathrm{ext}} p\right)^\mu}{B\sqrt{p_\parallel^2}}
 = \frac{1}{\sqrt{\omega^2 - p_z^2}}\left(p_z,\, 0,\, 0,\, \omega\right),
 \label{eq:ns-eps-par}
\end{align}
where $p_\perp = \sqrt{p_x^2 + p_y^2}$ and $p_\parallel^2 = \omega^2 - p_z^2$.
These satisfy $\varepsilon_\lambda^2 = -1$, $p\cdot\varepsilon_\lambda = 0$,
and $\varepsilon_\perp\cdot\varepsilon_\parallel = 0$.  The X-mode ($\perp$)
carries an electric field perpendicular to the $(\mathbf p,\mathbf B)$ plane,
while the O-mode ($\parallel$) carries an electric field inside that plane.

Vanishing eigenvalues of Eq.~\eqref{eq:ns-covariant-inv-prop} fix the
refractive indices $n_\lambda = |\mathbf p|/\omega$ and canonical
Lehmann--Symanzik--Zimmermann (LSZ) pole residues,
\begin{equation}
 Z_\lambda
 = \left.\frac{2\omega}{\partial_\omega \mathcal D_\lambda}\right|_{\mathcal D_\lambda = 0}.
 \label{eq:ns-Z-def}
\end{equation}
For the X-mode and O-mode eigenbranches, retaining the finite-frequency
all-Landau-level Tsai vacuum polarization
$\Pi_{\mathrm{coeff}}^{\mathrm{tot,vac}}(\Omega; b)$ of
Eq.~\eqref{eq:appB-Pi-par-tsai} together with the LLL plasma bubble
\eqref{eq:appB-B0-med} in the same O-mode self-energy
$\Pi_{\mathrm{coeff}}^{\mathrm{tot}}(\omega,\theta)$ gives
\begin{align}
 n_\perp^2(\theta; b) &= \frac{1 - c_1(b)}{1 - c_1(b) - B^2 c_2(b)\sin^2\theta},
 \label{eq:ns-n-perp}\\[4pt]
 Z_\perp(b) &= \frac{1}{1 - c_1(b)},
 \label{eq:ns-Z-perp}\\[4pt]
 n_\parallel^2(\omega,\theta; b,T,\mu_e) &= \frac{1 - c_1(b) + \xi_\parallel(\omega,\theta)}
 {1 - c_1(b) + \xi_\parallel(\omega,\theta)\cos^2\theta},
 \label{eq:ns-n-par}\\[4pt]
 Z_\parallel(\omega,\theta; b,T,\mu_e) &= \left[
   1 - c_1(b)
   + \frac{\partial\Pi_{\mathrm{coeff}}^{\mathrm{tot,vac}}}{\partial\Omega^2}
   - \frac{\omega_{p,\mathrm{eff}}^2(\omega,\theta)}{\omega^2}\,
     e^{-\Omega^2/(2b m_e^2)}\,n_\parallel^2\cos^2\theta
 \right]^{-1},
 \label{eq:ns-Z-par}
\end{align}
with the self-consistent dispersive O-mode susceptibility
\begin{equation}
 \xi_\parallel(\omega,\theta; b,T,\mu_e)
 \equiv \frac{\Pi_{\mathrm{coeff}}^{\mathrm{tot}}(\omega,\theta)}{\omega^2\sin^2\theta}
 = \frac{\Pi_{\mathrm{coeff}}^{\mathrm{tot,vac}}(\Omega; b)}{\Omega^2}
 - \frac{\omega_{p,\mathrm{eff}}^2(\omega,\theta)}{\omega^2}\,
   \exp\!\left(-\frac{\Omega^2}{2b m_e^2}\right).
 \label{eq:ns-chi-par}
\end{equation}
In the soft limit ($\Omega \ll 2m_e$), Eq.~\eqref{eq:ns-chi-par} reduces to
$B^2 c_3(b) - \omega_{p,\mathrm{eff}}^2/\omega^2$, while near the $2m_e$ pair
threshold the dispersive growth of $\Pi_{\mathrm{coeff}}^{\mathrm{tot,vac}}$
significantly enhances $\delta_\parallel = n_\parallel - 1$ and reduces
$Z_\parallel$ (at $B_\star = 10^{15}\,\mathrm{G}$, $\theta = \pi/2$, and
$\omega = 950\,\mathrm{keV}$, $\delta_\parallel$ rises from its static value
$8.098\times 10^{-3}$ to $3.39\times 10^{-2}$ and $Z_\parallel$ drops from
$0.9852$ to $0.736$).  At low frequency ($\omega \ll 2m_e$) in the vacuum limit
at $B_\star = 10^{15}\,\mathrm{G}$ ($b_\star = 22.66$) and $\theta = \pi/2$,
\begin{equation}
 \delta_\parallel\!\left(\frac{\pi}{2}\right) = 8.098\times 10^{-3},
 \qquad
 \delta_\perp\!\left(\frac{\pi}{2}\right) = 3.103\times 10^{-4},
 \qquad
 Z_\parallel = 0.9852,
 \qquad
 Z_\perp = 1.0012,
 \label{eq:ns-surface-numbers}
\end{equation}
with $B^2 c_3(b_\star) = 1.624\times 10^{-2}$, so that $\delta_\parallel$
exceeds $\delta_\perp$ by a factor of $26.1$.  Whenever electrons are present,
Eq.~\eqref{eq:ns-chi-par} vanishes at the dispersive plasma--QED crossover
energy $\omega_{\mathrm{cr}}(r,\theta)$, defined by
\begin{equation}
 \Pi_{\mathrm{coeff}}^{\mathrm{tot}}\!\left(\omega_{\mathrm{cr}},\theta; b,T,\mu_e\right) = 0,
 \qquad
 \omega_{\mathrm{cr}}
 \;\xrightarrow{\omega_{\mathrm{cr}} \ll 2m_e}\;
 \frac{\omega_p}{\sqrt{B^2 c_3(b)\left(1 - v_F^2\cos^2\theta\right)}}.
 \label{eq:ns-omega-cr}
\end{equation}
Because external O-mode dispersion and the internal 1PR O-mode propagator both
inherit Eq.~\eqref{eq:ns-chi-par}, every kinematic threshold and 1PR pole
coincides identically.  For $\omega < \omega_{\mathrm{cr}}$ the O-mode is
plasma-dominated ($n_\parallel < 1$, timelike four-momentum), whereas for
$\omega > \omega_{\mathrm{cr}}$ QED vacuum polarization dominates
($n_\parallel > 1$, spacelike four-momentum).  By contrast, the X-mode remains
subluminal ($n_\perp > 1$) on both sides of $\omega_{\mathrm{cr}}$ because its
plasma correction is suppressed by $\omega^2/\omega_B^2 \ll 1$.  At
$B = 10^{15}\,\mathrm{G}$, a degenerate outer-crust density spanning
$k_F/m_e \in [10^{-3}, 0.1]$ ($n_e \in [2\times 10^{28}, 2\times 10^{30}]\,\mathrm{cm}^{-3}$)
gives $\omega_p \in [5.2, 52.3]\,\mathrm{keV}$ and
$\omega_{\mathrm{cr}} \in [41, 410]\,\mathrm{keV}$, placing the plasma--QED
transition directly inside the sub-MeV decay window.

In the rest-frame limit ($\mathbf k_\chi = \mathbf 0$, $\omega_\chi = m_\chi$),
the daughter momenta still scale as $m_\chi$ and the spontaneous diphoton width
remains proportional to $m_\chi^3$ up to $O(1)$ refractive factors, so an
ultralight ALP at rest stays effectively stable even at $B = 10^{15}\,\mathrm{G}$.
The situation changes once the ALP is relativistic ($\omega_\chi \gg m_\chi$)
and propagates obliquely across $\mathbf B$.

\subsection{Tree-level decay \texorpdfstring{$\chi \to \gamma\gamma$}{chi -> gamma gamma} in a strongly magnetized neutron star}
\label{subsec:ns-tree-level}

At tree level, the local interaction in Eq.~\eqref{eq:effective-alp-photon}
generates the polarization-projected amplitude
\begin{equation}
 \mathcal M_{\mathrm{tree}}^{\lambda_1\lambda_2}(p,q)
 = g_{\chi\gamma\gamma}\,T_{\lambda_1\lambda_2}(p,q),
 \qquad
 T_{\lambda_1\lambda_2}(p,q)
 \equiv \epsilon^{\mu\nu\alpha\beta}\,
 \varepsilon_{\lambda_1\mu}^{*}(p)\,\varepsilon_{\lambda_2\nu}^{*}(q)\,
 p_\alpha q_\beta.
 \label{eq:ns-tree-def}
\end{equation}
Substituting the covariant eigenvectors \eqref{eq:ns-eps-perp} and
\eqref{eq:ns-eps-par} gives closed expressions for all three pairings:
\begin{align}
 T_{\parallel\parallel}(p,q) &=
 \frac{(\mathbf p_\perp \times \mathbf q_\perp)_z\,(\omega_1 q_z - \omega_2 p_z)}
 {\sqrt{p_\parallel^2}\,\sqrt{q_\parallel^2}},
 \label{eq:ns-T-oo-exact}\\[4pt]
 T_{\perp\perp}(p,q) &=
 -\frac{(\mathbf p_\perp \times \mathbf q_\perp)_z\,(\omega_1 q_z - \omega_2 p_z)}
 {p_\perp\,q_\perp},
 \label{eq:ns-T-xx-exact}\\[4pt]
 T_{\parallel\perp}(p,q) &=
 \frac{(\mathbf p_\perp\cdot\mathbf q_\perp)(p_\parallel\cdot q_\parallel) - q_\perp^2 p_\parallel^2}
 {\sqrt{p_\parallel^2}\,q_\perp},
 \label{eq:ns-T-ox-exact}
\end{align}
where $p_\parallel\cdot q_\parallel = \omega_1\omega_2 - p_z q_z$.

For a relativistic ultralight ALP propagating at angle $\theta$ to
$\mathbf B$ with four-momentum
\begin{equation}
 k^\mu = \left(\omega_\chi,\, |\mathbf k|\sin\theta,\, 0,\, |\mathbf k|\cos\theta\right),
 \qquad
 |\mathbf k| \simeq \omega_\chi - \frac{m_\chi^2}{2\omega_\chi},
 \label{eq:ns-axion-kinematics}
\end{equation}
and decaying into photons of energy fractions $x = \omega_1/\omega_\chi$ and
$1 - x = \omega_2/\omega_\chi$, write the photon momenta around
$\hat{\mathbf k}$ as $\mathbf p = p_L\hat{\mathbf k} + \mathbf p_T$ and
$\mathbf q = q_L\hat{\mathbf k} - \mathbf p_T$ with azimuthal angle $\phi$
measured from the $(\mathbf k,\mathbf B)$ plane.  Energy--momentum conservation
fixes the transverse recoil momentum to leading order in $|\delta_\lambda| \ll 1$:
\begin{equation}
 p_T^2 = 2\omega_\chi^2\,x(1-x)\,\Delta_{\lambda_1\lambda_2}(x),
 \label{eq:ns-pT-shell}
\end{equation}
with the kinematic opening function
\begin{equation}
 \Delta_{\lambda_1\lambda_2}(x)
 \equiv x\,\delta_{\lambda_1}(\omega_1,\theta)
 + (1-x)\,\delta_{\lambda_2}(\omega_2,\theta)
 + \frac{m_\chi^2}{2\omega_\chi^2}.
 \label{eq:ns-Delta-opening}
\end{equation}
A channel $(\lambda_1,\lambda_2)$ is kinematically open at fraction $x$ if and
only if $\Delta_{\lambda_1\lambda_2}(x) > 0$.  Even at $m_\chi = 0$, the decay
cone opens with characteristic angle
$\theta_{12} \sim \sqrt{\Delta_{\lambda_1\lambda_2}}$ whenever the weighted
refractive excess is positive.

Expanding Eqs.~\eqref{eq:ns-T-oo-exact}--\eqref{eq:ns-T-ox-exact} on the
kinematic shell \eqref{eq:ns-pT-shell} yields
\begin{align}
 T_{\parallel\parallel}(x,\phi) &=
 -\omega_\chi^2\,\Delta_{\parallel\parallel}(x)\,\sin(2\phi),
 \label{eq:ns-T-oo-lead}\\[4pt]
 T_{\perp\perp}(x,\phi) &=
 +\omega_\chi^2\,\Delta_{\perp\perp}(x)\,\sin(2\phi),
 \label{eq:ns-T-xx-lead}\\[4pt]
 T_{\parallel\perp}(x,\phi) &=
 \omega_\chi^2\Big[
   x(1-x)\left(\delta_\parallel - \delta_\perp\right)
   + \Delta_{\parallel\perp}(x)\,\cos(2\phi)
 \Big].
 \label{eq:ns-T-ox-lead}
\end{align}
In the zero-field limit ($\delta_\parallel = \delta_\perp = 0$), summing
$|T_{\lambda_1\lambda_2}|^2$ over all four polarization assignments reproduces
the isotropic invariant $m_\chi^4/2$.  In a birefringent field
($\delta_\parallel \neq \delta_\perp$), the mixed channel $T_{\parallel\perp}$
develops a $\phi$-independent piece proportional to
$x(1-x)(\delta_\parallel - \delta_\perp)$ that interferes directly with the
one-loop electron triangle and with the 1PR photon-splitting channel.

In the collinear-cone regime ($|\delta_\lambda| \ll 1$), the laboratory-frame
differential decay width is
\begin{equation}
 \frac{d\Gamma_{\lambda_1\lambda_2}}{dx}
 = \frac{S_{\lambda_1\lambda_2}\,Z_{\lambda_1} Z_{\lambda_2}}{16\pi\omega_\chi}\,
 \left\langle \left|\mathcal M_{\lambda_1\lambda_2}(x,\phi)\right|^2 \right\rangle_\phi
 \,\Theta\!\left[\Delta_{\lambda_1\lambda_2}(x)\right],
 \label{eq:ns-dGamma-dx}
\end{equation}
with $S_{\parallel\parallel} = S_{\perp\perp} = 1/2$ and $S_{\parallel\perp} = 1$.
In the low-frequency QED-vacuum limit ($\omega_p \to 0$, $\Omega \ll 2m_e$,
where $\delta_\lambda$ and $Z_\lambda$ are $x$-independent), integrating
Eq.~\eqref{eq:ns-dGamma-dx} over $x\in[0,1]$ produces closed analytic
tree-level widths valid for arbitrary $m_\chi/\omega_\chi \ll 1$:
\begin{align}
 \Gamma_{\mathrm{tree}}^{\parallel\parallel} &=
 \frac{g_{\chi\gamma\gamma}^2 \omega_\chi^3}{64\pi}\,
 Z_\parallel^2 \left(\delta_\parallel + \frac{m_\chi^2}{2\omega_\chi^2}\right)^2,
 \label{eq:ns-Gtree-oo}\\[4pt]
 \Gamma_{\mathrm{tree}}^{\perp\perp} &=
 \frac{g_{\chi\gamma\gamma}^2 \omega_\chi^3}{64\pi}\,
 Z_\perp^2 \left(\delta_\perp + \frac{m_\chi^2}{2\omega_\chi^2}\right)^2,
 \label{eq:ns-Gtree-xx}\\[4pt]
 \Gamma_{\mathrm{tree}}^{\parallel\perp} &=
 \frac{g_{\chi\gamma\gamma}^2 \omega_\chi^3}{160\pi}\,
 Z_\parallel Z_\perp
 \left[
   2\delta_\parallel^2 + \delta_\parallel\delta_\perp + 2\delta_\perp^2
   + \frac{5m_\chi^2}{2\omega_\chi^2}\left(\delta_\parallel + \delta_\perp\right)
   + \frac{5m_\chi^4}{4\omega_\chi^4}
 \right].
 \label{eq:ns-Gtree-ox}
\end{align}
Direct comparison against three-dimensional numerical phase-space integration
retaining the full angular dispersion $n_\lambda(\theta_{1,2})$ verifies
Eqs.~\eqref{eq:ns-Gtree-oo}--\eqref{eq:ns-Gtree-ox} to
$O(2\delta_\parallel) \lesssim 2.3\%$ across $b = 5, 10, 20$.  For finite
frequencies approaching the $2m_e$ pair threshold (used in
Tables~\ref{tab:ns-vacuum-benchmarks}--\ref{tab:ns-density-benchmarks} and
Figs.~\ref{fig:ns-tree-vs-oneloop}--\ref{fig:ns-dipole-comparison}),
$\delta_\parallel(x\omega_\chi,\theta)$ and $Z_\parallel(x\omega_\chi,\theta)$
become $x$-dependent and Eq.~\eqref{eq:ns-dGamma-dx} is integrated numerically.
Note that although $\delta_\parallel$ at the parent energy
$\omega = 950\,\mathrm{keV}$ rises to $3.39\times 10^{-2}$ (a $4.19\times$
increase over its static value), the numerical tree-level width at
$\omega_\chi = 950\,\mathrm{keV}$ is enhanced by $3.55\times$ rather than
$(4.19)^2 \simeq 17.5\times$: each daughter O-mode photon carries only a
fraction $x\omega_\chi < \omega_\chi$ of the parent energy (typically
$x \sim 0.5\text{--}0.7$, well below the $2m_e = 1022\,\mathrm{keV}$ threshold)
and the pole residue $Z_\parallel(x\omega_\chi)$ simultaneously decreases
toward threshold.

In the ultralight, low-frequency limit ($m_\chi^2/(2\omega_\chi^2) \ll \delta_\lambda$,
$\Omega \ll 2m_e$), the total tree-level vacuum width approaches the
mass-independent expression
\begin{align}
 \Gamma_{\mathrm{tree}}^{\mathrm{tot}}(\omega_\chi,\theta; b)
 \simeq{}& \frac{g_{\chi\gamma\gamma}^2 \omega_\chi^3}{320\pi}
 \Big[
   \left(5 Z_\parallel^2 + 4 Z_\parallel Z_\perp\right)\delta_\parallel^2
   + 2 Z_\parallel Z_\perp\,\delta_\parallel\delta_\perp
   \nonumber\\
   &\hspace{30mm}
   + \left(5 Z_\perp^2 + 4 Z_\parallel Z_\perp\right)\delta_\perp^2
 \Big].
 \label{eq:ns-Gtree-tot}
\end{align}
Because the boosted vacuum width vanishes as $m_\chi^4$,
\begin{equation}
 \Gamma_{\mathrm{vac}}^{\mathrm{lab}}
 = \frac{g_{\chi\gamma\gamma}^2 m_\chi^4}{64\pi\omega_\chi},
 \label{eq:ns-Gvac-lab}
\end{equation}
the dimensionless ratio
\begin{equation}
 \frac{\Gamma_{\mathrm{tree}}^{\mathrm{tot}}}{\Gamma_{\mathrm{vac}}^{\mathrm{lab}}}
 \simeq \frac{9}{5}\left(\frac{\omega_\chi}{m_\chi}\right)^4 \delta_\parallel^2
 \qquad (b \gg 1,\; \Omega \ll 2m_e)
 \label{eq:ns-tree-catalysis-ratio}
\end{equation}
grows without bound as $m_\chi \to 0$ (for example, taking values
$1.87\times 10^{33}$ at $20\,\mathrm{keV}$ up to $3.37\times 10^{40}$ at
$950\,\mathrm{keV}$ specifically at $m_\chi = 10^{-5}\,\mathrm{eV}$,
$B = 10^{15}\,\mathrm{G}$, and $\theta = \pi/2$).  That ratio is therefore a
purely kinematic artifact of dividing a finite $m_\chi \to 0$ width by a
vanishing vacuum baseline; the physical observables are the mass-independent
absolute decay width $\Gamma_B$ and decay length $\ell_{\mathrm{dec}} = c/\Gamma_B$,
which are tiny in absolute terms (at $950\,\mathrm{keV}$ and
$g_{\chi\gamma\gamma} = 5\times 10^{-11}\,\mathrm{GeV}^{-1}$, the tree-level
decay length is $4.48\times 10^{16}\,\mathrm{km}$).  In this vacuum QED regime,
$\delta_\parallel \gg \delta_\perp$ yields O-mode-dominated tree-level
branching ratios
\begin{equation}
 \mathrm{BR}(\parallel\parallel) \longrightarrow \frac{5}{9} \simeq 55.6\%,
 \qquad
 \mathrm{BR}(\parallel\perp) \longrightarrow \frac{4}{9} \simeq 44.4\%,
 \qquad
 \mathrm{BR}(\perp\perp) \lesssim 0.1\%,
 \label{eq:ns-tree-branching}
\end{equation}
giving same-mode asymmetry $\mathcal A_{\mathrm{pol}}^{\mathrm{tree}} \to +1$
($+0.997$ at $B = 10^{15}\,\mathrm{G}$) and net single-photon linear
polarization
\begin{equation}
 \Pi_{\mathrm{lin}}
 \equiv \frac{N_\parallel - N_\perp}{N_\parallel + N_\perp}
 = \frac{\Gamma_{\parallel\parallel} - \Gamma_{\perp\perp}}{\Gamma_{\mathrm{tot}}}
 \longrightarrow +\frac{5}{9}.
 \label{eq:ns-Pi-lin-def}
\end{equation}

Once the finite-density electron plasma enters through Eq.~\eqref{eq:ns-chi-par},
the kinematic opening condition \eqref{eq:ns-Delta-opening} enforces a sharp
three-stage threshold structure governed by $\omega_{\mathrm{cr}}$:
\begin{equation}
 \Delta_{\parallel\parallel}(x) > 0
 \iff
 x(1 - x) > \frac{\omega_{\mathrm{cr}}^2}{\omega_\chi^2},
 \qquad
 x_{\min,\max}^{\parallel\parallel}
 = \frac{1}{2}\left(1 \mp \sqrt{1 - \frac{4\omega_{\mathrm{cr}}^2}{\omega_\chi^2}}\right).
 \label{eq:ns-oo-plasma-window}
\end{equation}
Below $\omega_{\mathrm{cr}}$, every O-mode photon is plasma-dominated
($n_\parallel < 1$), so both $\parallel\parallel$ and $\parallel\perp$ are
strictly closed while $\perp\perp$ stays open, locking
$\mathcal A_{\mathrm{pol}} = \Pi_{\mathrm{lin}} = -1$ (pure X-mode).  For
$\omega_{\mathrm{cr}} < \omega_\chi < 2\omega_{\mathrm{cr}}$, the mixed
$\parallel\perp$ channel opens over $x \in [x_{\min}^{\parallel\perp}, 1]$
(with $x_{\min}^{\parallel\perp} \simeq \omega_{\mathrm{cr}}/\omega_\chi$),
producing a hard O-mode photon paired with a softer X-mode photon while O+O
remains forbidden.  Only above $\omega_\chi = 2\omega_{\mathrm{cr}}$ does the
O+O window \eqref{eq:ns-oo-plasma-window} open around $x = 1/2$, flipping
$\mathcal A_{\mathrm{pol}}^{\mathrm{tree}}$ from $-1$ to $+1$ and cutting off
both soft endpoints $x \to 0, 1$ through the plasma gap.

\subsection{One-loop 1PI magnetized electron triangle: anomaly protection and finite-\texorpdfstring{$b$}{b} Ritus summation}
\label{subsec:ns-one-loop-vacuum}

We next evaluate the 1PI one-loop electron triangle generated by the
pseudoscalar interaction $\mathcal L_{\chi\bar e e} = i g_{\chi e}\chi\bar e\gamma_5 e$
in the same magnetic field.  For a constant background $\chi$ in an arbitrary
constant electromagnetic field $F_{\mu\nu} = F_{\mu\nu}^{\mathrm{ext}} + f_{\mu\nu}$,
performing the constant chiral rotation
$e \to \exp[i\theta(\chi)\gamma_5/2]e$ with
\begin{equation}
 \theta(\chi) = \arctan\!\left(\frac{g_{\chi e}\chi}{m_e}\right),
 \qquad
 M(\chi) = \sqrt{m_e^2 + g_{\chi e}^2\chi^2} = m_e + O(\chi^2),
 \label{eq:ns-chiral-rotation}
\end{equation}
leaves no $O(\chi)$ shift in the rotated mass, so the Fujikawa Jacobian
\cite{Fujikawa1979}
fixes the entire $O(pq)$ vacuum triangle to all orders in $B/B_c$:
\begin{equation}
 \left.\frac{\delta\Gamma_{\mathrm{1\text{-}loop,vac}}[\chi,F]}{\delta\chi}\right|_{\chi=0,\,F=\mathrm{const}}
 = \frac{1}{4}g_L\,F_{\mu\nu}\widetilde F^{\mu\nu},
 \qquad
 g_L \equiv \frac{e^2 g_{\chi e}}{4\pi^2 m_e} = \frac{\alpha g_{\chi e}}{\pi m_e}.
 \label{eq:ns-fujikawa-theorem}
\end{equation}
The vacuum 1PI amplitude therefore splits cleanly into a $B$-independent
anomalous piece and a field-induced dispersive remainder:
\begin{equation}
 \mathcal M_{\mathrm{1PI,vac}}^{\lambda_1\lambda_2}(p,q; B)
 = g_L\,T_{\lambda_1\lambda_2}(p,q)
 + \Delta\mathcal M_{\mathrm{1PI,vac}}^{\lambda_1\lambda_2}(p,q; B).
 \label{eq:ns-1loop-split}
\end{equation}
The anomalous term combines coherently with tree level through the low-energy
effective diphoton coupling
\begin{equation}
 g_{\chi\gamma\gamma}^{\mathrm{eff}}
 \equiv g_{\chi\gamma\gamma} + g_L
 = (\rho + 1)g_L,
 \qquad
 \rho \equiv \frac{g_{\chi\gamma\gamma}}{g_L},
 \label{eq:ns-geff-def}
\end{equation}
matching Sec.~\ref{sec:collinear-benchmark}.  In vacuum, a purely
shift-symmetric derivative electron coupling,
\begin{equation}
 \mathcal L_{\mathrm{deriv}}
 = -\frac{g_{\chi e}}{2m_e}\,(\partial_\mu\chi)\,\bar e\gamma^\mu\gamma_5 e
 \;\simeq\; i g_{\chi e}\chi\bar e\gamma_5 e
 - \frac{1}{4}g_L\chi F_{\mu\nu}\widetilde F^{\mu\nu},
 \label{eq:ns-deriv-coupling}
\end{equation}
corresponds to a \emph{photophobic} ALP benchmark ($\rho = -1$,
$g_{\chi\gamma\gamma}^{\mathrm{eff}} = 0$), for which the entire $O(pq)$ sum
vanishes identically in vacuum.  To avoid conflating generic ultralight ALP
parameter choices with QCD axion models---where $g_{\chi\gamma\gamma}^{\mathrm{eff}}$
is fixed by $m_\chi$ (giving $g_{\chi\gamma\gamma}^{\mathrm{eff}} \sim 4\times 10^{-15}\,\mathrm{GeV}^{-1}$
at $m_\chi = 10^{-5}\,\mathrm{eV}$), and where a genuine
Dine--Fischler--Srednicki--Zhitnitsky (DFSZ) QCD axion
\cite{Zhitnitsky1980,DineFischlerSrednicki1981} retains a nonzero low-energy
photon coupling proportional to $E/N - 1.92 \approx 0.75$---we classify our
benchmarks strictly by their coupling structure:
(i) a \emph{purely photonic ALP} ($g_{\chi e} = 0$,
$g_{\chi\gamma\gamma}^{\mathrm{eff}} = g_0$, analogous in coupling topology to
the hadronic Kim--Shifman--Vainshtein--Zakharov (KSVZ) limit
\cite{Kim1979,Shifman1980} but with independent
$m_\chi$ and $g_0$);
(ii) a \emph{mixed local-plus-loop ALP} ($\rho = +1$,
$g_{\chi\gamma\gamma}^{\mathrm{eff}} = 2g_L$, motivated by anomalous $U(1)$
axi-Higgs models); and
(iii) a \emph{shift-symmetric photophobic ALP} ($\rho = -1$,
$g_{\chi\gamma\gamma}^{\mathrm{eff}} = 0$, pure derivative electron coupling).

By contrast with the $O(pq)$ anomaly, the non-anomalous dispersive remainder
$\Delta\mathcal M_{\mathrm{1PI,vac}}^{\lambda_1\lambda_2}$ depends on the
boost-invariant transverse energy scale
\begin{equation}
 \Omega \equiv \sqrt{k_\parallel^2} = \sqrt{\omega_\chi^2 - k_z^2}
 \simeq \omega_\chi\sin\theta,
 \label{eq:ns-Omega-def}
\end{equation}
and survives in the strictly collinear limit $p^\mu = x k^\mu$,
$q^\mu = (1-x) k^\mu$, avoiding the $\Delta n \sim \alpha b$ suppression of
tree level.  Boosting along $\mathbf B$ to the frame $k'^\mu = (\Omega,\Omega,0,0)$,
reflection symmetry ($z \to -z$) forces both same-mode collinear vacuum
amplitudes to vanish to all orders in $b$ and $\Omega$:
\begin{equation}
 \Delta\mathcal M_{\mathrm{1PI,vac}}^{\parallel\parallel}(xk,(1-x)k; B) = 0,
 \qquad
 \Delta\mathcal M_{\mathrm{1PI,vac}}^{\perp\perp}(xk,(1-x)k; B) = 0.
 \label{eq:ns-vac-same-mode-zero}
\end{equation}
Only the mixed O+X amplitude survives, which we parameterize by
\begin{equation}
 \Delta\mathcal M_{\mathrm{1PI,vac}}^{\parallel\perp}(xk,(1-x)k; B)
 \equiv g_L\,\mathcal F_{\parallel\perp}^{\mathrm{vac}}(\Omega,x; b)
 = -4\pi^2 m_e\,i\,g_L\,\mathcal V_{e,B;\,\mathrm{vac}}^{32}(x k',(1-x)k').
 \label{eq:ns-F-par-perp-def}
\end{equation}
In our converged finite-$b$ Ritus summation, all $O(\Omega^2)$ terms cancel
across Landau levels in agreement with Eq.~\eqref{eq:ns-fujikawa-theorem},
leaving an $O(\Omega^4/m_e^2)$ low-energy onset with
$\mathcal F_{\parallel\perp}^{\mathrm{vac}} > 0$ for $0 < \Omega < 2m_e$.

In the strong-field limit $b \gg 1$, the spin-flipping X-mode vertex $\gamma^2$
forces one internal line into $n = 1$ (with Landau mass
$M_{e,1} = \sqrt{m_e^2 + 2|eB|}$) and two lines into
the LLL ($n = 0$).  Contracting the heavy $n = 1$ propagator collapses the
triple Landau sum to a closed analytic expression governed by the
$(1+1)$-dimensional LLL scalar bubble
\begin{equation}
 \mathcal I_{\mathrm{LLL}}^{\mathrm{vac}}(z)
 \equiv \int_0^1 \frac{du}{1 - 4u(1-u)z}
 = \frac{\arcsin\sqrt z}{\sqrt{z(1-z)}}
 \qquad (0 \le z < 1),
 \label{eq:ns-I-LLL-vac}
\end{equation}
yielding the strong-field saturation form factor
\begin{equation}
 \boxed{
 \mathcal F_{\parallel\perp}^{\mathrm{vac}}(\Omega,x; b\to\infty)
 = x\,\Omega^2
 \left[
   \mathcal I_{\mathrm{LLL}}^{\mathrm{vac}}\!\left(\frac{\Omega^2}{4m_e^2}\right)
   - \mathcal I_{\mathrm{LLL}}^{\mathrm{vac}}\!\left(\frac{x^2\Omega^2}{4m_e^2}\right)
 \right],}
 \label{eq:ns-F-par-perp-inf}
\end{equation}
which matches our truncated Ritus sum at $b = 10^6$ to better than
$3\times 10^{-6}$.  Below threshold ($\Omega \ll 2m_e$), the small-$z$
expansion
\begin{equation}
 \mathcal I_{\mathrm{LLL}}^{\mathrm{vac}}(z) = 1 + \frac{2}{3}z + O(z^2),
 \qquad
 \mathcal F_{\parallel\perp}^{\mathrm{vac}}(\Omega,x; b\to\infty)
 \simeq \frac{1}{6m_e^2}\,x\left(1 - x^2\right)\Omega^4
 \label{eq:ns-F-par-perp-lowE}
\end{equation}
gives the 1PI-only photophobic ($\rho = -1$) width
\begin{equation}
 \Gamma_{\mathrm{1PI,\rho=-1}}^{\parallel\perp}(\omega_\chi,\theta; b\to\infty)
 \simeq \frac{g_L^2\,\omega_\chi^7 \sin^8\theta}{7560\pi\,m_e^4}
 \qquad (\Omega \ll 2m_e),
 \label{eq:ns-G1L-phob-lowE}
\end{equation}
whereas near pair threshold ($z \to 1^-$) the first term in
Eq.~\eqref{eq:ns-F-par-perp-inf} develops the LLL square-root singularity
\begin{equation}
 \mathcal I_{\mathrm{LLL}}^{\mathrm{vac}}(z)
 \simeq \frac{\pi}{2\sqrt{1 - z}}
 \qquad (z \to 1^-).
 \label{eq:ns-I-LLL-threshold}
\end{equation}

\begin{figure}[tbp]
 \centering
 \includegraphics[width=0.93\textwidth]{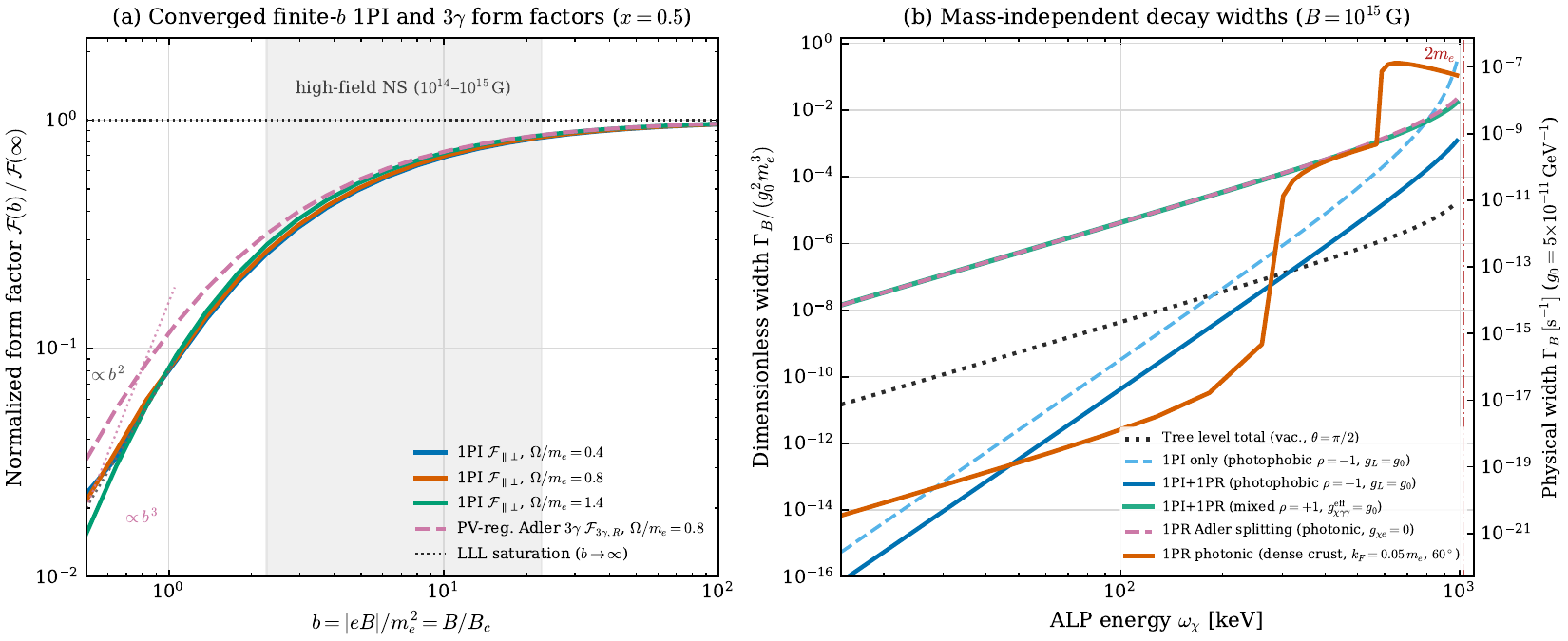}
 \caption{Tree-level and one-loop decay of a boosted ultralight ALP in a
 strongly magnetized neutron star.  Panel~(a) displays the converged
 finite-$b$ Ritus 1PI form factor $\mathcal F_{\parallel\perp}^{\mathrm{vac}}$
 and the Pauli--Villars-regularized crossed Adler three-photon splitting form
 factor $\mathcal F_{3\gamma,\mathrm{red}}^{\mathrm{vac}}$ normalized to their analytic
 $b\to\infty$ LLL limits at $x = 0.5$; the shaded strip marks the high-field
 neutron-star range $10^{14}\text{--}10^{15}\,\mathrm{G}$ ($2.27 \le b \le 22.66$).
 Panel~(b) compares the $m_\chi$-independent dimensionless decay widths
 $\Gamma_B/(g_0^2 m_e^3)$ (left axis) and physical widths $\Gamma_B\,[\mathrm{s}^{-1}]$
 at $g_0 = 5\times 10^{-11}\,\mathrm{GeV}^{-1}$ (right axis) at
 $B = 10^{15}\,\mathrm{G}$ across tree level, 1PI-only and 1PI+1PR
 shift-symmetric photophobic ALP ($\rho = -1$, per unit $g_L = g_0$), purely
 photonic ALP ($g_{\chi e} = 0$, $g_{\chi\gamma\gamma}^{\mathrm{eff}} = g_0$),
 mixed local-plus-loop ALP ($\rho = +1$) normalized to the same low-energy
 coupling $g_{\chi\gamma\gamma}^{\mathrm{eff}} = g_0$ ($g_L = g_0/2$), and
 the purely photonic ALP in a Compton-opaque dense outer-crust layer
 ($k_F = 0.05\,m_e$, $n_e = 1.0\times 10^{30}\,\mathrm{cm}^{-3}$,
 $\theta = 60^\circ$).}
 \label{fig:ns-tree-vs-oneloop}
\end{figure}

Realistic high-field neutron stars ($B \sim 10^{14}\text{--}10^{15}\,\mathrm{G}$,
corresponding to $2.27 \le b \le 22.66$) lie in the transition zone below LLL
saturation.  Introducing the normalized finite-$b$ ratio
\begin{equation}
 S_{\parallel\perp}(\Omega, x; b)
 \equiv \frac{\mathcal F_{\parallel\perp}^{\mathrm{vac}}(\Omega, x; b)}
             {\mathcal F_{\parallel\perp}^{\mathrm{vac}}(\Omega, x; \infty)},
 \label{eq:ns-S-ratio}
\end{equation}
Figure~\ref{fig:ns-tree-vs-oneloop}(a) plots $S_{\parallel\perp}(\Omega, 0.5; b)$
together with the Pauli--Villars-regularized finite-$b$ Adler three-photon
splitting form factor introduced in Sec.~\ref{subsec:ns-1pr-unification}
(Pauli--Villars subtraction removes the sharp-Landau-cutoff surface anomaly in
the linearly divergent three-photon Ritus sum, reproducing the all-orders
Euler--Heisenberg splitting amplitude to $0.09\%$ at $b_\star = 22.66$; in
subsequent frequency and radial integrals, the smooth ratios $S_{\parallel\perp}$
and $S_{3\gamma}$ are interpolated via bivariate splines over converged
truncated Ritus grids accurate to $\sim 10^{-5}$).  At $\Omega = 0.8 m_e$ and
$x = 0.5$, the 1PI amplitude reaches $23.2\%$ of saturation at $b = 2$,
$51.0\%$ at $b = 5$, $69.6\%$ at $b = 10$, and $84.3\%$ at $b_\star = 22.66$
($B = 10^{15}\,\mathrm{G}$), while scaling as $b^2$ below $b \sim 1$ (versus
$b^3$ for the Adler three-photon form factor).

\subsection{Finite-density and finite-temperature neutron-star contributions}
\label{subsec:ns-density-effects}

Inside a strongly magnetized neutron-star crust, atmosphere, or outer envelope
with finite electron chemical potential $\mu_e > m_e$ (or net electron number
density $n_e > 0$ at finite temperature $T$), the populated LLL electron sea
modifies the one-loop amplitudes through three distinct microscopic mechanisms
that have no vacuum counterpart.  (As quantified in
Sec.~\ref{subsec:ns-dipole-comparison}, the dense regime
$n_e \sim 10^{28}\text{--}10^{31}\,\mathrm{cm}^{-3}$ explored here is
Compton-opaque, $\tau_T \gg 1$, so these finite-density channels govern local
microscopic energy deposition rather than directly escaping gamma rays.)

\paragraph{1. Channel- and angle-dependent Pauli-blocking unscreening of the X+X chiral anomaly.}
In vacuum, Eq.~\eqref{eq:ns-fujikawa-theorem} ensures that the soft $O(pq)$
birefringent triangle cancels identically against a shift-symmetric tree
counterterm ($\rho = -1$).  At finite density, the ultraviolet chiral anomaly
is unrenormalized by $T$ and $\mu_e$, whereas the infrared electron loop is
partially blocked by the occupied Fermi sea.  Because both the medium
four-velocity $u^\mu$ and $F_{\mu\nu}^{\mathrm{ext}}$ break Lorentz invariance,
the finite-density $O(pq)$ shift on the physical birefringent shells is
\emph{not} a universal channel-independent constant: direct oblique
non-collinear Ritus evaluation shows that it depends on both propagation angle
and polarization pairing.  In the X+X ($\perp\perp$) channel---the unique channel
that remains kinematically open in dense plasma below $\omega_{\mathrm{cr}}$---the
vacuum plus finite-density 1PI form factor tracks the two-point mixing kernel
\eqref{eq:appB-gmix-schwinger} to better than $0.3\%$ across the entire
sub-threshold domain:
\begin{equation}
 \mathcal M_{\mathrm{tree+1PI}}^{\perp\perp}
 \simeq g_L\left[
   \rho
   + \frac{g_{\mathrm{eff}}^{\mathrm{vac}}(\Omega; b)}{g_L}
   + \exp\!\left(-\frac{\Omega^2}{2b m_e^2}\right)
     \Delta\mathcal I_{\mathrm{LLL}}^{\mathrm{med}}(k^0, k_z; T, \mu_e)
 \right] T_{\perp\perp},
 \label{eq:ns-anomaly-unscreening}
\end{equation}
whose soft zero-temperature medium shift reduces to the angular LLL bubble
(independent of $b$),
\begin{equation}
 \Delta F_{\mathrm{anom}}^{\mathrm{med},\perp\perp}(\omega_\chi\to 0,\theta; T=0,\mu_e)
 = -\frac{v_F\sin^2\theta}{1 - v_F^2\cos^2\theta}.
 \label{eq:ns-anomaly-unscreening-soft}
\end{equation}
At finite $\Omega$, the vacuum dispersive growth
$g_{\mathrm{eff}}^{\mathrm{vac}}(\Omega; b)/g_L > 1$ partially cancels the
negative medium Pauli blocking.  For example, at
$\omega_\chi = 700\,\mathrm{keV}$, $\theta = 60^\circ$, $b = 22.66$, and
$k_F = 0.5\,m_e$,
\begin{equation}
 \frac{g_{\mathrm{eff}}^{\mathrm{vac}}(\Omega; b)}{g_L} = 1.2935,
 \qquad
 \exp\!\left(-\frac{\Omega^2}{2b m_e^2}\right)
 \Delta\mathcal I_{\mathrm{LLL}}^{\mathrm{med}} = -0.4753,
 \label{eq:ns-xx-700-cancellation}
\end{equation}
leaving a net 1PI photophobic ($\rho = -1$) factor of $-0.182$ before
including the non-collinear 1PR X+X amplitude derived in
Sec.~\ref{subsec:ns-1pr-unification}.  In the O+O and O+X channels, transverse
recoil shifts the polar angle of each daughter O-mode photon inside
$\Delta\mathcal I_{\mathrm{LLL}}^{\mathrm{med}}$, modifying the soft $O(\Delta)$
coefficients (to $-v_F(2-v_F^2)$ in O+O at $\theta = \pi/2$, and generating an
azimuthal $\cos\phi$ recoil term in oblique O+X), though in both channels these
$O(\Delta)$ contributions are overwhelmed by the collinear $O(\Delta^0)$
dispersive O+X and $C$-breaking pure-LLL O+O amplitudes whenever those channels
are open.

\paragraph{2. Angular Pauli blocking of the dispersive O+X triangle.}
For the non-anomalous collinear O+X amplitude in the LLL-occupied regime
($m_e < \mu_e < \sqrt{m_e^2 + 2|eB|}$), the virtual $n = 1$ propagator stays
unoccupied.  In the supercritical limit $b \to \infty$, the finite-density and
finite-temperature correction collapses to the same $(1+1)$-dimensional bubble
difference as Eq.~\eqref{eq:ns-F-par-perp-inf}:
\begin{equation}
 \Delta\mathcal F_{\parallel\perp}^{\mathrm{med}}(\omega_\chi,\theta,x; b\gg 1,T,\mu_e)
 = x\,\Omega^2
 \left[
   \Delta\mathcal I_{\mathrm{LLL}}^{\mathrm{med}}(k_\parallel; T,\mu_e)
   - \Delta\mathcal I_{\mathrm{LLL}}^{\mathrm{med}}(p_\parallel; T,\mu_e)
 \right],
 \label{eq:ns-DeltaF-OX-med}
\end{equation}
where the real-time thermal LLL bubble (Appendix~\ref{sec:appendix-ns-details})
reads
\begin{equation}
 \Delta\mathcal I_{\mathrm{LLL}}^{\mathrm{med}}(P^0,P_z; T,\mu_e)
 = m_e^2 \int_{-\infty}^{\infty}\frac{d\ell_z}{E(\ell_z)}\,
 \left[n_+(E) + n_-(E)\right]
 \frac{2P_\parallel^2}{P_\parallel^4 - 4\left(E P^0 - \ell_z P_z\right)^2},
 \label{eq:ns-DeltaI-LLL}
\end{equation}
with $E(\ell_z) = \sqrt{\ell_z^2 + m_e^2}$ and $P_\parallel^2 = (P^0)^2 - P_z^2$.
At finite $b = O(10)$, combining a finite-$b$ vacuum form factor with the
$b\to\infty$ medium shift \eqref{eq:ns-DeltaF-OX-med} would spuriously
over-subtract and flip sign under strong Pauli blocking; in all numerical
evaluations below we therefore evaluate the finite-$b$ single-insertion medium
Ritus cuts directly (keeping the virtual $M_n^2 = m_e^2 + 2b n m_e^2$
denominators and harmonic-oscillator overlaps up to $N_{\max} = 5$, valid below
the $n = 0 \to 1$ cyclotron absorption threshold
$\omega_{\mathrm{cyc}} = (\sqrt{1+2b}-1)m_e$, which sits at
$2.97\,\mathrm{MeV}$ for $B = 10^{15}\,\mathrm{G}$).  At $T = 0$, the
soft-energy limit of Eq.~\eqref{eq:ns-DeltaI-LLL} evaluates in closed form:
\begin{equation}
 \Delta\mathcal I_{\mathrm{LLL}}^{\mathrm{med}}(\omega\to 0,\theta; T=0,\mu_e)
 = -\frac{v_F\sin^2\theta}{1 - v_F^2\cos^2\theta}.
 \label{eq:ns-DeltaI-soft}
\end{equation}
At $\theta = \pi/2$, finite-$b$ evaluation confirms strong Pauli blocking
without sign reversal (at $b_\star = 22.66$, $\Omega = 0.8 m_e$, $x = 0.5$,
$\theta = \pi/2$, and $\mu_e = 2 m_e$, Pauli blocking suppresses
$\mathcal F_{\parallel\perp}$ smoothly to $+0.38\%$ of its vacuum value, versus
$+2.24\%$ in the $b\to\infty$ limit).  At oblique angles
($\theta \ll m_e/\mu_e$), by contrast, Eq.~\eqref{eq:ns-DeltaI-soft} vanishes
as $\theta^2$ because the boosted wave outruns the longitudinal Fermi velocity.

\paragraph{3. Charge-conjugation-breaking pure-LLL O+O channel at finite density and temperature.}
In a charge-asymmetric neutron-star plasma ($n_{e^-} > n_{e^+}$), charge
conjugation $C$ is broken and Furry's theorem is lifted for the pure-LLL
($n_1 = n_2 = n_3 = 0$) triangle in the $\chi\to\gamma_\parallel\gamma_\parallel$
channel.  Importantly, from the O-mode dispersion relation
\eqref{eq:ns-n-par}, every propagating O-mode photon ($n_\parallel^2 > 0$)
satisfies
\begin{align}
 p_\parallel^2
 &= \omega^2\left(1 - n_\parallel^2\cos^2\theta\right)
 = \omega^2\,\frac{\left[1 - c_1(b)\right]\sin^2\theta}
                  {1 - c_1(b) + \xi_\parallel(\omega,\theta)\cos^2\theta}
 > 0,
 \label{eq:ns-Omode-timelike-ppar}\\[4pt]
 k_\parallel^2
 &= \omega_\chi^2\sin^2\theta + m_\chi^2\cos^2\theta > 0,
 \label{eq:ns-axion-timelike-kpar}
\end{align}
for all $\theta \in (0,\pi)$.  The $(1+1)$-dimensional momentum squared
$P_\parallel^2$ therefore never turns spacelike for physical O-mode photons or
the parent ALP, so LLL Landau damping ($P_\parallel^2 < 0$) never opens at any
propagation angle.  Below pair
threshold ($0 < P_\parallel^2 < 4m_e^2$), all double- and triple-insertion
statistical cuts vanish identically because two on-shell LLL fermions cannot
satisfy energy--momentum conservation:
\begin{equation}
 \ell_\parallel^2 = m_e^2,
 \qquad
 \left(\ell_\parallel + P_\parallel\right)^2 = m_e^2
 \qquad \Longrightarrow \qquad
 P_\parallel^2 \ge 4m_e^2.
 \label{eq:ns-LLL-no-double-cut}
\end{equation}
Even though every absorptive cut is closed, the surviving six-cut
single-insertion amplitude has a strictly physical $\pi/2$ phase relative to
the real tree-level amplitude \eqref{eq:ns-T-oo-lead} (purely imaginary in the
real linear polarization basis \eqref{eq:ns-eps-par}).  As proved in
Appendix~\ref{sec:appendix-ns-details}
(Eqs.~\eqref{eq:appB-unitarity-OO}--\eqref{eq:appB-Hermitian-Codd-Leff}), this
phase is not an absorptive or basis artifact: combining subthreshold unitarity
($\mathcal T = \mathcal T^\dagger$) with $PT$ invariance (which reverses
$\mathbf B \to -\mathbf B$ while preserving $\mu_e$, the external momenta, and
$\varepsilon_\parallel^\mu$) requires
$\mathcal M^{\parallel\parallel}(+\mathbf B) = [\mathcal M^{\parallel\parallel}(-\mathbf B)]^*$.
Consequently, $\mathbf B$-even ($C$-even) amplitudes are purely real whereas
$\mathbf B$-odd ($C$-breaking, proportional to $s_e = \operatorname{sgn}(q_e B)$
and $n_{e^-} - n_{e^+}$) amplitudes are strictly purely imaginary, originating
from a Hermitian, nondissipative effective operator with an odd number of
derivatives ($\propto s_e n_e (\partial_z\chi)(\partial_t^{-1} E_z)^2$, the
three-point analog of the nondissipative imaginary Hall response
$\Pi_{12}^{\mathrm{med}}$ in Eq.~\eqref{eq:collinear-Hall-check}).  This
amplitude therefore adds strictly in quadrature to the $C$-even tree-level
amplitude both point-by-point in azimuthal angle $\phi$ and after azimuthal
integration (where $T_{\parallel\parallel} \propto \sin 2\phi$ is also
azimuthally orthogonal to the $\phi$-independent LLL amplitude).  It vanishes
for a charge-neutral pair plasma ($\mu_e = 0$), obeys both $(1+1)$-dimensional
vector Ward identities to $10^{-16}$, agrees with the vacuum-subtracted
Euclidean Matsubara frequency sum to $1.3\times 10^{-8}$, and is identical for
pseudoscalar and derivative couplings to $6\times 10^{-16}$.

In the low-energy limit ($\omega_\chi \ll m_e$, arbitrary $\theta$ and $\mu_e$)
at $T = 0$, the energy fraction $x$ cancels from the six-cut integral and the
1PI pure-LLL O+O amplitude evaluates in closed form:
\begin{align}
 \mathcal M_{\mathrm{1PI,LLL,med}}^{\parallel\parallel}(\omega_\chi,\theta; B,T=0,\mu_e)
 ={}& i s_e\,g_L\,\frac{b\,m_e^4}{2\mu_e^3}\,\omega_\chi\sin^4\theta\,
 \exp\!\left[-\frac{(1 - x + x^2)k_\perp^2}{2b m_e^2}\right]
 \nonumber\\
 &\times \left[
   \frac{1}{(1 - v_F\cos\theta)^3}
   - \frac{1}{(1 + v_F\cos\theta)^3}
 \right],
 \label{eq:ns-M-LLL-OO-T0}
\end{align}
where $s_e = \operatorname{sgn}(q_e B)$.  In the dilute nonrelativistic limit
($v_F \ll 1$, with $n_e = b m_e^2 k_F/(2\pi^2)$), Eq.~\eqref{eq:ns-M-LLL-OO-T0}
becomes directly proportional to the net electron number density:
\begin{equation}
 \mathcal M_{\mathrm{1PI,LLL,med}}^{\parallel\parallel}
 \simeq i s_e\,g_L\,\frac{6\pi^2 n_e}{m_e^2}\,\omega_\chi\cos\theta\sin^4\theta.
 \label{eq:ns-M-LLL-OO-dilute}
\end{equation}
At finite $\omega_\chi \sim m_e$, the vectorized six-cut evaluation reveals a
substantial enhancement beyond Eq.~\eqref{eq:ns-M-LLL-OO-T0} as
$\Omega = \omega_\chi\sin\theta$ approaches $2m_e$: at $B = 10^{15}\,\mathrm{G}$,
$\theta = 60^\circ$, $k_F = 0.05\,m_e$ ($n_e = 9.97\times 10^{29}\,\mathrm{cm}^{-3}$),
and $\omega_\chi = 700\,\mathrm{keV}$, the 1PI pure-LLL O+O amplitude reaches
$|\mathcal M_{\mathrm{1PI,LLL,med}}^{\parallel\parallel}|/g_L = 1.855\,m_e^2$
(versus $1.28\,m_e^2$ from the soft formula), exceeding the vacuum 1PI O+X
amplitude at $x = 0.5$ by a factor of $11.6$ (and virtual $n \ge 1$
higher-Landau-level and dispersed-shell recoil corrections shift this pure-LLL
O+O amplitude by less than $0.6\%$) while O+O remains kinematically open
($\omega_\chi > 2\omega_{\mathrm{cr}} = 579.5\,\mathrm{keV}$).
Moreover, because charge neutrality fixes $n_{e^-} - n_{e^+} = n_e$ even when
a neutron-star crustal or proto-neutron-star layer warms into the nondegenerate
Boltzmann regime ($\mu_e < m_e$), this $C$-breaking channel persists at finite
temperature: at fixed $n_e = 10^{30}\,\mathrm{cm}^{-3}$, increasing $T$ from
$0$ to $20\,\mathrm{keV}$ and $100\,\mathrm{keV}$ reduces the dispersive
crossover $\omega_{\mathrm{cr}}(T)$ modestly from $289.7\,\mathrm{keV}$ to
$285.4\,\mathrm{keV}$ and $270.3\,\mathrm{keV}$ while retaining $77\%$ and
$31\%$ of the zero-temperature O+O decay rate, respectively
(Fig.~\ref{fig:ns-density-channels}(b) and
Table~\ref{tab:ns-density-benchmarks}).

\subsection{1PI+1PR virtual-photon-mixing unification and local three-stage polarization cascade}
\label{subsec:ns-1pr-unification}

A central structural feature of boosted ultralight ALP decay in a strongly
magnetized neutron star emerges when one-particle-reducible (1PR)
virtual-photon-mixing diagrams are included alongside the 1PI triangle.
Because $m_\chi^2 \ll |\Pi_\parallel(k)|$ throughout the sub-MeV band, the
dressed virtual O-mode photon propagator (cf.\ Eq.~\eqref{eq:appB-Dpar-dressed}
with $\Pi_{\mathrm{coeff}}^{\mathrm{tot}}(k) \equiv -\Pi_\parallel(k)$),
\begin{equation}
 D_\parallel^{ab}(k)
 = \frac{i\,\varepsilon_\parallel^a\varepsilon_\parallel^b}{m_\chi^2 - \Pi_\parallel(k)}
 = \frac{i\,\varepsilon_\parallel^a\varepsilon_\parallel^b}{m_\chi^2 + \Pi_{\mathrm{coeff}}^{\mathrm{tot}}(k)},
 \label{eq:ns-Dpar-scalar}
\end{equation}
scales as $O(1/\alpha)$, placing the 1PR process
\begin{equation}
 \chi(k) \;\longrightarrow\; \gamma_\parallel^*(k)
 \;\longrightarrow\; \gamma(p,\lambda_1) + \gamma(q,\lambda_2)
 \label{eq:ns-1pr-process}
\end{equation}
at the same (or lower) order in $\alpha$ as both the 1PI triangle and tree
level.  Physically, the propagating ALP eigenstate in the magnetic field
carries a stationary virtual O-mode admixture,
\begin{equation}
 \theta_{\mathrm{mix}}(k)
 = \frac{\Pi_{\chi\gamma}^\parallel(k)}{m_\chi^2 - \Pi_\parallel(k)}.
 \label{eq:ns-theta-mix}
\end{equation}
Although an on-shell O-mode photon cannot split into $\gamma_\parallel\gamma_\perp$
in vacuum ($n_\parallel > n_\perp$), the virtual O-mode component carried by
the luminal ALP ($k^2 = m_\chi^2 \simeq 0$) is kinematically allowed to split
into both $\gamma_\parallel\gamma_\perp$ (via crossed Adler photon splitting)
and $\gamma_\parallel\gamma_\parallel$ (via the finite-density $C$-breaking
three-photon vertex).  Unlike adiabatic one-photon oscillation,
Eq.~\eqref{eq:ns-1pr-process} is a genuine irreversible $1\to 2$ decay that
remains nonzero even in a strictly homogeneous magnetic field.

As derived in Appendix~\ref{subsec:appB-1pr-derivation}, on the LLL subspace
$\mathcal P_+$ the derivative axion vertex satisfies the exact operator
identity
\begin{equation}
 \frac{1}{2}\slashed k_\parallel\gamma_5\mathcal P_+
 = -\frac{s_e}{2}\left(\omega_\chi\sin\theta\right)
 \left(\varepsilon_{\parallel a}\gamma^a\right)\mathcal P_+,
 \label{eq:ns-AV-Omode-id}
\end{equation}
which links the axion--photon mixing kernel, the O-mode photon self-energy,
and the three-photon splitting vertices with fixed relative signs and
normalizations.  To preserve $O(1/b)$ consistency across all Landau levels
($n \ge 0$), we retain the Tsai vacuum self-energy
\eqref{eq:appB-Pi-par-tsai} in the O-mode propagator and the Schwinger
all-Landau-level mixing form factor \eqref{eq:appB-gmix-schwinger} in the
numerator:
\begin{align}
 \Pi_{\mathrm{coeff}}^{\mathrm{tot}}(k)
 &\equiv -\Pi_\parallel(k)
 = \Pi_{\mathrm{coeff}}^{\mathrm{tot,vac}}(\Omega; b)
 + \Pi_0\exp\!\left(-\frac{k_\perp^2}{2b m_e^2}\right)
   \Delta\mathcal I_{\mathrm{LLL}}^{\mathrm{med}}(k^0,k_z; T,\mu_e),
 \label{eq:ns-Pi-coeff-split}\\[4pt]
 \Pi_{\mathrm{mix}}^{\mathrm{tot}}(k)
 &\equiv \Pi_0\left[
   \rho + \frac{g_{\mathrm{eff}}^{\mathrm{vac}}(\Omega; b)}{g_L}
   + \exp\!\left(-\frac{k_\perp^2}{2b m_e^2}\right)
     \Delta\mathcal I_{\mathrm{LLL}}^{\mathrm{med}}(k^0,k_z; T,\mu_e)
 \right],
 \label{eq:ns-Pi-mix-tot}
\end{align}
where $\Pi_0 \equiv 2\alpha b m_e^2/\pi$.  The all-Landau-level 1PR amplitude
then reads
\begin{equation}
 \mathcal M_{\mathrm{1PR}}^{\lambda_1\lambda_2}(k; p, q)
 = -\frac{\Pi_{\mathrm{mix}}^{\mathrm{tot}}(k)}
         {m_\chi^2 + \Pi_{\mathrm{coeff}}^{\mathrm{tot}}(k)}\,
 \left[g_L\,\mathcal F_{3\gamma,\mathrm{red}}^{\lambda_1\lambda_2}(k; p, q)\right],
 \label{eq:ns-1PR-master}
\end{equation}
where $\mathcal F_{3\gamma,\mathrm{red}}^{\lambda_1\lambda_2}$ is the reduced
one-loop three-photon splitting amplitude defined in Eq.~\eqref{eq:appB-F3gR-def}.
Because $\Pi_{\mathrm{coeff}}^{\mathrm{tot}}(k)$ vanishes at the dispersive
plasma--QED crossover $\omega_\chi = \omega_{\mathrm{cr}}$, the stationary
perturbative mixing approximation holds everywhere outside the narrow
resonance strip $|1 - \omega_{\mathrm{cr}}^2/\omega_\chi^2| \gg |\theta_{\mathrm{mix}}|$
(with $|\theta_{\mathrm{mix}}| \sim 10^{-10}$ at
$g_{\chi\gamma\gamma}^{\mathrm{eff}} = 5\times 10^{-11}\,\mathrm{GeV}^{-1}$),
while inside a spatial crossing shell $\omega_{\mathrm{cr}}(r) = \omega_\chi$
resonant Landau--Zener conversion takes over.  No artificial imaginary pole
regulator is introduced in our numerical evaluations.
Note also the distinction between collinear ($O(\Delta^0)$) and non-collinear
($O(\Delta)$) 1PR amplitudes: parity and charge conjugation forbid only the
\emph{collinear} 1PR amplitudes in X+X and vacuum O+O, whereas off the
collinear axis ($p_T \neq 0$) the $C$-even cubic Euler--Heisenberg vertices
$c_3\mathcal G_1\mathcal G_2 + c_2\mathcal F_1\mathcal F_2$ generate nonzero
$O(\Delta)$ 1PR amplitudes \eqref{eq:appB-noncol-XX}--\eqref{eq:appB-noncol-OO}
that cancel the vacuum X+X tree amplitude down to its tiny $c_2$ residual
($\sim 2.5\times 10^3$ rate suppression at $b_\star = 22.66$), reduce the
vacuum O+O width by $7/15$, and enhance dense X+X below $\omega_{\mathrm{cr}}$
by $|\Pi_{\mathrm{med}}^{\mathrm{LLL}}/\Pi_{\mathrm{coeff}}^{\mathrm{tot}}|^2$
(verified against four-dimensional covariant Euler--Heisenberg $S$-matrix
diagonalization).

The consequences of Eq.~\eqref{eq:ns-1PR-master} in the leading collinear
channels separate \emph{dynamically} according to whether the low-energy
effective diphoton coupling $g_{\chi\gamma\gamma}^{\mathrm{eff}} = (\rho+1)g_L$
is nonzero or vanishes ($\rho = -1$):

\paragraph{1. Finite-density pure-LLL O+O channel: $g_{\chi\gamma\gamma}^{\mathrm{eff}}$ enhancement vs.\ photophobic $O(1/b)$ screening.}
Because every propagator in the pure-LLL $C$-breaking O+O triangle lies in the
LLL, Eq.~\eqref{eq:ns-AV-Omode-id} yields the analytic equality
\begin{equation}
 g_L\,\mathcal F_{3\gamma,\mathrm{red}}^{\parallel\parallel}
 = \mathcal M_{\mathrm{1PI,LLL,med}}^{\parallel\parallel}.
 \label{eq:ns-F3g-equals-1PI-OO}
\end{equation}
Adding the 1PI and 1PR diagrams (which share the same purely imaginary phase
and therefore interfere completely) gives the unified O+O amplitude
\begin{equation}
 \boxed{
 \mathcal M_{\mathrm{1PI+1PR,LLL}}^{\parallel\parallel}
 = \mathcal M_{\mathrm{1PI,LLL,med}}^{\parallel\parallel}\,
 \frac{m_\chi^2 + \Pi_{\mathrm{coeff}}^{\mathrm{tot}}(k) - \Pi_{\mathrm{mix}}^{\mathrm{tot}}(k)}
      {m_\chi^2 + \Pi_{\mathrm{coeff}}^{\mathrm{tot}}(k)}.}
 \label{eq:ns-1PI-1PR-OO}
\end{equation}
For the shift-symmetric photophobic coupling ($\rho = -1$,
$g_{\chi\gamma\gamma}^{\mathrm{eff}} = 0$) with $m_\chi \to 0$, both the
leading LLL vacuum piece and the entire finite-density LLL piece cancel
identically in the numerator, leaving only the positive $O(1/b)$
higher-Landau-level difference \eqref{eq:appB-phob-OO-diff}: asymptotically
$+1/b$ as $b \to \infty$, equal to $+4.23\%$ (rate factor $1.79\times 10^{-3}$)
in the soft limit at $B_\star = 10^{15}\,\mathrm{G}$ and $+3.66\%$ (rate factor
$1.34\times 10^{-3}$) at $\omega_\chi = 700\,\mathrm{keV}$, $\theta = 60^\circ$,
and $k_F = 0.05\,m_e$.  (Retaining higher Landau levels only in
$\Pi_{\mathrm{coeff}}^{\mathrm{tot}}$ while keeping LLL-only mixing would
yield the wrong sign, $-2/b$, and overestimate the photophobic O+O residual
rate by a factor of $3.6\text{--}4.8$.)  For any model with nonzero low-energy
photon coupling $g_{\chi\gamma\gamma}^{\mathrm{eff}} \neq 0$ (including both
the purely photonic ALP with $g_{\chi e} = 0$ and mixed local-plus-loop models
with $\rho \neq -1$), the surviving anomaly-scale numerator
$-g_{\chi\gamma\gamma}^{\mathrm{eff}}\Pi_0 / g_L$ drives the finite-density
O+O amplitude universally in proportion to $g_{\chi\gamma\gamma}^{\mathrm{eff}}$:
\begin{equation}
 \mathcal M_{\mathrm{1PR}}^{\parallel\parallel}\!\left(g_{\chi\gamma\gamma}^{\mathrm{eff}}\right)
 = -\frac{\Pi_0}{m_\chi^2 + \Pi_{\mathrm{coeff}}^{\mathrm{tot}}(k)}\,
 \frac{g_{\chi\gamma\gamma}^{\mathrm{eff}}}{g_L}\,
 \mathcal M_{\mathrm{1PI,LLL,med}}^{\parallel\parallel},
 \label{eq:ns-OO-photonic}
\end{equation}
whose soft-limit enhancement factor per unit $g_L$ is
\begin{equation}
 \frac{-(\rho + 1)\,\Pi_0}{\Pi_{\mathrm{coeff}}^{\mathrm{tot}}(k)}
 \simeq -(\rho + 1)\,\frac{6m_e^2}{\Omega^2\left(1 - \omega_{\mathrm{cr}}^2/\omega_\chi^2\right)}
 \qquad (b \gg 1,\; \Omega \ll 2m_e),
 \label{eq:ns-OO-1PR-boost}
\end{equation}
amplifying the O+O decay width by $10^1\text{--}10^3$ beyond the 1PI triangle
alone.  In particular, Eq.~\eqref{eq:ns-OO-photonic} stays nonzero even for a
purely photonic ALP ($g_{\chi e} \to 0$ at fixed
$g_{\chi\gamma\gamma}^{\mathrm{eff}} = g_0$), because virtual O-mode mixing
followed by medium three-photon splitting requires no tree-level ALP--electron
coupling.

\paragraph{2. Mixed O+X channel: finite-density Adler splitting and model-independent $(g_{\chi\gamma\gamma}^{\mathrm{eff}})^2$ scaling.}
In the O+X channel, the reduced three-photon splitting form factor
$\mathcal F_{3\gamma,\mathrm{red}}^{\parallel\perp}$ admits a closed supercritical
finite-temperature and finite-density limit (derived in
Appendix~\ref{subsec:appB-1pr-derivation} and verified numerically against
converged finite-$b$ Ritus evaluation to $5$ digits):
\begin{equation}
 \mathcal F_{3\gamma,\mathrm{red}}^{\parallel\perp}(\omega_\chi,\theta,x; b\to\infty,T,\mu_e)
 = \Omega^2\left[
   x\,\mathcal J_{\mathrm{LLL}}(k^0,k_z; T,\mu_e)
   - \mathcal J_{\mathrm{LLL}}(x k^0,x k_z; T,\mu_e)
 \right],
 \label{eq:ns-F3gR-inf}
\end{equation}
where $\mathcal J_{\mathrm{LLL}}$ is the combined vacuum-plus-medium LLL
polarization function of Eq.~\eqref{eq:appB-J-LLL-def}.  Combining
Eqs.~\eqref{eq:ns-1PR-master} and
\eqref{eq:ns-F3gR-inf} with the combined vacuum-plus-medium 1PI amplitude
\begin{equation}
 \mathcal F_{\mathrm{1PI}}^{\parallel\perp}(\omega_\chi,\theta,x; b\to\infty,T,\mu_e)
 = x\,\Omega^2\left[
   \mathcal J_{\mathrm{LLL}}(k^0,k_z; T,\mu_e)
   - \mathcal J_{\mathrm{LLL}}(x k^0,x k_z; T,\mu_e)
 \right]
 \label{eq:ns-F1PI-tot-inf}
\end{equation}
produces two contrasting dynamical limits at $b \gg 1$ and $m_\chi \to 0$.
First, for the shift-symmetric photophobic ALP ($\rho = -1$,
$g_{\chi\gamma\gamma}^{\mathrm{eff}} = 0$), the parent-leg function
$\mathcal J_{\mathrm{LLL}}(k)$ cancels identically between 1PI and 1PR:
\begin{equation}
 \mathcal F_{\mathrm{1PI+1PR,\rho=-1}}^{\parallel\perp}(\omega_\chi,\theta,x; b\to\infty,T,\mu_e)
 = \Omega^2(1 - x)\,\mathcal J_{\mathrm{LLL}}(x k^0,x k_z; T,\mu_e).
 \label{eq:ns-phob-1PI-1PR-OX}
\end{equation}
This removes the $\Omega \to 2m_e$ square-root threshold singularity on the
parent ALP leg, shifts the O-mode energy spectrum toward larger $x$
($\langle x_\parallel \rangle = 0.644$ at $\Omega = 1.2m_e$ using all-LL
mixing versus $0.573$ for 1PI alone), and drives the photophobic O+X amplitude
smoothly to zero right at the plasma threshold $x\omega_\chi = \omega_{\mathrm{cr}}$.
Second, for any ALP with nonzero low-energy photon coupling
$g_{\chi\gamma\gamma}^{\mathrm{eff}} \neq 0$, the leading $O(\alpha^0)$ 1PR
amplitude depends \emph{solely} on $g_{\chi\gamma\gamma}^{\mathrm{eff}}$, with
its vacuum limit matching the all-orders Euler--Heisenberg cubic derivative
\eqref{eq:appB-dln-c3} \cite{Adler1971,BaierMilsteinShaisultanov1996} (and the
plasma piece carrying the LLL factor unity in the $b \gg 1$ limit, a $\sim 7\%$
correction at $b_\star = 22.66$):
\begin{equation}
 \mathcal M_{\mathrm{1PR}}^{\parallel\perp}
 \;\xrightarrow{\Omega \ll 2m_e}\;
 -g_{\chi\gamma\gamma}^{\mathrm{eff}}\,
 \Omega^2(1 - x)\,
 \frac{x\left(-d\ln c_3/d\ln b\right) + \omega_{\mathrm{cr}}^2/\omega_\chi^2}
      {1 - \omega_{\mathrm{cr}}^2/\omega_\chi^2}.
 \label{eq:ns-photonic-1PR-soft}
\end{equation}
We have verified Eq.~\eqref{eq:ns-photonic-1PR-soft} independently against
four-dimensional covariant Euler--Heisenberg $S$-matrix diagonalization,
agreeing to $2\times 10^{-4}$
at weak field ($b = 0.1$) and to $O(\delta_\parallel) \simeq 5\times 10^{-3}$
at $b_\star = 22.66$ across azimuthal angles $\phi$.  The model-independent
dynamical result is therefore simple: the leading $O(\alpha^0)$ 1PR decay rate
scales strictly as $(g_{\chi\gamma\gamma}^{\mathrm{eff}})^2$ and exceeds the
dispersive tree-level rate by a factor of $9.7\times 10^2\text{--}1.3\times 10^3$
across $20\text{--}950\,\mathrm{keV}$ regardless of whether
$g_{\chi\gamma\gamma}^{\mathrm{eff}}$ originates from a purely photonic
interaction ($g_{\chi e} = 0$) or from a mixed local-plus-loop sector
($\rho \neq -1$), whereas the photophobic benchmark ($\rho = -1$) lacks this
$O(\alpha^0)$ term altogether.  As $\omega_\chi \to \omega_{\mathrm{cr}}^+$,
the near-resonant denominator in Eq.~\eqref{eq:ns-photonic-1PR-soft} is regulated
naturally by the shrinking O+X phase-space interval without any artificial
regulator:
\begin{equation}
 \frac{1}{\left(1 - \omega_{\mathrm{cr}}^2/\omega_\chi^2\right)^2}
 \int_{\omega_{\mathrm{cr}}/\omega_\chi}^{1} dx\,(1 - x)^2
 \;\simeq\;
 \frac{1}{12}\left(1 - \frac{\omega_{\mathrm{cr}}}{\omega_\chi}\right),
 \label{eq:ns-OX-threshold-reg}
\end{equation}
verified numerically without an artificial pole regulator down to
$(\omega_\chi - \omega_{\mathrm{cr}})/\omega_{\mathrm{cr}} = 2\times 10^{-5}$
(converging to $3\times 10^{-4}$).

\begin{table}[t]
\centering
\renewcommand{\arraystretch}{1.25}
\setlength{\tabcolsep}{2.4pt}
\footnotesize
\caption{Particle-free magnetized vacuum neutron-star surface benchmarks
($B_\star = 10^{15}\,\mathrm{G}$, $b_\star = 22.66$, $\theta = \pi/2$,
$m_\chi \ll \omega_\chi$, $n_e = 0$, $T = 0$, $\omega_p \to 0$) computed with
all-Landau-level Tsai photon dispersion $(n_\parallel, Z_\parallel)$, Schwinger
mixing $g_{\mathrm{eff}}^{\mathrm{vac}}$, and Pauli--Villars-regularized
$\mathcal F_{3\gamma,\mathrm{red}}$.  Purely photonic ($g_{\chi e}=0$) and
mixed ($\rho = +1$, $g_L = g_0/2$) ALPs are compared at the \emph{same}
low-energy effective coupling $g_{\chi\gamma\gamma}^{\mathrm{eff}} = g_0$,
demonstrating the model-independent $(g_{\chi\gamma\gamma}^{\mathrm{eff}})^2$
scaling of the 1PR rate; the photophobic benchmark ($\rho = -1$, whose
$k\to 0$ coupling vanishes) is quoted per unit $g_L = g_0$.  Columns 2, 7, and
8 report the $m_\chi$-independent dimensionless width, absolute decay rate
$\Gamma$, and decay length $\ell_{\mathrm{dec}} = c/\Gamma$ at the benchmark
$g_0 = 5\times 10^{-11}\,\mathrm{GeV}^{-1}$, allowed by the CERN Axion Solar
Telescope (CAST) and horizontal-branch (HB) stellar-cooling bounds.}
\label{tab:ns-vacuum-benchmarks}
\begin{tabular}{cccccccc}
\hline
$\omega_\chi$ & $\Gamma_{\mathrm{phot}}^{\mathrm{full}}/(g_0^2 m_e^3)$ & $\Gamma_{\rho=-1}^{\mathrm{1PI}}/\Gamma_{\mathrm{tree}}$ & $\Gamma_{\rho=-1}^{\mathrm{full}}/\Gamma_{\mathrm{tree}}$ & $\Gamma_{\mathrm{phot}}^{\mathrm{full}}/\Gamma_{\mathrm{tree}}$ & $\Gamma_{\rho=+1}^{\mathrm{full}}/\Gamma_{\mathrm{tree}}$ & $\Gamma_{\mathrm{phot}}^{\mathrm{full}}$ & $\ell_{\mathrm{dec}}^{\mathrm{phot}}$ \\
{[keV]} & ($g_{\mathrm{eff}}=g_0$) & ($g_L=g_0$) & ($g_L=g_0$) & ($g_{\chi e}=0$) & ($g_{\mathrm{eff}}=g_0$) & $[\mathrm{s}^{-1}]$ & $[\mathrm{km}]$ \\
\hline
$20$  & $3.37{\times}10^{-8}$ & $1.19{\times}10^{-4}$ & $1.57{\times}10^{-5}$ & $9.68{\times}10^{2}$ & $9.68{\times}10^{2}$ & $1.71{\times}10^{-14}$ & $1.76{\times}10^{19}$ \\
$100$ & $4.26{\times}10^{-6}$ & $7.54{\times}10^{-2}$ & $9.81{\times}10^{-3}$ & $9.73{\times}10^{2}$ & $9.71{\times}10^{2}$ & $2.16{\times}10^{-12}$ & $1.39{\times}10^{17}$ \\
$250$ & $7.13{\times}10^{-5}$ & $3.17$                & $3.83{\times}10^{-1}$ & $1.00{\times}10^{3}$ & $9.83{\times}10^{2}$ & $3.61{\times}10^{-11}$ & $8.30{\times}10^{15}$ \\
$500$ & $7.36{\times}10^{-4}$ & $6.84{\times}10^{1}$  & $6.12$                & $1.10{\times}10^{3}$ & $1.02{\times}10^{3}$ & $3.73{\times}10^{-10}$ & $8.04{\times}10^{14}$ \\
$800$ & $5.56{\times}10^{-3}$ & $1.09{\times}10^{3}$  & $3.77{\times}10^{1}$  & $1.26{\times}10^{3}$ & $1.06{\times}10^{3}$ & $2.82{\times}10^{-9}$  & $1.06{\times}10^{14}$ \\
$950$ & $1.66{\times}10^{-2}$ & $7.66{\times}10^{3}$  & $6.35{\times}10^{1}$  & $1.26{\times}10^{3}$ & $1.00{\times}10^{3}$ & $8.43{\times}10^{-9}$  & $3.56{\times}10^{13}$ \\
\hline
\end{tabular}
\end{table}

\begin{table}[tbp]
\centering
\renewcommand{\arraystretch}{1.25}
\setlength{\tabcolsep}{1.9pt}
\footnotesize
\caption{Local Compton-opaque finite-density and finite-temperature
neutron-star benchmarks at $B = 10^{15}\,\mathrm{G}$ ($b = 22.66$),
$\omega_\chi = 700\,\mathrm{keV}$, and $\theta = 60^\circ$, evaluated with
dispersive Tsai+LLL thresholds $\omega_{\mathrm{cr}}$, finite-$b$ medium O+X
cuts, all-LL mixing, and non-collinear 1PR X+X/O+O amplitudes (without an
artificial pole regulator).  Dimensionless widths $\Gamma/(g_0^2 m_e^3)$ are
listed for tree level, full 1PI+1PR photophobic ALP ($\rho = -1$, per unit
$g_L = g_0$), purely photonic ALP ($g_{\chi e} = 0$, resolved into O+O and
O+X), and mixed ALP ($\rho = +1$, $g_L = g_0/2$ so
$g_{\chi\gamma\gamma}^{\mathrm{eff}} = g_0$, total width; matching the photonic
total to within $1\%$ at $k_F = 0.05\,m_e$, $1.8\%$ at $k_F = 0.01\,m_e$,
$9\text{--}10\%$ at $k_F \le 0.001\,m_e$, and $17\%$ at $k_F = 0.5\,m_e$),
together with the local production linear polarization
$\Pi_{\mathrm{lin}}^{\mathrm{prod}}$.  Dispersive closures occur at
$k_F = 0.0733\,m_e$ ($2\omega_{\mathrm{cr}} = \omega_\chi$) and
$k_F = 0.311\,m_e$ ($\omega_{\mathrm{cr}} = \omega_\chi$).  At
$n_e \gtrsim 10^{28}\,\mathrm{cm}^{-3}$ the medium has Thomson optical depth
$\tau_T \sim 10^6\text{--}10^{11}$, so these entries represent local
microscopic energy-deposition rates rather than escaping photon fluxes.}
\label{tab:ns-density-benchmarks}
\begin{tabular}{cccccccccc}
\hline
$k_F/m_e$ & $T$ & $n_e$ & $\omega_{\mathrm{cr}}$ & $\Gamma_{\mathrm{tree}}^{\mathrm{tot}}$ & $\Gamma_{\rho=-1}^{\mathrm{full}}$ & $\Gamma_{\mathrm{phot}}^{\parallel\parallel}$ & $\Gamma_{\mathrm{phot}}^{\parallel\perp}$ & $\Gamma_{\rho=+1}^{\mathrm{tot}}$ & $\Pi_{\mathrm{lin}}^{\mathrm{phot}}/\Pi_{\mathrm{lin}}^{\rho=-1}$ \\
 & [keV] & $[\mathrm{cm}^{-3}]$ & [keV] & & ($g_L=g_0$) & ($g_{\chi e}=0$) & ($g_{\chi e}=0$) & ($g_{\mathrm{eff}}=g_0$) & (local prod.) \\
\hline
$0$     & $0$   & $0$                  & $0.0$   & $1.16{\times}10^{-6}$ & $1.53{\times}10^{-5}$ & $3.12{\times}10^{-7}$ & $1.35{\times}10^{-3}$ & $1.21{\times}10^{-3}$ & $+0.000/{+}0.002$ \\
$0.001$ & $0$   & $1.99{\times}10^{28}$ & $41.1$  & $1.10{\times}10^{-6}$ & $1.49{\times}10^{-5}$ & $1.15{\times}10^{-4}$ & $1.37{\times}10^{-3}$ & $1.35{\times}10^{-3}$ & $+0.078/{+}0.002$ \\
$0.010$ & $0$   & $1.99{\times}10^{29}$ & $130.0$ & $7.89{\times}10^{-7}$ & $1.32{\times}10^{-5}$ & $1.15{\times}10^{-2}$ & $1.51{\times}10^{-3}$ & $1.28{\times}10^{-2}$ & $+0.884/{+}0.076$ \\
$0.050$ & $0$   & $9.97{\times}10^{29}$ & $289.7$ & $2.63{\times}10^{-7}$ & $2.59{\times}10^{-5}$ & $2.41{\times}10^{-1}$ & $1.85{\times}10^{-3}$ & $2.41{\times}10^{-1}$ & $+0.992/{+}0.802$ \\
$0.050$ & $20$  & $9.97{\times}10^{29}$ & $285.4$ & $2.72{\times}10^{-7}$ & $2.13{\times}10^{-5}$ & $1.85{\times}10^{-1}$ & $1.84{\times}10^{-3}$ & $1.85{\times}10^{-1}$ & $+0.990/{+}0.751$ \\
$0.050$ & $100$ & $9.97{\times}10^{29}$ & $270.3$ & $3.05{\times}10^{-7}$ & $1.23{\times}10^{-5}$ & $7.44{\times}10^{-2}$ & $1.82{\times}10^{-3}$ & $7.54{\times}10^{-2}$ & $+0.976/{+}0.522$ \\
$0.150$ & $0$   & $2.99{\times}10^{30}$ & $496.8$ & $4.55{\times}10^{-8}$ & $4.67{\times}10^{-7}$ & $0$                   & $1.70{\times}10^{-3}$ & $1.68{\times}10^{-3}$ & $-0.000/{-}0.000$ \\
$0.500$ & $0$   & $9.97{\times}10^{30}$ & $865.2$ & $6.94{\times}10^{-10}$ & $1.70{\times}10^{-10}$ & $0$                 & $0$                   & $4.25{\times}10^{-9}$ & $-1.000/{-}1.000$ \\
\hline
\end{tabular}
\end{table}

\begin{figure}[tbp]
 \centering
 \includegraphics[width=0.93\textwidth]{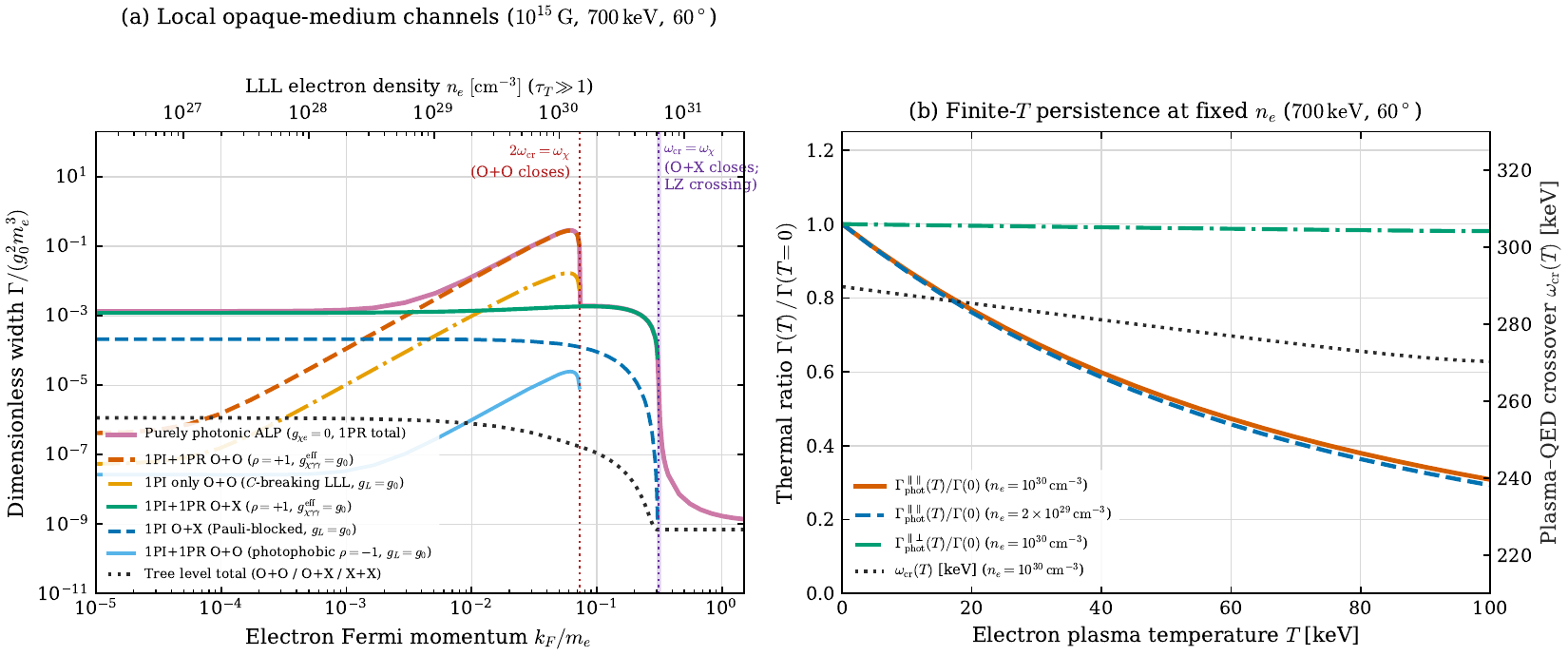}
 \caption{Local Compton-opaque finite-density and finite-temperature channel
 hierarchy in a strongly magnetized neutron-star plasma
 ($B = 10^{15}\,\mathrm{G}$, $\omega_\chi = 700\,\mathrm{keV}$,
 $\theta = 60^\circ$).  Panel~(a) sweeps the electron Fermi momentum $k_F/m_e$
 (and corresponding LLL electron density $n_e$, top axis, where $\tau_T \gg 1$),
 contrasting the quadratic $n_e^2$ growth of the $C$-breaking pure-LLL O+O
 channel (enhanced by 1PR in proportion to $(g_{\chi\gamma\gamma}^{\mathrm{eff}})^2$
 for purely photonic and mixed $\rho = +1$ ALPs, and screened to the positive
 $O(1/b)$ all-LL residual for the photophobic $\rho = -1$ ALP) against
 Pauli-blocked O+X, tree-level widths, and non-collinear 1PR-enhanced X+X
 across the dispersive closures at $2\omega_{\mathrm{cr}} = \omega_\chi$
 ($k_F = 0.0733\,m_e$) and $\omega_{\mathrm{cr}} = \omega_\chi$
 ($k_F = 0.311\,m_e$, shaded band marking the resonant Landau--Zener crossing).
 Panel~(b) shows the persistence of the finite-density photonic O+O and O+X
 widths and the slow decline of the dispersive crossover $\omega_{\mathrm{cr}}(T)$
 (right axis) as the plasma temperature increases at fixed net electron density
 $n_e$ from $T = 0$ into the warm nondegenerate regime $T = 100\,\mathrm{keV}$.}
 \label{fig:ns-density-channels}
\end{figure}

\begin{figure}[tbp]
 \centering
 \includegraphics[width=0.93\textwidth]{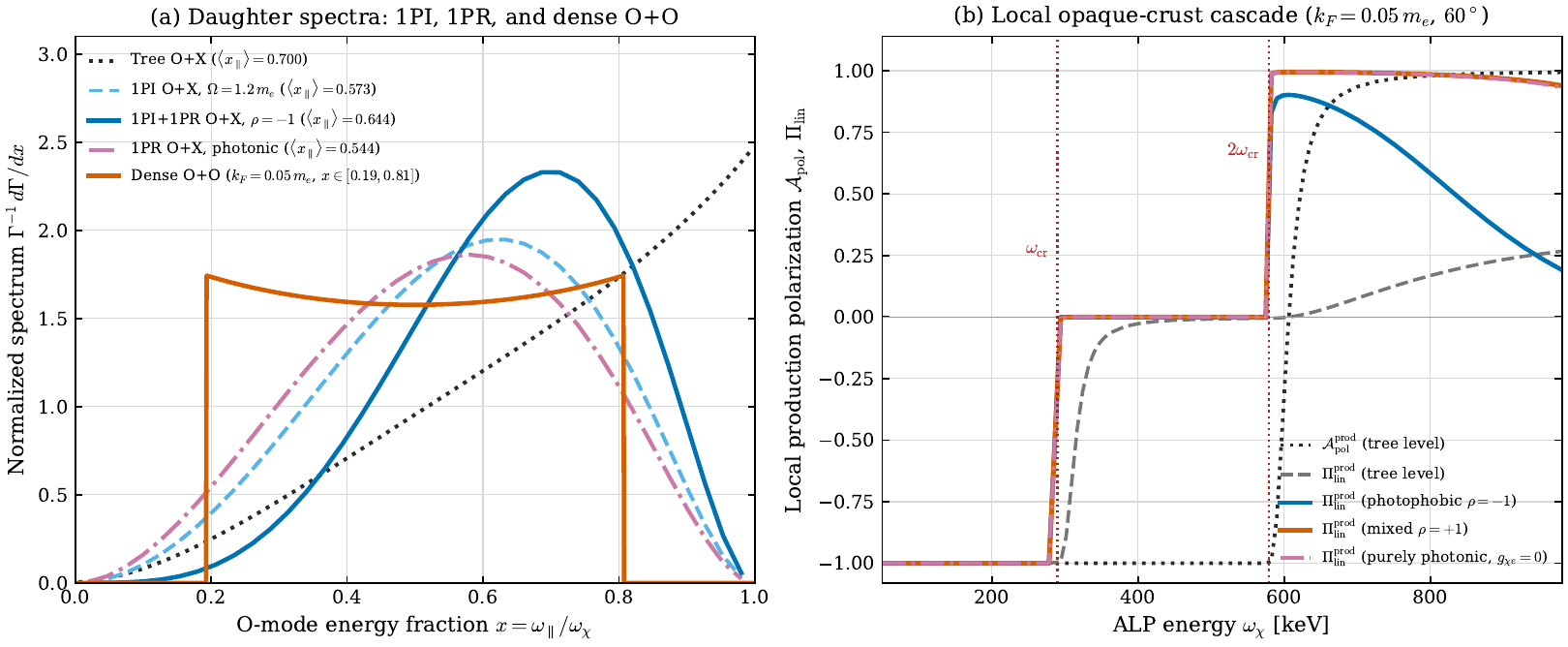}
 \caption{Daughter-photon spectra and local opaque-crust production-polarization
 cascade at $B = 10^{15}\,\mathrm{G}$.  Panel~(a) compares normalized O-mode
 energy distributions $\Gamma^{-1}d\Gamma/dx$ for tree-level O+X, 1PI O+X,
 all-LL 1PI+1PR photophobic ($\rho = -1$) O+X, purely photonic 1PR O+X (all at
 $\Omega = 1.2m_e$), and the finite-density $C$-breaking O+O channel at
 $k_F = 0.05\,m_e$, $\omega_\chi = 700\,\mathrm{keV}$, $\theta = 60^\circ$
 (showing the dispersive plasma-gap cutoffs at $x_{\min,\max} = 0.19, 0.81$).
 Panel~(b) displays the local production linear polarization
 $\Pi_{\mathrm{lin}}^{\mathrm{prod}}$ in the same Compton-opaque magnetized
 plasma ($\omega_{\mathrm{cr}} = 289.7\,\mathrm{keV}$): pure X-mode
 ($\Pi_{\mathrm{lin}}^{\mathrm{prod}} = -1$) below $\omega_{\mathrm{cr}}$,
 equal O+X ($\Pi_{\mathrm{lin}}^{\mathrm{prod}} = 0$) in
 $(\omega_{\mathrm{cr}}, 2\omega_{\mathrm{cr}})$, and a jump to pure O-mode
 ($\Pi_{\mathrm{lin}}^{\mathrm{prod}} \to +1$) above $2\omega_{\mathrm{cr}}$
 that stays above $+0.93$ for $g_{\chi\gamma\gamma}^{\mathrm{eff}} \neq 0$
 models while depolarizing toward $+0.19$ for the all-LL-screened photophobic
 benchmark ($\rho = -1$).}
 \label{fig:ns-polarization-spectra}
\end{figure}

Tables~\ref{tab:ns-vacuum-benchmarks} and \ref{tab:ns-density-benchmarks}
together with Figs.~\ref{fig:ns-tree-vs-oneloop}(b),
\ref{fig:ns-density-channels}, and \ref{fig:ns-polarization-spectra} summarize
the quantitative hierarchy across both vacuum and finite-density neutron-star
regimes.  In vacuum at $B = 10^{15}\,\mathrm{G}$
(Table~\ref{tab:ns-vacuum-benchmarks}), the 1PI-only photophobic rate (at unit
$g_L = g_0$) overtakes the dispersive tree-level rate at
$\omega_\chi = 190\,\mathrm{keV}$, whereas including all-LL 1PR shifts this
crossover to $319\,\mathrm{keV}$ while still exceeding tree level by
$63.5\times$ at $950\,\mathrm{keV}$.  Meanwhile, 1PR Adler splitting elevates
any model with $g_{\chi\gamma\gamma}^{\mathrm{eff}} = g_0$ (both purely
photonic $g_{\chi e} = 0$ and mixed $\rho = +1$ with $g_L = g_0/2$) above the
dispersive tree width by $9.7\times 10^2$ to $1.26\times 10^3$ across
$20\text{--}950\,\mathrm{keV}$, yielding physical widths
$\Gamma_{\mathrm{phot}}^{\mathrm{full}} = 1.71\times 10^{-14}$ to
$8.43\times 10^{-9}\,\mathrm{s}^{-1}$ (decay lengths $1.76\times 10^{19}$ down
to $3.56\times 10^{13}\,\mathrm{km}$) at
$g_{\chi\gamma\gamma}^{\mathrm{eff}} = 5\times 10^{-11}\,\mathrm{GeV}^{-1}$.
When comparing models against stellar-cooling constraints, it is important to
separate dynamical effects from coupling normalization: dynamically, the
\emph{leading} 1PR term scales universally as $(g_{\chi\gamma\gamma}^{\mathrm{eff}})^2$
across all $g_{\chi\gamma\gamma}^{\mathrm{eff}} \neq 0$ models, while the total
1PI+1PR vacuum widths of purely photonic ($g_{\chi e}=0$) and mixed ($\rho=+1$)
ALPs at common $g_{\chi\gamma\gamma}^{\mathrm{eff}} = g_0$ agree to better than
$2\%$ up to $250\,\mathrm{keV}$ and differ by $7.5\%$, $19\%$, and $26\%$ at
$500$, $800$, and $950\,\mathrm{keV}$ (Table~\ref{tab:ns-vacuum-benchmarks})
because the subleading finite-$\Omega$ 1PI electron triangle scales with $g_L$
rather than $g_{\chi\gamma\gamma}^{\mathrm{eff}}$.  By contrast, the photophobic
($\rho = -1$) model is dynamically suppressed by $\Omega^4/m_e^4$ in vacuum
O+X and by $O(1/b^2)$ in dense O+O.  Separately, tip-of-the-red-giant-branch
(TRGB) and white-dwarf cooling bounds restrict the electron Yukawa coupling to
$g_{\chi e} \lesssim 1.6\times 10^{-13}$ \cite{CapozziRaffelt2020}, i.e.,
$g_L = \alpha g_{\chi e}/(\pi m_e) \lesssim 7.3\times 10^{-13}\,\mathrm{GeV}^{-1}$,
nearly two orders of magnitude below the CERN Axion Solar Telescope (CAST)
photon-coupling limit
$g_{\chi\gamma\gamma}^{\mathrm{eff}} \lesssim 6.6\times 10^{-11}\,\mathrm{GeV}^{-1}$
\cite{Anastassopoulos2017} (and comparable globular-cluster horizontal-branch
(HB) bounds \cite{Dolan2022HB}).  Thus, for an ALP whose low-energy photon coupling is induced
purely via $g_{\chi e}$ with $|\rho| \sim O(1)$, the TRGB bound reduces
$(g_{\chi\gamma\gamma}^{\mathrm{eff}})^2$ by $(2g_L/g_0)^2 \sim 8\times 10^{-4}$
relative to a purely photonic ALP saturating the CAST/HB limit---a difference
set by the experimental coupling bounds rather than by the strong-field
dynamics.

In a dense magnetized plasma (Fig.~\ref{fig:ns-density-channels}(a) and
Table~\ref{tab:ns-density-benchmarks}), the local microscopic rate hierarchy is
strongly reshaped by electron density.  At $\omega_\chi = 700\,\mathrm{keV}$
and $\theta = 60^\circ$, the $C$-breaking pure-LLL O+O width grows quadratically
with $n_e$ and overtakes the vacuum 1PR O+X width once
$k_F \gtrsim 3.5\times 10^{-3}\,m_e$ ($n_e \gtrsim 7\times 10^{28}\,\mathrm{cm}^{-3}$).
At $k_F = 0.05\,m_e$ ($n_e = 9.97\times 10^{29}\,\mathrm{cm}^{-3}$,
$\omega_{\mathrm{cr}} = 289.7\,\mathrm{keV}$), the purely photonic 1PR O+O
width reaches $\Gamma_{\mathrm{phot}}^{\parallel\parallel}/(g_0^2 m_e^3) = 0.241$
(matched closely by mixed $\rho = +1$ at the same
$g_{\chi\gamma\gamma}^{\mathrm{eff}} = g_0$)---$179\times$ larger than the
vacuum 1PR O+X rate ($1.35\times 10^{-3}$), $130\times$ larger than the dense
1PR O+X rate ($1.85\times 10^{-3}$), and $9.2\times 10^5$ times larger than
tree level---before O+O closes abruptly at the dispersive threshold
$k_F = 0.0733\,m_e$ ($2\omega_{\mathrm{cr}} = \omega_\chi$).  In vacuum
($k_F = 0$), by contrast, non-collinear 1PR reduces O+O by $7/15$ (to
$3.12\times 10^{-7}$) and suppresses X+X to $2.42\times 10^{-13}$.  Between
$k_F = 0.0733\,m_e$ and $k_F = 0.311\,m_e$, only O+X (and tiny X+X) remains
open; above $k_F = 0.311\,m_e$ ($\omega_{\mathrm{cr}} > \omega_\chi$), both
O+O and O+X are blocked by the plasma gap and only pure X+X survives, where
non-collinear 1PR \eqref{eq:appB-noncol-XX} enhances photonic X+X by $7.4\times$
over tree level (to $5.14\times 10^{-9}$ at $k_F = 0.5\,m_e$) while the
photophobic benchmark ($\rho = -1$, per unit $g_L = g_0$) reaches
$1.70\times 10^{-10}$ (combining finite-$\Omega$ vacuum+medium 1PI
\eqref{eq:ns-anomaly-unscreening} with non-collinear 1PR).

Figure~\ref{fig:ns-polarization-spectra} summarizes the resulting spectral and
local production-polarization structure.  In Panel~(a), the dense $C$-breaking
O+O spectrum is confined sharply inside the dispersive plasma-open window
$[x_{\min}, x_{\max}] = [0.19, 0.81]$, while the vacuum O+X spectra shift
progressively between purely photonic ($\langle x_\parallel \rangle = 0.544$),
1PI ($0.573$), all-LL photophobic ($0.644$), and tree level ($0.700$).
Panel~(b) displays the local \emph{three-stage production-polarization cascade}
across $\omega_{\mathrm{cr}} = 289.7\,\mathrm{keV}$ and
$2\omega_{\mathrm{cr}} = 579.5\,\mathrm{keV}$ at $k_F = 0.05\,m_e$,
$\theta = 60^\circ$: below $\omega_{\mathrm{cr}}$ all models produce pure
X-mode ($\Pi_{\mathrm{lin}}^{\mathrm{prod}} = -1$); between
$\omega_{\mathrm{cr}}$ and $2\omega_{\mathrm{cr}}$ one-loop and 1PR O+X drive
$\Pi_{\mathrm{lin}}^{\mathrm{prod}} = 0$; and above $2\omega_{\mathrm{cr}}$ the
ignition of the $C$-breaking pure-LLL O+O channel flips
$\Pi_{\mathrm{lin}}^{\mathrm{prod}}$ sharply to $+1$ (pure O-mode).  While
$g_{\chi\gamma\gamma}^{\mathrm{eff}} \neq 0$ models (purely photonic and
$\rho = +1$) remain above $+0.93$ up to $980\,\mathrm{keV}$ ($+0.933$ and
$+0.940$), the photophobic benchmark ($\rho = -1$) depolarizes toward $+0.19$
at $980\,\mathrm{keV}$ as O+X overtakes its screened O+O residual.  Because
$n_e \sim 10^{30}\,\mathrm{cm}^{-3}$ is deeply Compton-opaque, this cascade is
a microscopic local heating diagnostic rather than a directly observable
escaping polarization signal.

\subsection{Opaque crustal deposition, dipole magnetosphere integration, GR effects, and flux comparison with X-ray/gamma-ray limits}
\label{subsec:ns-dipole-comparison}

To translate the local microscopic widths into neutron-star observables, we
separate two physically distinct transport regimes that differ in photon
optical depth by more than eleven orders of magnitude: the
\emph{Compton-opaque dense crust or proto-neutron-star mantle}
($n_e \sim 10^{28}\text{--}10^{31}\,\mathrm{cm}^{-3}$) and the
\emph{optically thin dipole magnetosphere} ($n_e \ll 10^{19}\,\mathrm{cm}^{-3}$).

At the benchmark density $n_e = 1.0\times 10^{30}\,\mathrm{cm}^{-3}$
($k_F = 0.05\,m_e$, corresponding to iron-crust mass density
$\rho \simeq 3.6\times 10^6\,\mathrm{g\,cm}^{-3}$), the degenerate LLL
hydrostatic scale height on a mature neutron star ($M = 1.4\,M_\odot$,
$R_\star = 12\,\mathrm{km}$, $g_{\mathrm{GR}} \simeq 1.59\times 10^{14}\,\mathrm{cm\,s}^{-2}$)
is only $H_{\mathrm{deg}} \simeq 5.1\,\mathrm{cm}$ (whereas kilometer-scale
density heights at $\rho \sim 10^6\,\mathrm{g\,cm}^{-3}$ occur only in hot,
$T \sim \text{few MeV}$, pair-rich proto-neutron-star mantles).  Moreover, at
$B = 10^{15}\,\mathrm{G}$ and typical mature surface temperatures
$T \lesssim 10^6\text{--}10^7\,\mathrm{K}$, magnetic condensation turns the
outermost skin of an iron crust into a bound metallic/molecular condensed phase
at $\rho_s \sim 10^5\text{--}10^6\,\mathrm{g\,cm}^{-3}$ \cite{Lai2001}, so a
free-electron-gas treatment applies only below the condensed skin (or in hotter
gaseous atmospheres) where electrons are pressure- or thermally ionized.  Even
across a single crustal scale height $H_{\mathrm{deg}} \simeq 5.1\,\mathrm{cm}$,
the Thomson optical depth is $\tau_T = \sigma_T n_e H_{\mathrm{deg}} \simeq 3.4\times 10^6$
(reaching $\tau_T \sim 10^{11}$ over a kilometer-scale mantle, with even
magnetically suppressed X-mode optical depths exceeding $10^8$).  Optical
thinness ($\tau_T \lesssim 1$) is attained only once
$n_e \lesssim 10^{19}\,\mathrm{cm}^{-3}$.  Accordingly, the finite-density
$C$-breaking O+O channel of Table~\ref{tab:ns-density-benchmarks} and
Figs.~\ref{fig:ns-density-channels}--\ref{fig:ns-polarization-spectra} acts as
a \emph{local opaque energy-deposition} (internal heating) rate rather than a
source of directly escaping gamma rays: at $B = 10^{15}\,\mathrm{G}$,
$\omega_\chi = 700\,\mathrm{keV}$, $\theta = 60^\circ$, and $k_F = 0.05\,m_e$,
the local deposition probability per unit path length is
\begin{equation}
 \frac{dP_{\mathrm{dep}}}{dz}
 = \frac{\Gamma_{\mathrm{tot}}}{c}
 = \begin{cases}
  4.11\times 10^{-13}\,\mathrm{km}^{-1}, & \text{photonic } (g_{\mathrm{eff}} = 5\times 10^{-11}\,\mathrm{GeV}^{-1}),\\[4pt]
  3.19\times 10^{-16}\,\mathrm{km}^{-1}, & \text{mixed } \rho=+1\ (g_L = 7\times 10^{-13}\,\mathrm{GeV}^{-1}),\\[4pt]
  8.59\times 10^{-21}\,\mathrm{km}^{-1}, & \text{photophobic } \rho=-1\ (g_L = 7\times 10^{-13}\,\mathrm{GeV}^{-1}).
 \end{cases}
 \label{eq:ns-opaque-deposition}
\end{equation}
Across a $100\,\mathrm{m}$ degenerate outer-crust column (or a $1.8\,\mathrm{km}$
hot proto-neutron-star mantle), the purely photonic benchmark deposits
$P_{\mathrm{dep}} \sim 4\times 10^{-14}$ (or $\sim 7\times 10^{-13}$) locally
into thermal crust/mantle heating.

For directly escaping photons, we integrate the local vacuum widths across the
\emph{optically thin dipole magnetosphere} ($r \ge R_\star$,
$n_e \ll 10^{19}\,\mathrm{cm}^{-3}$).  As a transparent flat-space reference
profile, we take
\begin{equation}
 b(r) = b_\star\left(\frac{R_\star}{r}\right)^3,
 \qquad
 B_\star = 10^{15}\,\mathrm{G},
 \qquad
 R_\star = 12\,\mathrm{km},
 \label{eq:ns-dipole-and-density-profile}
\end{equation}
at fixed pitch angle $\theta = 60^\circ$, giving the radially integrated
two-photon decay probability
\begin{equation}
 P_{\gamma\gamma}(\omega_\chi,\theta)
 = \int_{R_\star}^{\infty}\frac{dr}{r}\,
 \left[r\,\Gamma_{\mathrm{tot}}\!\left(\omega_\chi,\theta; b(r)\right)\right].
 \label{eq:ns-dipole-prob}
\end{equation}
To satisfy stellar-cooling bounds simultaneously, we evaluate the purely
photonic ALP ($g_{\chi e} = 0$) at the CAST and horizontal-branch benchmark coupling
$g_{\chi\gamma\gamma}^{\mathrm{eff}} = g_0 = 5\times 10^{-11}\,\mathrm{GeV}^{-1}$
\cite{Anastassopoulos2017,Dolan2022HB}, while evaluating electron-coupled mixed ($\rho = +1$) and
photophobic ($\rho = -1$) benchmarks at the TRGB/white-dwarf-allowed coupling
$g_L = 7\times 10^{-13}\,\mathrm{GeV}^{-1}$
($g_{\chi e} = 1.54\times 10^{-13} < 1.6\times 10^{-13}$
\cite{CapozziRaffelt2020}), alongside the unconstrained $g_L = g_0$ reference
for $\rho = -1$ to isolate purely dynamical differences.

\begin{figure}[tbp]
 \centering
 \includegraphics[width=0.93\textwidth]{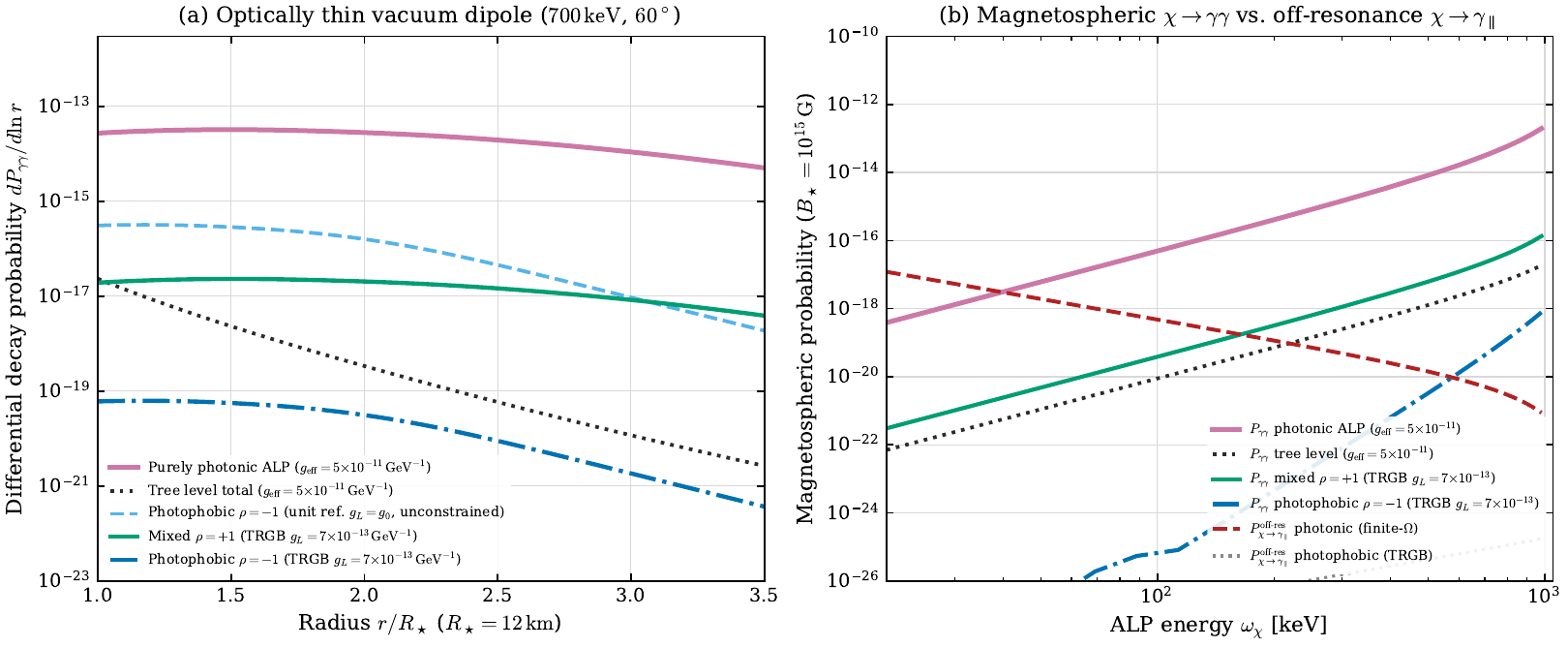}
 \caption{Optically thin vacuum dipole magnetosphere integration and
 comparison with finite-$\Omega$ off-resonance one-photon conversion at
 $B_\star = 10^{15}\,\mathrm{G}$, $R_\star = 12\,\mathrm{km}$, and
 $\theta = 60^\circ$, enforcing stellar-cooling-compliant couplings: purely
 photonic ALP and tree level at $g_{\chi\gamma\gamma}^{\mathrm{eff}} = 5\times 10^{-11}\,\mathrm{GeV}^{-1}$
 ($g_{\chi e} = 0$) versus electron-coupled mixed ($\rho = +1$) and
 photophobic ($\rho = -1$) ALPs at the TRGB-allowed value
 $g_L = 7\times 10^{-13}\,\mathrm{GeV}^{-1}$ (with the unconstrained
 $g_L = g_0$ photophobic reference shown dashed in Panel~(a) to isolate the
 dynamical suppression).  Panel~(a) shows the differential decay probability
 $dP_{\gamma\gamma}/d\ln r$ at $\omega_\chi = 700\,\mathrm{keV}$.  Panel~(b)
 compares the radially integrated magnetospheric decay probabilities
 $P_{\gamma\gamma}$ against QED-dephased off-resonance one-photon conversion
 $P_{\chi\to\gamma_\parallel}^{\mathrm{off\text{-}res}}$ evaluated with
 all-Landau-level Tsai vacuum polarization and Schwinger mixing.}
 \label{fig:ns-dipole-comparison}
\end{figure}

Figure~\ref{fig:ns-dipole-comparison}(a) displays $dP_{\gamma\gamma}/d\ln r = r\Gamma_{\mathrm{tot}}(r)$
at $\omega_\chi = 700\,\mathrm{keV}$ and $\theta = 60^\circ$.  First, the
finite-$b$ decay probability is tightly localized near the stellar surface:
$98.7\%$ of the tree-level probability
($P_{\gamma\gamma}^{\mathrm{tree}} = 4.16\times 10^{-18}$), $65.4\%$ of the
purely photonic 1PR probability
($P_{\gamma\gamma}^{\mathrm{phot}} = 3.13\times 10^{-14}$), and $85.7\%$ of the
all-LL photophobic probability
($P_{\gamma\gamma}^{\rho=-1} = 4.31\times 10^{-20}$ at TRGB-allowed
$g_L = 7\times 10^{-13}\,\mathrm{GeV}^{-1}$, or $2.20\times 10^{-16}$ at
unconstrained $g_L = g_0$) accumulate inside $r < 2R_\star$.  By contrast, the
$b \to \infty$ asymptote fails qualitatively in a dipole field because its
radius-independent width makes $r\Gamma$ diverge linearly with $r$, whereas in
the weak-field regime ($b(r) \ll 1$, $r \gtrsim 6\,R_\star$) both 1PI
($\mathcal M \propto b^2$) and 1PR Adler splitting
($\mathcal M_{\mathrm{1PR}} \propto (b/b^2)b^3 = b^2$) fall as
$r\Gamma \propto b^4 r \propto r^{-11}$ (verified numerically with slope
$-10.73$ over $r = 6\text{--}8\,R_\star$).  Second, once higher Landau levels
are retained consistently in \emph{both} $\Pi_{\chi\gamma}^\parallel$ and
$\Pi_\parallel^{\mathrm{vac}}$, the photophobic profile decreases smoothly and
monotonically with radius with no spurious zero-crossing.  Third, at fixed
$g_{\chi\gamma\gamma}^{\mathrm{eff}} = g_0$, purely photonic and mixed
$\rho = +1$ ALPs yield virtually identical probabilities, whereas enforcing the
TRGB bound on $g_L$ lowers the mixed $\rho = +1$ probability to
$P_{\gamma\gamma}^{\rho=+1} = 2.27\times 10^{-17}$ solely through the smaller
allowed $(2g_L)^2$.

Because $65\text{--}99\%$ of $P_{\gamma\gamma}$ arises inside $r < 2R_\star$,
two geometric and relativistic corrections beyond the fixed-angle flat-space
dipole \eqref{eq:ns-dipole-and-density-profile} must be quantified explicitly.
First, along general non-radial or off-equatorial straight rays in a magnetic
dipole,
\begin{equation}
 \mathbf B(\mathbf r)
 = B_\star\left(\frac{R_\star}{r}\right)^3
 \left[3(\hat{\mathbf r}\cdot\hat{\mathbf m})\hat{\mathbf r} - \hat{\mathbf m}\right],
 \label{eq:ns-3d-dipole}
\end{equation}
both $|\mathbf B(\mathbf r)|$ and the pitch angle $\theta(s)$ vary along the
path: at $700\,\mathrm{keV}$ ($g_{\chi\gamma\gamma}^{\mathrm{eff}} = 5\times 10^{-11}\,\mathrm{GeV}^{-1}$),
an equatorial radial ray ($\theta \equiv 90^\circ$) yields
$P_{\gamma\gamma}^{\mathrm{phot}} = 6.96\times 10^{-14}$, an equatorial oblique
ray tilted $30^\circ$ toward the pole ($\theta(s)$ sweeping $60.1^\circ \to 51.7^\circ$
through stronger higher-latitude fields) gives $6.08\times 10^{-14}$, a
mid-latitude radial ray ($\vartheta = 60^\circ$, $\theta = 40.9^\circ$) gives
$8.95\times 10^{-15}$, and a mid-latitude oblique ray ($\vartheta = 45^\circ$,
$\theta(s): 3.4^\circ \to 49.3^\circ$) gives $1.80\times 10^{-15}$---spanning
roughly $0.06\text{--}2.2\times$ around the fixed-$60^\circ$ benchmark.
Second, for a canonical neutron star ($M = 1.4\,M_\odot$, $R_\star = 12\,\mathrm{km}$),
the Schwarzschild compactness is $r_s/R_\star = 2GM/(c^2 R_\star) = 0.3445$
($\sqrt{1 - r_s/R_\star} = 0.810$).  Retaining the Schwarzschild proper radial
length $d\ell = dr/\sqrt{1 - r_s/r}$ alone increases
$P_{\gamma\gamma}^{\mathrm{phot}}$ at $700\,\mathrm{keV}$ by $1.13\times$
($1.19\times$ at tree level).  Including gravitational redshift
$\omega_{\mathrm{loc}}(r) = \omega_\infty/\sqrt{1 - r_s/r}$ yields $0.79\times$
the flat-space value at fixed surface energy $\omega_\star = 700\,\mathrm{keV}$
(observed $\omega_\infty = 567\,\mathrm{keV}$), and $2.01\times$ ($2.45\times$
tree level, $3.82\times$ photophobic) at fixed asymptotic energy
$\omega_\infty = 700\,\mathrm{keV}$ (local surface energy blueshifted to
$865\,\mathrm{keV}$).  General-relativistic light bending
($\Delta\phi \sim r_s/R_\star \sim 20^\circ$) and metric dipole amplification
add further $O(30\%)$ modifications; thus the flat-space dipole probabilities
below should be read as $O(1)$ benchmarks rather than precision ray-traced
predictions.

Even in the optically thin vacuum magnetosphere, radiative transport of the
daughter photons is reshaped by \emph{Adler magnetic photon splitting}
($\gamma_\perp \to \gamma_\parallel\gamma_\parallel$
\cite{Adler1971,BaierMilsteinShaisultanov1996,BaringHarding1997,BaringHarding2001,Hu2019}).
Integrating the all-orders splitting rate along the equatorial dipole
\eqref{eq:ns-dipole-and-density-profile} at $B_\star = 10^{15}\,\mathrm{G}$
and $\theta = 60^\circ$ gives a splitting optical depth of
\begin{equation}
 \tau_{\mathrm{split}}(\gamma_\perp\to\gamma_\parallel\gamma_\parallel)
 \simeq
 \begin{cases}
  1.0, & \omega_\gamma = 50\,\mathrm{keV},\\
  32, & \omega_\gamma = 100\,\mathrm{keV},\\
  1.7\times 10^{4}, & \omega_\gamma = 350\,\mathrm{keV}.
 \end{cases}
 \label{eq:ns-tau-split}
\end{equation}
Thus every X-mode daughter photon produced above $\sim 50\text{--}100\,\mathrm{keV}$
by the O+X decay channel splits into two softer O-mode photons before leaving
the inner magnetosphere, reprocessing the locally unpolarized O+X pair
($\Pi_{\mathrm{lin}}^{\mathrm{prod}} = 0$) into a strongly O-mode-polarized,
spectrally softened signal at infinity (which then freezes out at the QED
polarization-limiting radius).

Finally, the all-Landau-level mixing form factor
\eqref{eq:appB-gmix-schwinger} and LLL medium bubble \eqref{eq:ns-DeltaI-LLL}
unify the coherent one-photon mixing kernel $\Pi_{\chi\gamma}^\mu$ of
Eq.~\eqref{eq:ultralight-retarded-mixing-kernel}:
\begin{equation}
 \Pi_{\chi\gamma}^{\mu}(k; B,T,\mu_e)
 = g_{\chi\gamma\gamma}^{(1\to 1),\,\mathrm{eff}}(\omega_\chi,\theta; B,T,\mu_e)\,
 \widetilde F_{\mathrm{ext}}^{\mu\nu} k_\nu,
 \label{eq:ns-Pi-1to1}
\end{equation}
with the all-Landau-level effective mixing coupling
\begin{equation}
 g_{\chi\gamma\gamma}^{(1\to 1),\,\mathrm{eff}}(\omega_\chi,\theta; B,T,\mu_e)
 = g_L\left[
   \rho
   + \frac{g_{\mathrm{eff}}^{\mathrm{vac}}(\Omega; b)}{g_L}
   + \exp\!\left(-\frac{k_\perp^2}{2b m_e^2}\right)
     \Delta\mathcal I_{\mathrm{LLL}}^{\mathrm{med}}(k^0, k_z; T, \mu_e)
 \right],
 \label{eq:ns-geff-1to1}
\end{equation}
which matches Eq.~\eqref{eq:ns-Pi-mix-tot} identically and reduces to
$g_{\chi\gamma\gamma}^{(1\to 1),\,\mathrm{eff}} = g_0$ for the purely photonic
ALP.  In the optically thin vacuum magnetosphere ($\omega_p \to 0$), QED vacuum
birefringence dephases one-photon conversion strongly ($\Delta k\,R_\star \sim 10^{14}$
at $500\,\mathrm{keV}$), limiting the adiabatic off-resonance conversion
probability to
\begin{equation}
 P_{\chi\to\gamma_\parallel}^{\mathrm{off\text{-}res}}(\omega_\chi,\theta)
 = \left[
   \frac{g_{\chi\gamma\gamma}^{(1\to 1),\,\mathrm{eff}}(\omega_\chi,\theta; B_\star)\,B_\star\,\Omega}
        {\Pi_{\mathrm{coeff}}^{\mathrm{tot,vac}}(\Omega; b_\star)}
 \right]^2,
 \label{eq:ns-P-1to1-offres}
\end{equation}
where retaining the finite-$\Omega$ Tsai denominator
$\Pi_{\mathrm{coeff}}^{\mathrm{tot,vac}}$ (rather than its static
$2\delta_\parallel\omega_\chi^2$ limit, which overestimates $P_{1\to 1}$ by
$6.1\times$ at $980\,\mathrm{keV}$) is mandatory near pair threshold.
(Inside a dense plasma at $\omega_\chi > \omega_{\mathrm{cr}}$, keeping
$\Pi_{\mathrm{med}}^{\mathrm{LLL}}$ consistently in both numerator and
denominator produces only a $\sim 13\%$ shift for $\rho = -1$, whereas for
$\omega_\chi < \omega_{\mathrm{cr}}(R_\star)$ an outward-propagating ALP
instead encounters a \emph{resonant} plasma--QED crossing
$\omega_{\mathrm{cr}}(r) = \omega_\chi$.)  At such a crossing, resonant
Landau--Zener conversion \eqref{eq:ultralight-Landau-Zener} yields
$P_{\mathrm{LZ}} \simeq 1.73\times 10^{-6}$ for a proto-neutron-star mantle
scale height ($H_n = 1.8\,\mathrm{km}$) or
$P_{\mathrm{LZ}} \simeq 4.89\times 10^{-11}$ for a degenerate crustal scale
height ($H_{\mathrm{deg}} = 5.1\,\mathrm{cm}$) at $700\,\mathrm{keV}$ and
$g_{\chi\gamma\gamma}^{\mathrm{eff}} = 5\times 10^{-11}\,\mathrm{GeV}^{-1}$---orders
of magnitude larger than non-resonant two-photon decay, though photons produced
at $n_e \sim 10^{30}\,\mathrm{cm}^{-3}$ remain trapped by Compton opacity.

Figure~\ref{fig:ns-dipole-comparison}(b) compares the optically thin vacuum
magnetosphere probabilities $P_{\gamma\gamma}$ and
$P_{\chi\to\gamma_\parallel}^{\mathrm{off\text{-}res}}$ across
$20\,\mathrm{keV} \le \omega_\chi \le 980\,\mathrm{keV}$ at $\theta = 60^\circ$.
Although 1PR two-photon decay overtakes QED-dephased \emph{off-resonance}
one-photon conversion above $\omega_\chi \simeq 40\,\mathrm{keV}$
($P_{\gamma\gamma}^{\mathrm{phot}} = 1.96\times 10^{-13}$ versus
$P_{\chi\to\gamma_\parallel}^{\mathrm{off\text{-}res}} = 8.75\times 10^{-22}$
at $980\,\mathrm{keV}$), off-resonance conversion is only a weak comparator
whenever a resonant crossing occurs ($P_{\mathrm{LZ}} \sim 5\times 10^{-11}\text{--}2\times 10^{-6}$
or higher in low-density atmospheres and Galactic magnetic fields), and the flat-space magnetospheric decay probabilities remain very small
($P_{\gamma\gamma} \lesssim 2\times 10^{-13}$ for
$g_{\chi\gamma\gamma}^{\mathrm{eff}} = 5\times 10^{-11}\,\mathrm{GeV}^{-1}$,
with Schwarzschild general-relativistic compactness and redshift introducing
factors up to $\sim 2\times$ for photonic and $\sim 4\times$ for photophobic
couplings at fixed asymptotic energy).

To confront existing X-ray and gamma-ray searches directly, we fold
$P_{\gamma\gamma}$ with cooling-allowed neutron-star ALP luminosities to obtain
absolute escaping diphoton luminosities $L_{\gamma\gamma} = P_{\gamma\gamma} L_\chi$
and Earth fluxes $F_{\gamma\gamma} = L_{\gamma\gamma}/(4\pi d^2)$ at
$g_{\chi\gamma\gamma}^{\mathrm{eff}} = 5\times 10^{-11}\,\mathrm{GeV}^{-1}$.
For a nearby isolated neutron star at $50\,\mathrm{keV}$ ($L_\chi \lesssim 10^{32}\,\mathrm{erg\,s^{-1}}$,
$d = 0.3\,\mathrm{kpc}$, $P_{\gamma\gamma}^{\mathrm{phot}} = 6.09\times 10^{-18}$),
a young hot neutron star at $700\text{--}980\,\mathrm{keV}$
($L_\chi \lesssim 10^{34}\,\mathrm{erg\,s^{-1}}$, $d = 1\,\mathrm{kpc}$), and
the sub-MeV tail of a Galactic proto-neutron star at $700\,\mathrm{keV}$
($L_{\chi,<1\,\mathrm{MeV}} \sim 10^{45}\,\mathrm{erg\,s^{-1}}$,
$d = 10\,\mathrm{kpc}$), the resulting luminosities and fluxes are:
\begin{align}
 L_{\gamma\gamma}^{(\mathrm{NS})}
 &\lesssim 6.1\times 10^{14}\,\mathrm{erg\,s^{-1}},
 &
 F_{\gamma\gamma}^{(\mathrm{NS})}
 &\lesssim 5.7\times 10^{-29}\,\mathrm{erg\,cm^{-2}\,s^{-1}},
 \label{eq:ns-flux-M7}\\[4pt]
 L_{\gamma\gamma}^{(\mathrm{yNS})}
 &\lesssim (0.31\text{--}2.0)\times 10^{21}\,\mathrm{erg\,s^{-1}},
 &
 F_{\gamma\gamma}^{(\mathrm{yNS})}
 &\lesssim (0.26\text{--}1.6)\times 10^{-23}\,\mathrm{erg\,cm^{-2}\,s^{-1}},
 \label{eq:ns-flux-youngNS}\\[4pt]
 L_{\gamma\gamma}^{(\mathrm{PNS})}
 &\sim 3.1\times 10^{31}\,\mathrm{erg\,s^{-1}},
 &
 F_{\gamma\gamma}^{(\mathrm{PNS})}
 &\sim 2.6\times 10^{-15}\,\mathrm{erg\,cm^{-2}\,s^{-1}}.
 \label{eq:ns-flux-PNS}
\end{align}
In Eq.~\eqref{eq:ns-flux-PNS} the sub-MeV tail of a $T_s \sim 30\,\mathrm{MeV}$
proto-neutron star carries a fraction $\sim (1\,\mathrm{MeV}/T_s)^4 \sim 10^{-6}$
of a cooling-bounded total ALP luminosity $L_\chi \lesssim 10^{51}\,\mathrm{erg\,s^{-1}}$.
Comparing Eqs.~\eqref{eq:ns-flux-M7}--\eqref{eq:ns-flux-PNS} with the
corresponding observational limits shows that each benchmark lies many orders
of magnitude below detection: the isolated-neutron-star flux
$F_{\gamma\gamma}^{(\mathrm{NS})} \lesssim 5.7\times 10^{-29}\,\mathrm{erg\,cm^{-2}\,s^{-1}}$
at $50\,\mathrm{keV}$ lies $\sim 15$ orders of magnitude below the observed
$2\text{--}8\,\mathrm{keV}$ hard-X-ray excess ($\sim 10^{-14}\,\mathrm{erg\,cm^{-2}\,s^{-1}}$;
note also that $2\text{--}8\,\mathrm{keV}$ is a lower energy band than our
$50\,\mathrm{keV}\text{--}1\,\mathrm{MeV}$ window) and XMM-Newton, Chandra, and NuSTAR
bounds on nearby isolated neutron stars \cite{Dessert2020M7,Buschmann2021M7}
and white dwarfs \cite{Dessert2022MWD}; the young-neutron-star flux
$F_{\gamma\gamma}^{(\mathrm{yNS})} \lesssim (0.26\text{--}1.6)\times 10^{-23}\,\mathrm{erg\,cm^{-2}\,s^{-1}}$
lies $\sim 9$ orders below $10^{-14}\,\mathrm{erg\,cm^{-2}\,s^{-1}}$ and
$\sim 11$ orders below persistent INTEGRAL/COMPTEL sub-MeV sensitivities
($\sim 10^{-12}\,\mathrm{erg\,cm^{-2}\,s^{-1}}$); and the transient
proto-neutron-star sub-MeV burst
($F_{\gamma\gamma}^{(\mathrm{PNS})} \sim 2.6\times 10^{-15}\,\mathrm{erg\,cm^{-2}\,s^{-1}}$,
producing a $\Delta t \sim 10\,\mathrm{s}$ fluence
$\sim 2.6\times 10^{-14}\,\mathrm{erg\,cm^{-2}}$) lies $\sim 8$ orders of
magnitude below SMM/Fermi-LAT supernova gamma-ray fluence limits
($\sim 10^{-6}\,\mathrm{erg\,cm^{-2}}$) \cite{Brockway1996,HoofSchulz2023}
(rather than being compared directly with persistent-source sensitivities,
though even its transient flux is $\sim 2.6$ orders below $10^{-12}\,\mathrm{erg\,cm^{-2}\,s^{-1}}$).
Consequently, resonant one-photon conversion (in neutron-star atmospheres or
Galactic magnetic fields) and stellar cooling
\cite{Anastassopoulos2017,Dolan2022HB,CapozziRaffelt2020,Buschmann2022,Bondarenko2023} remain the
dominant observational probes of sub-MeV ultralight ALPs, whereas direct
two-photon decay becomes phenomenologically competitive only for heavier
($m_\chi \gtrsim \mathrm{MeV}$) or more strongly coupled ALPs
(Sec.~\ref{sec:astrophysical-impact}) and in multi-MeV super-threshold
emission above $2m_e$.

\section{Quantitative astrophysical impact and benchmark observables}
\label{sec:astrophysical-impact}

\begin{figure}[tbp]
 \centering
 \includegraphics[width=0.80\textwidth]{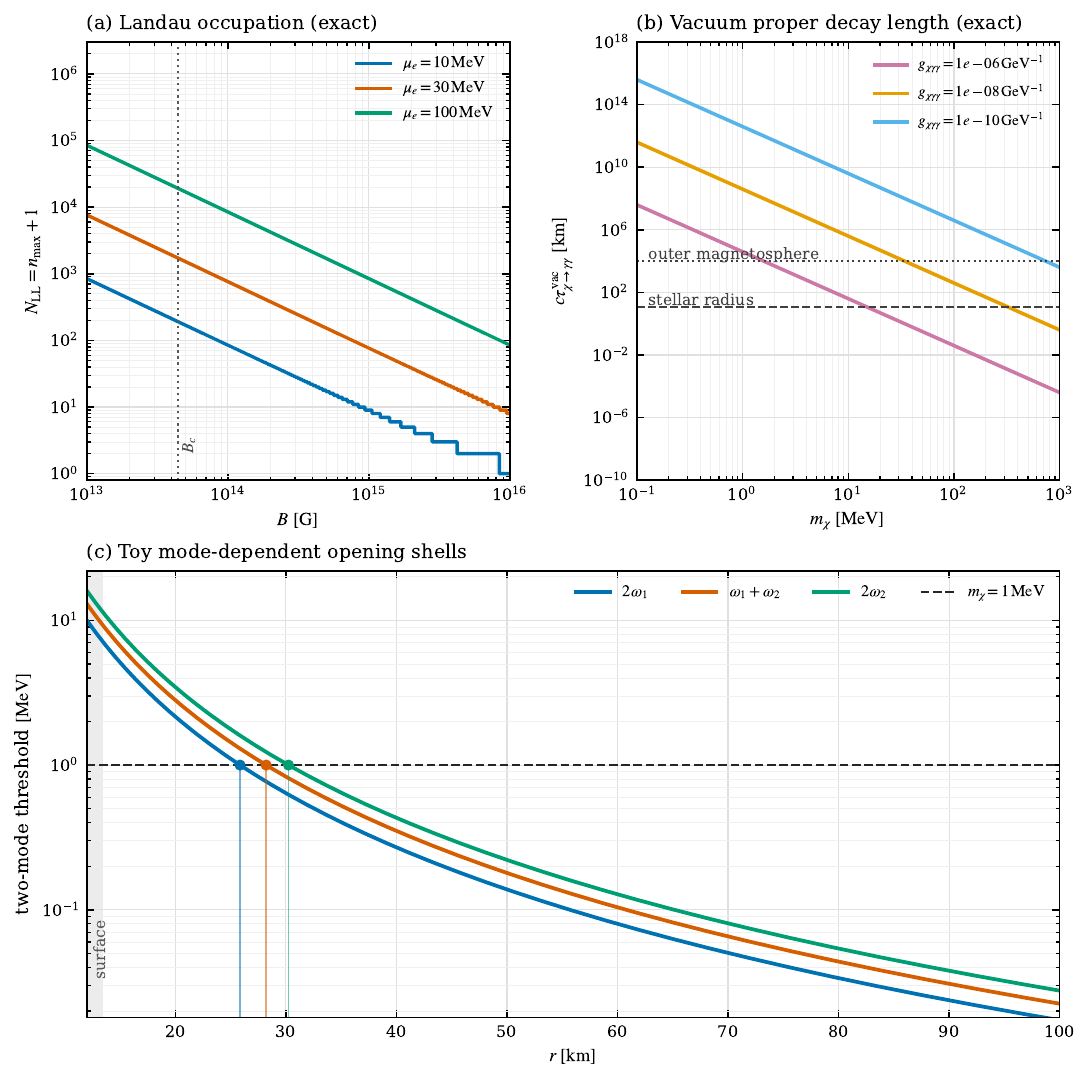}
 \caption{Quantitative diagnostics for compact-object applications.  Panel
 (a) shows the exact number $N_{\rm LL}=n_{\max}+1$ of occupied electron
 Landau orbitals at zero temperature.  Panel (b) shows the exact vacuum
 proper decay length generated by the local diphoton coupling alone; a boost
 and the in-medium form factor modify the propagation length.  Panel (c)
 illustrates polarization-dependent opening shells for
 $\omega_1(0;r)=5\,\mathrm{MeV}(R_\star/r)^3$,
 $\omega_2(0;r)=8\,\mathrm{MeV}(R_\star/r)^3$,
 $R_\star=12\,\mathrm{km}$, and $m_\chi=1\,\mathrm{MeV}$.  These gap profiles
 are illustrative and are not asserted to be a neutron-star atmosphere
 solution.}
 \label{fig:astrophysical-impact-benchmarks}
\end{figure}

While Sec.~\ref{sec:ns-ultralight-decay} evaluates the boosted ultralight
limit ($m_\chi \ll m_e$) in supercritical neutron-star fields directly, the
same formalism also governs massive MeV-scale ALPs produced thermally in hot
proto-neutron stars.  This section organizes the broader massive-ALP parameter
space using vacuum widths and illustrative radial profiles as scale
diagnostics, clearly separated from the in-medium evaluations of
Secs.~\ref{sec:collinear-benchmark} and \ref{sec:ns-ultralight-decay}.  Figure
\ref{fig:astrophysical-impact-benchmarks} provides three such comparisons.
The first two panels follow exactly from the Landau spectrum and the vacuum
diphoton width.  The third deliberately uses simple radial profiles to
illustrate the geometry of mode-dependent opening surfaces; it is a
benchmark transfer problem, not a substitute for a magneto-thermal stellar
model.  This separation is important because it identifies which conclusions
are kinematic and which require the numerical plasma calculation developed
in Sec.~\ref{sec:neutron-star-realization}.

Panel (a) delineates the strongly quantizing region without assuming an
atmospheric model.  At $B=10^{15}\,\mathrm G$ the chemical potentials
$\mu_e=10$, $30$, and $100\,\mathrm{MeV}$ correspond respectively to about
$9$, $77$, and $846$ occupied orbitals, with the precise integer changing at
each Fermi-surface crossing.  A crustal or atmospheric layer with only a few
levels cannot be represented reliably by replacing the Landau sum with a
transverse-momentum integral.  It is precisely in this regime that the cusps,
cyclotron denominators, spin selection rules, and polarization dependence of
the exact triangle can survive radial averaging.  In the high-density core,
by contrast, hundreds or thousands of occupied levels drive the result toward
the continuum limit, although a sufficiently large field may still affect
the photon normal modes.

Panel (b) supplies a model-independent baseline for deciding where a produced
ALP can decay.  From Eq.~\eqref{eq:ChiGammaGammaOrdinary},
\begin{equation}
 c\tau_{\chi\to\gamma\gamma}^{\rm vac}
 =\frac{64\pi\hbar c}
 {|g_{\chi\gamma\gamma}^{\rm eff}|^2m_\chi^3},
 \qquad
 \ell_{\chi}^{\rm lab}=\gamma_\chi v_\chi\tau_\chi,
 \label{eq:vacuum-decay-length-impact}
\end{equation}
so the proper length scales as $g_{\chi\gamma\gamma}^{-2}m_\chi^{-3}$.
For example, the local-coupling baseline gives approximately $40\,\mathrm{km}$
for $m_\chi=10\,\mathrm{MeV}$ and
$g_{\chi\gamma\gamma}=10^{-6}\,\mathrm{GeV}^{-1}$, but
$4\times10^5\,\mathrm{km}$ for the same mass and a coupling of
$10^{-8}\,\mathrm{GeV}^{-1}$.  An ALP with a length shorter than the stellar
radius deposits its decay products in an opaque region; a length between the
stellar radius and the outer magnetosphere can generate a decay photosphere;
and a much longer length shifts the signal to interplanetary or Galactic
scales.  The full calculation replaces the vacuum width in this classification
by the local, mode-resolved rate and can therefore move a point between these
regimes through interference, thresholds, and Pauli blocking.

The relevant local comparison is more accurately expressed as
\begin{equation}
 \ell_{\chi}^{\rm dec}(r,E_\chi)
 =\frac{\gamma_\chi(r,E_\chi)v_\chi(r,E_\chi)}
 {\displaystyle\sum_{\lambda_1,\lambda_2}
  \Gamma_{\lambda_1\lambda_2}^{\rm loc}(r,E_\chi)},
 \qquad
 H_X(r)=\left|\frac{d\ln X(r)}{dr}\right|^{-1},
 \label{eq:local-decay-and-scale-height}
\end{equation}
where $X$ denotes the field, density, temperature, or opacity controlling the
rate.  If $\ell_\chi^{\rm dec}\ll H_X$, the ALP decays locally after a channel
opens.  When $\ell_\chi^{\rm dec}\gtrsim H_X$, its survival probability samples
several plasma regimes and the path integral in
Eq.~\eqref{eq:decay-photosphere-probability} is indispensable.

Panel (c) makes this nonlocal geometry explicit.  For the displayed
power-law gaps, the $11$, $12$, and $22$ thresholds cross
$m_\chi=1\,\mathrm{MeV}$ near $26$, $28$, and $30\,\mathrm{km}$,
respectively.  Thus a single ALP population can feed three nested emission
shells rather than one conversion surface.  A realistic calculation will
replace the monotonic benchmark by eigenfrequencies obtained from the
magnetized polarization tensor.  Avoided crossings, Landau thresholds, and
damping may then split, broaden, or even reconnect the opening surfaces.  The
ordered shell structure nevertheless remains the cleanest geometrical
signature of a polarization-resolved one-to-two process.

The first consistency test is whether the density correction can be large in
a layer in which two propagating photon modes are kinematically available.  A
transparent estimate follows from an ultrarelativistic, degenerate electron
gas at zero magnetic field,
\begin{equation}
 \omega_p^2\simeq \frac{4\alpha}{3\pi}\mu_e^2,
 \qquad m_\chi\gtrsim2\omega_p,
 \qquad \mu_e\gtrsim\max\!\left(m_e,\frac{m_\chi}{2}\right),
 \label{eq:plasma-density-overlap-estimate}
\end{equation}
where the second condition opens the two-mode channel and the third marks the
region in which the Fermi surface can affect the triangle.  These conditions
do not exclude one another.  For $m_\chi=1\,\mathrm{MeV}$ they leave the
approximate window $0.5\,\mathrm{MeV}\lesssim\mu_e\lesssim9\,\mathrm{MeV}$.
It is naturally associated with outer crustal or atmospheric layers rather
than a highly degenerate core.  The vacuum-photon approximation is controlled
only when $\omega_p/m_\chi\ll1$ and the eigenvectors and residues obtained from
Eq.~\eqref{eq:vacuum-medium-photon-self-energy} are correspondingly close to
their vacuum limits.  Near the lower boundary of the open region the full
mode dispersion must be retained.

\begin{figure}[tbp]
 \centering
 \includegraphics[width=0.82\textwidth]{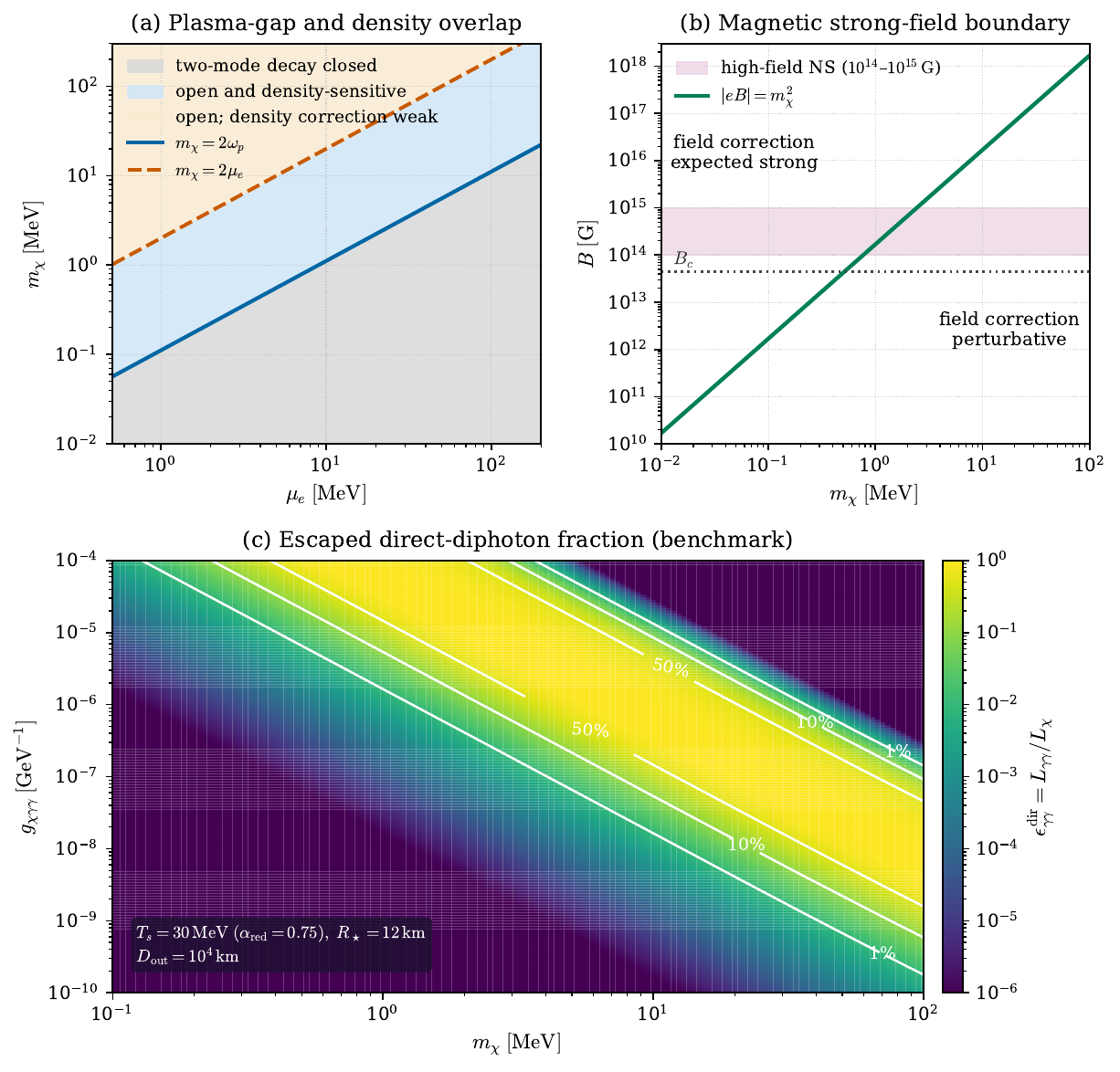}
 \caption{Scales and source-to-signal transfer for direct ALP decay.  Panel
 (a) compares the two-mode threshold $m_\chi=2\omega_p$ with the approximate
 boundary $m_\chi=2\mu_e$ for a density-sensitive triangle in a zero-field
 degenerate electron gas.  Panel (b) compares the magnetic invariant with
 the ALP mass through $|eB|=m_\chi^2$; the shaded strip marks the high-field
 neutron-star range ($10^{14}\text{--}10^{15}\,\mathrm{G}$).  Panel (c) gives the escaped direct-diphoton fraction for
 the normalized source in Eq.~\eqref{eq:normalized-thermal-source-template}
 and the transparent constant-shell probability in
 Eq.~\eqref{eq:constant-shell-decay-probability}.  It is deliberately
 source-normalized and uses the vacuum local width, so it diagnoses where the
 mode-resolved in-medium replacement is important rather than supplying a
 stellar exclusion curve.}
 \label{fig:direct-emission-pipeline}
\end{figure}

The magnetic hierarchy is independent of this density estimate.  Equating
the field and ALP invariant scales gives
\begin{equation}
 B_{\rm strong}(m_\chi)
 =B_c\frac{m_\chi^2}{m_e^2},
 \qquad B_c=\frac{m_e^2}{|e|}=4.414\times10^{13}\,\mathrm G .
 \label{eq:magnetic-strong-field-scale}
\end{equation}
Thus a $1\,\mathrm{MeV}$ ALP probes a nonperturbative magnetic scale near
$1.7\times10^{14}\,\mathrm G$, even where the density contribution has
already become modest.  The overlap and strong-field boundaries are shown in
Fig.~\ref{fig:direct-emission-pipeline}.  They demonstrate why the plasma
gap, the Fermi-surface correction, and the Landau-level correction should not
be represented by one universal ``medium suppression'' factor.

To turn these local tests into an observable, let
$dL_\chi^\infty/dE_\chi$ be the ALP luminosity spectrum after gravitational
redshift and absorption have been applied to the production kernel.  The
escaped direct-diphoton luminosity is
\begin{equation}
 L_{\gamma\gamma}^\infty=
 \sum_{\lambda_1,\lambda_2}\int_{m_\chi}^{\infty}dE_\chi\,
 \frac{dL_\chi^\infty}{dE_\chi}\,
 {\cal P}^{\rm esc}_{\lambda_1\lambda_2}(E_\chi),
 \label{eq:escaped-diphoton-luminosity}
\end{equation}
which is the luminosity form of
Eq.~\eqref{eq:source-to-diphoton-transfer}.  For a transparent constant shell
and the vacuum width, the radial probability reduces to
\begin{equation}
 P_{\rm dec}(E_\chi;D_{\rm in},D_{\rm out})
 =e^{-D_{\rm in}/\ell_\chi(E_\chi)}
  -e^{-D_{\rm out}/\ell_\chi(E_\chi)},
 \qquad
 \ell_\chi=\gamma_\chi v_\chi c\tau_\chi .
 \label{eq:constant-shell-decay-probability}
\end{equation}
This elementary limit is useful because it exposes the transfer efficiency
without assigning an uncertain absolute source normalization.

For the quantitative benchmark in Fig.~\ref{fig:direct-emission-pipeline} we
choose nucleon bremsstrahlung as the source class but retain only a normalized
thermal template for its spectral scale,
\begin{equation}
 \frac{1}{L_\chi}\frac{dL_\chi}{dE_\chi}
 =\frac{E_\chi^3v_\chi
  e^{-(E_\chi-m_\chi)/T_s}}
 {\displaystyle\int_{m_\chi}^{\infty}dE\,
  E^3v(E)e^{-(E-m_\chi)/T_s}} .
 \label{eq:normalized-thermal-source-template}
\end{equation}
We take a local core temperature $T_s=30\,\mathrm{MeV}$ with a uniform
gravitational redshift factor $\alpha_{\mathrm{red}}=0.75$ (yielding an
asymptotic thermal scale $T_\infty = 22.5\,\mathrm{MeV}$ for the redshifted
ALP energy $E_\chi$ and Lorentz factor $\gamma_\chi v_\chi$),
$D_{\rm in}=12\,\mathrm{km}$, and
$D_{\rm out}=10^4\,\mathrm{km}$.  The source normalization, nuclear matrix
element, and ALP--nucleon coupling factor into $L_\chi$ and therefore do not
enter the displayed fraction
$\epsilon_{\gamma\gamma}^{\rm dir}=L_{\gamma\gamma}/L_\chi$.  With transparent
photons outside the surface this is an upper-envelope transfer benchmark, not
a neutron-star luminosity prediction.

The transfer is largest in a band rather than monotonically at the largest
coupling.  If the coupling is too small, most ALPs survive beyond the outer
magnetosphere; if it is too large, they decay before reaching a transparent
layer.  For example, the self-consistently redshifted benchmark gives
$\epsilon_{\gamma\gamma}^{\rm dir}\simeq 0.96$ at
$(m_\chi,g_{\chi\gamma\gamma})=(10\,\mathrm{MeV},10^{-6}\,\mathrm{GeV}^{-1})$
and $\simeq 3.7\times10^{-3}$ at the same mass with
$g_{\chi\gamma\gamma}=10^{-8}\,\mathrm{GeV}^{-1}$.  At
$(100\,\mathrm{MeV},10^{-7}\,\mathrm{GeV}^{-1})$ only about $0.07$ escapes
through the benchmark shell, while about $0.93$ of the source power decays
before the surface.  The last number belongs to an opaque-energy-deposition
regime, not to a prompt freely escaping diphoton signal.

In that opaque limit the complementary probability is
\begin{equation}
 P_{\rm dep}(E_\chi)=1-e^{-D_{\rm in}/\ell_\chi(E_\chi)},
 \qquad
 L_{\rm dep}=\int dE_\chi\,
 \frac{dL_\chi}{dE_\chi}P_{\rm dep}(E_\chi).
 \label{eq:pre-surface-deposition}
\end{equation}
If the daughter photons have large optical depth, this deposited energy is
reprocessed rather than observed as a line or a two-photon burst.  In a hot core-collapse proto-neutron star it can contribute to an ALP-sourced
pair fireball, for which the emerging spectrum and time profile are set by
thermalization and expansion \cite{Diamond2023Fireball}.  The full calculation
therefore replaces Eq.~\eqref{eq:constant-shell-decay-probability} by the
mode-resolved path integral and the polarized optical depths of
Eq.~\eqref{eq:NS-polarized-optical-depth}.

Direct decay and one-photon conversion can be compared without conflating
their amplitudes by defining two transfer efficiencies on the same stellar
profile,
\begin{equation}
 \epsilon_{\rm dir}=\frac{L_{\gamma\gamma}^{\rm esc}}{L_\chi},
 \qquad
 \epsilon_{\rm conv}=\frac{1}{L_\chi}
 \sum_\lambda\int dE_\chi\,
 \frac{dL_\chi}{dE_\chi}P_{\chi\to\gamma_\lambda}^{\rm esc}(E_\chi).
 \label{eq:decay-conversion-efficiencies}
\end{equation}
The direct channel dominates when $\epsilon_{\rm dir}>\epsilon_{\rm conv}$.
There is no profile-independent boundary in the
$(m_\chi,g_{\chi\gamma\gamma})$ plane because conversion depends on magnetic
geometry, density gradients, level crossings, and damping, whereas decay
depends on a one-to-two threshold and the path-integrated width.  A meaningful
map must evaluate both efficiencies with the same source spectrum, metric,
and atmosphere.

These comparisons distinguish the observational signatures across neutron-star
evolutionary stages.  A newly born proto-neutron star maximizes the thermal
production rate and offers a prompt MeV gamma-ray counterpart, although its
large envelope optical depth makes the polarized transfer calculation
essential.  A mature strongly magnetized neutron star has a weaker thermal core
source but provides the cleanest environment for phase-resolved polarization,
angular anisotropy, and finite-density outer-crust or atmospheric shell
structure.  Because the sub-MeV and MeV benchmarks considered here lie above
the soft X-ray band, they directly motivate next-generation hard-X-ray and MeV
polarimetry of strongly magnetized neutron stars; cooler or lighter source
populations can shift the photons toward softer X-rays, where the longer
diphoton decay length must be retained consistently.

The immediate quantitative outputs should therefore be the mode-resolved
opening radii, the escaped energy and angular spectrum, the polarization
asymmetry, and the timing relative to a core-collapse neutrino burst.  The same
calculation also predicts where no prompt photons should occur: inside an ALP
trapping surface, below both photon thresholds, or where the coherent local and
loop amplitudes cancel.  Existing supernova and proto-neutron-star studies
commonly propagate ALPs with a vacuum decay probability once they leave the
dense source.  Replacing that last step by the source-to-decay transfer kernel
in Eq.~\eqref{eq:source-to-diphoton-transfer}, with the magnetized mode
projectors and finite-density in-medium vertex retained, is the distinctive
neutron-star application of the present computation.

\section{Discussion and conclusions}

We have developed a real-time field-theory treatment of radiative axion and
ALP decay $\chi\to\gamma\gamma$ in magnetized media at finite temperature and
chemical potential, and carried out two quantitative magnetized evaluations
relevant to strongly magnetized neutron stars: the rest-frame collinear
Landau-level benchmark for a massive ALP in a degenerate electron plasma
(Sec.~\ref{sec:collinear-benchmark}) and the tree-level, one-loop (1PI), and
virtual-photon-mixing (1PR) evaluation for a boosted ultralight ALP in
supercritical neutron-star fields (Sec.~\ref{sec:ns-ultralight-decay}).  The
zero-field thermal limits (Secs.~\ref{sec: finite density contributions}--\ref{sec:finite-temperature-density-correction})
serve as normalization benchmarks, while the non-equilibrium $E\parallel B$
extension is collected in Appendix~\ref{sec:appendix-EB} and the broader
massive-ALP neutron-star transport diagnostics are outlined in
Secs.~\ref{sec:neutron-star-realization}--\ref{sec:ultralight-anomalous-abelian}
and \ref{sec:astrophysical-impact}.

In the collinear benchmark of Sec.~\ref{sec:collinear-benchmark}, the
occupied-orbital support reduces the density triangle to a finite sum, while
the vacuum triangle is separately converged and the same electron spectrum
determines the circular photon dispersion relations, pole residues, and
phase-space Jacobian.  At the reference point
($\mu_e = 5m_e$, $M = 0.4m_e$, $b_B = 5m_e^2$, i.e.,
$B \simeq 2.2\times 10^{14}\,\mathrm{G}$), the $98\%$ cancellation between
$F_B^{\rm vac} = 1.02238$ and $\Delta F_0 = -1.00510$ has a transparent
analytic origin: in the soft limit $M\to 0$, spin-paired higher Landau levels
($n\ge 1$) cancel identically while the unpaired lowest Landau level blocks
the fraction $v_{F,0} = k_{F,0}/\mu_e$ of the unit anomaly, leaving
$1 - v_{F,0} = 0.02020$.  Replacing the leading-derivative vacuum photon
kinetic factor $K(B)$ by the all-orders-in-$p_\parallel^2$ Tsai vacuum
polarization shifts $R_\parallel(\rho=0) = 3.38\times 10^{-4}$ by only
$+2.1\times 10^{-7}$ relative, confirming that the one-loop derivative
truncation error is negligible even across the $98\%$ cancellation.

For a boosted ultralight ALP ($m_\chi \ll m_e$) in a supercritical
neutron-star field ($B \sim 10^{14}\text{--}10^{15}\,\mathrm{G}$), our
analysis in Sec.~\ref{sec:ns-ultralight-decay} resolves how finite-frequency
Tsai QED vacuum polarization, finite electron density, and 1PR mixing jointly
shape the decay widths, spectra, and polarizations.  Because subluminal QED
photons ($n_\parallel > n_\perp > 1$) open $\chi\to\gamma\gamma$ even as
$m_\chi\to 0$, the physical decay width $\Gamma_B$ approaches a finite
mass-independent limit (whereas ratios to $\Gamma_{\mathrm{vac}}^{\mathrm{lab}}\propto m_\chi^4$
diverge trivially as $m_\chi\to 0$).  At one loop, four interlocking effects
control the rate:
(i) finite electron density induces angle- and channel-dependent
Pauli-blocking unscreening in X+X, partially offset at finite $\Omega$ by
vacuum dispersion;
(ii) converged finite-$b$ vacuum and single-insertion medium Ritus sums capture
the transition below LLL saturation ($84.3\%$ at $b_\star = 22.66$,
$\Omega = 0.8 m_e$) and eliminate spurious high-density Pauli-blocking sign
reversals in O+X;
(iii) broken charge conjugation in a charge-asymmetric plasma opens a pure-LLL
1PI O+O channel that persists into warm nondegenerate layers ($T \lesssim 100\,\mathrm{keV}$)
and carries a physical $\pi/2$ phase relative to tree level mandated by
subthreshold unitarity plus $PT$ invariance for $\mathbf B$-odd Hermitian
operators, adding strictly in quadrature to tree level; and
(iv) because $m_\chi^2 \ll |\Pi_\parallel(k)|$, the 1PR channel
$\chi\to\gamma_\parallel^*\to\gamma_1\gamma_2$ unifies with the 1PI triangle
via Eq.~\eqref{eq:ns-1PR-master} using all-LL Schwinger mixing and Tsai vacuum
polarization.  Dynamically, the leading
$O(\alpha^0)$ 1PR Adler-splitting (O+X) and dense O+O widths scale universally
as $(g_{\chi\gamma\gamma}^{\mathrm{eff}})^2$ for any model with nonzero
low-energy photon coupling, exceeding tree level by $\sim 10^3$ in vacuum O+X,
whereas a shift-symmetric photophobic coupling ($\rho = -1$,
$g_{\chi\gamma\gamma}^{\mathrm{eff}} = 0$) is dynamically screened (leaving a
positive $+4.23\%$ soft / $+3.66\%$ finite-$\Omega$ all-LL residual in dense
O+O).

Separating transport regimes and computing absolute photon fluxes clarifies
the astrophysical reach.  The finite-density $C$-breaking O+O growth
and local three-stage production-polarization cascade occur at
$n_e \sim 10^{28}\text{--}10^{31}\,\mathrm{cm}^{-3}$ ($\tau_T \sim 10^6\text{--}10^{11}$)
and therefore act as local Compton-opaque energy deposition rather than
escaping polarized gamma rays (subject also to magnetic surface condensation
in cold outer skins \cite{Lai2001}).  In the optically thin vacuum dipole
magnetosphere, where $65\text{--}99\%$ of the integral arises inside $r < 2R_\star$
(making non-radial pitch-angle evolution and Schwarzschild general-relativistic
redshift and compactness $O(1\text{--}4)$ factors, while Adler photon
splitting reprocesses X-mode daughters above $\sim 50\text{--}100\,\mathrm{keV}$),
flat-space decay probabilities remain small
($P_{\gamma\gamma} \lesssim 2\times 10^{-13}$ at
$g_{\chi\gamma\gamma}^{\mathrm{eff}} = 5\times 10^{-11}\,\mathrm{GeV}^{-1}$,
with GR redshift enhancing fixed-asymptotic-energy rates by up to $\sim 2\times$
for photonic and $\sim 4\times$ for photophobic couplings).
Folding in cooling-allowed ALP luminosities gives escaping sub-MeV photon
fluxes $F_{\gamma\gamma} \lesssim 6\times 10^{-29}\,\mathrm{erg\,cm^{-2}\,s^{-1}}$
at $50\,\mathrm{keV}$ for nearby isolated neutron stars ($\sim 15$ orders below
the $2\text{--}8\,\mathrm{keV}$ excess scale, which lies in a lower band
\cite{Dessert2020M7,Buschmann2021M7,Dessert2022MWD}),
$\lesssim 2\times 10^{-23}\,\mathrm{erg\,cm^{-2}\,s^{-1}}$ at $980\,\mathrm{keV}$
for young neutron stars ($\sim 9$ orders below $10^{-14}$ and $\sim 11$ orders
below persistent INTEGRAL/COMPTEL sensitivities), and
$\sim 3\times 10^{-15}\,\mathrm{erg\,cm^{-2}\,s^{-1}}$ for the transient
sub-MeV tail of a Galactic proto-neutron star ($\sim 8$ orders below SN
gamma-ray fluence limits \cite{Brockway1996,HoofSchulz2023}).
Resonant one-photon conversion and stellar cooling therefore remain the
dominant observational probes of sub-MeV ultralight ALPs, while direct
in-medium two-photon decay is relevant primarily for heavier
($m_\chi \gtrsim \mathrm{MeV}$) or more strongly coupled ALPs
(Sec.~\ref{sec:astrophysical-impact}) and as a controlled theoretical benchmark
for magnetized finite-density radiative vertices.  Extending the finite-$b$
oblique Ritus calculation above the $2m_e$ pair threshold with absorptive cuts,
radiative damping widths, and general-relativistic polarized ray tracing is a
natural direction for future work.

\section*{Acknowledgements}
The work of C.C.\ is partially supported by INFN through the Iniziativa
Specifica \emph{QG-SKY}.

\appendix
\titleformat{\section}{\normalfont\large\bfseries}{Appendix~\thesection}{0.6em}{}
\section{Vacuum and medium scalar-triangle results (\texorpdfstring{$B = E = 0$}{B = E = 0})}
\label{sec:integral-computations}

For the rest-frame kinematics
\begin{equation}
 p=(\omega,0,0,\omega),\qquad
 q=(\omega,0,0,-\omega),\qquad
 \omega=\frac{m_\chi}{2},
 \label{eq:app-kinematics}
\end{equation}
denoting the internal fermion three-momentum magnitude by
$\ell_r = |\boldsymbol\ell|$ (distinct from the neutron-star radial coordinate
$r$ of Sec.~\ref{sec:neutron-star-realization}), define
\begin{equation}
 E_\ell=\sqrt{\ell_r^2+m^2},\qquad
 L(\ell_r)=\log\!\left(\frac{E_\ell+\ell_r}{E_\ell-\ell_r}\right),
 \qquad H(\ell_r)=2L(\ell_r).
 \label{eq:app-definitions}
\end{equation}

\subsection{Vacuum term and insertion bookkeeping}

With $\bar S_{\rm vac}$ and $\bar S_{\rm med}^{(0)}$ defined in
Eqs.~\eqref{eq:section5-scalar-split} and
\eqref{eq:section5-density-insertion}, the zero-field scalar triangle is
compactly organized as
\begin{equation}
 \mathcal I(q,p)=\sum_{\alpha_1,\alpha_2,\alpha_3\in\{\mathrm{vac},\mathrm{med}\}}
 \int\frac{\dif^4 \ell}{(2\pi)^4}\,
 \bar S_{\alpha_1}(\ell)\bar S_{\alpha_2}(\ell+q)\bar S_{\alpha_3}(\ell-p).
 \label{eq:app-insertion-decomposition}
\end{equation}
The term with no density insertion is the standard equal-mass vacuum scalar
triangle,
\begin{align}
 \mathcal I_{\rm vac}(q,p)
 &=\int\frac{\dif^4 \ell}{(2\pi)^4}\,
 \bar S_{\rm vac}(\ell)\bar S_{\rm vac}(\ell+q)\bar S_{\rm vac}(\ell-p)\nonumber\\
 &=\frac{i}{16\pi^2}
 C_0(0,0,m_\chi^2;m^2,m^2,m^2)
 =-\frac{i}{8\pi^2m_\chi^2}
 f\!\left(\frac{4m^2}{m_\chi^2}\right),
 \label{eq:app-vacuum-scalar-triangle}
\end{align}
where $f$ is the analytically continued function in
Eq.~\eqref{eq:section2-triangle-function}.  The remaining seven terms in
Eq.~\eqref{eq:app-insertion-decomposition} contain one, two, or three
on-shell density insertions.  As shown kinematically in
Sec.~\ref{sec: finite density contributions}, only the three single-insertion
terms survive for $0<m_\chi<2m$ on vacuum photon shells.

\subsection{Zero temperature}

The angular normalization can be checked before combining the insertions.
With $y=\cos\theta$, the denominator products on the three positive-energy
shells are, respectively,
\begin{equation}
 -4\omega^2(E_\ell^2-\ell_r^2 y^2),\qquad
 -8\omega^2(E_\ell+\ell_r y)(\omega-E_\ell),\qquad
 8\omega^2(E_\ell-\ell_r y)(\omega+E_\ell).
 \label{eq:app-cut-denominator-check}
\end{equation}
The shell measure is $d^3\boldsymbol\ell/[(2\pi)^3 2E_\ell]$, and
\begin{equation}
 \int_{-1}^{1}\frac{dy}{E_\ell^2-\ell_r^2 y^2}=\frac{L(\ell_r)}{\ell_r E_\ell},
 \qquad
 \int_{-1}^{1}\frac{dy}{E_\ell\pm \ell_r y}=\frac{L(\ell_r)}{\ell_r}.
 \label{eq:app-angular-normalization-check}
\end{equation}
These factors fix the relative normalization of the shifted and unshifted
cuts and enforce the soft-frequency cancellation in
Eq.~\eqref{eq:zero-field-combined-form-factor}.

For $\mu>m$, define $k_F=\sqrt{\mu^2-m^2}$.  Labeling the three nonvanishing
single-insertion integrals by their propagator energy shifts $0$, $-\omega$,
and $+\omega$, we obtain
\begin{subequations}
\label{eq:app-zero-T-results}
\begin{align}
 J_0^{(0)}(\omega,\mu)={}&-\frac{i}{64\pi^2\omega^2}
 \int_0^{k_F}d\ell_r\,\frac{\ell_r}{E_\ell^2}H(\ell_r),
 \label{eq:app-I1}\\
 J_-^{(0)}(\omega,\mu)={}&-\frac{i}{64\pi^2\omega^2}
 \int_0^{k_F}d\ell_r\,\frac{\ell_r}{E_\ell(\omega-E_\ell)}L(\ell_r),
 \label{eq:app-I2}\\
 J_+^{(0)}(\omega,\mu)={}&+\frac{i}{64\pi^2\omega^2}
 \int_0^{k_F}d\ell_r\,\frac{\ell_r}{E_\ell(\omega+E_\ell)}L(\ell_r).
 \label{eq:app-I3}
\end{align}
\end{subequations}
They vanish when $\mu\leq m$, and obey exchange symmetry
\begin{equation}
 J_\sigma^{(0)}(p,q)=J_\sigma^{(0)}(q,p),\qquad \sigma\in\{0,-,+ \}.
 \label{eq:app-exchange-symmetry}
\end{equation}
The remaining medium terms vanish identically for $0<m_\chi<2m$,
\begin{equation}
 \mathcal I_{\text{two insertions}}=0,\qquad
 \mathcal I_{\text{three insertions}}=0,
 \label{eq:app-multiple-insertions-zero}
\end{equation}
and $\mathcal I_{\rm med}=J_0^{(0)}+J_-^{(0)}+J_+^{(0)}$.  The crossed graph
gives the identical result.

\subsection{Finite temperature and chemical potential}

Let
\begin{equation}
 n_+(E)=\frac{1}{e^{\beta(E-\mu)}+1},\qquad
 n_-(E)=\frac{1}{e^{\beta(E+\mu)}+1}.
 \label{eq:app-FD-functions}
\end{equation}
The corresponding finite-temperature single-insertion integrals are
\begin{subequations}
\label{eq:app-finite-T-results}
\begin{align}
 J_0(\omega;T,\mu)={}&-\frac{i}{64\pi^2\omega^2}
 \int_0^\infty d\ell_r\,\frac{\ell_r}{E_\ell^2}H(\ell_r)
 \left[n_+(E_\ell)+n_-(E_\ell)\right],
 \label{eq:app-I8}\\
 J_-(\omega;T,\mu)={}&-\frac{i}{64\pi^2\omega^2}
 \int_0^\infty d\ell_r\,\frac{\ell_r}{E_\ell}L(\ell_r)
 \left[\frac{n_+(E_\ell)}{\omega-E_\ell}
       -\frac{n_-(E_\ell)}{\omega+E_\ell}\right],
 \label{eq:app-I9}\\
 J_+(\omega;T,\mu)={}&+\frac{i}{64\pi^2\omega^2}
 \int_0^\infty d\ell_r\,\frac{\ell_r}{E_\ell}L(\ell_r)
 \left[\frac{n_+(E_\ell)}{\omega+E_\ell}
       -\frac{n_-(E_\ell)}{\omega-E_\ell}\right].
 \label{eq:app-I10}
\end{align}
\end{subequations}
Here $J_\sigma(p,q)=J_\sigma(q,p)$ for $\sigma\in\{0,-,+\}$, while all two-
and three-insertion terms vanish in the subthreshold domain $m_\chi<2m$
assumed above.  The zero-temperature limit is
\begin{equation}
 T\to0,\quad \mu>0:\qquad
 n_+(E)\to\theta(\mu-E),\qquad n_-(E)\to0,
 \label{eq:app-zero-T-limit}
\end{equation}
so that $(J_0,J_-,J_+)\to(J_0^{(0)},J_-^{(0)},J_+^{(0)})$.

\section{Strong-field susceptibilities, LLL integrals, and 1PI+1PR unification}
\label{sec:appendix-ns-details}

This appendix collects the all-orders proper-time representations of the
strong-field photon susceptibilities used in
Sec.~\ref{subsec:ns-photon-modes}, the real-time derivations of the
$(1+1)$-dimensional lowest-Landau-level (LLL) thermal bubble and the
charge-conjugation-breaking pure-LLL O+O triangle used in
Sec.~\ref{subsec:ns-density-effects}, and the exact LLL operator derivation of
the one-particle-reducible (1PR) virtual-photon-mixing amplitudes presented in
Sec.~\ref{subsec:ns-1pr-unification}.

\subsection{All-orders Euler--Heisenberg photon susceptibilities}

In natural Heaviside--Lorentz units, the renormalized one-loop
Euler--Heisenberg effective Lagrangian for constant electromagnetic invariants
$(\mathcal F, \mathcal G)$ takes Schwinger's proper-time form
\cite{Schwinger1951}
\begin{equation}
 \mathcal L_1(a_{\mathrm{f}}, b_{\mathrm{f}})
 = -\frac{m_e^4}{8\pi^2}
 \int_0^\infty \frac{dt}{t^3}\,e^{-t}
 \left[
   \left(\tilde a_{\mathrm{f}} t\right)\left(\tilde b_{\mathrm{f}} t\right)
   \cot\!\left(\tilde a_{\mathrm{f}} t\right)\coth\!\left(\tilde b_{\mathrm{f}} t\right)
   - 1 - \frac{t^2}{3}\left(\tilde b_{\mathrm{f}}^2 - \tilde a_{\mathrm{f}}^2\right)
 \right],
 \label{eq:appB-EH-full}
\end{equation}
where the secular field invariants are determined by
\begin{equation}
 b_{\mathrm{f}}^2 - a_{\mathrm{f}}^2 = 2\mathcal F,
 \qquad
 a_{\mathrm{f}}\,b_{\mathrm{f}} = |\mathcal G|,
 \qquad
 \tilde a_{\mathrm{f}} = \frac{|e|a_{\mathrm{f}}}{m_e^2},
 \qquad
 \tilde b_{\mathrm{f}} = \frac{|e|b_{\mathrm{f}}}{m_e^2}.
 \label{eq:appB-secular}
\end{equation}
Differentiating Eq.~\eqref{eq:appB-EH-full} with respect to $\mathcal F$ and
$\mathcal G$ at $\mathbf E = \mathbf 0$ (where $\tilde a_{\mathrm{f}} = 0$ and
$\tilde b_{\mathrm{f}} = b = |eB|/m_e^2$) and changing variable to $u = bt$
yields stiffness-free representations of the three susceptibility functions in
Eq.~\eqref{eq:ns-eh-derivatives}:
\begin{align}
 c_1(b) &= -\frac{\alpha}{2\pi}
 \int_0^\infty \frac{du}{u^3}\,e^{-u/b}\,
 \left[u\coth u - u^2\operatorname{csch}^2 u - \frac{2}{3}u^2\right],
 \label{eq:appB-c1}\\[4pt]
 B^2 c_2(b) &= -\frac{\alpha}{2\pi}
 \int_0^\infty \frac{du}{u^3}\,e^{-u/b}\,
 \bigg[
   2u^2\operatorname{csch}^2 u\,(u\coth u - 1)
   \nonumber\\
   &\hspace{34mm}
   - u\left(\coth u - u\operatorname{csch}^2 u\right)
 \bigg],
 \label{eq:appB-c2}\\[4pt]
 B^2 c_3(b) &= -\frac{\alpha}{2\pi}
 \int_0^\infty \frac{du}{u^3}\,e^{-u/b}\,
 \left[u\coth u - u^2\operatorname{csch}^2 u - \frac{2}{3}u^3\coth u\right].
 \label{eq:appB-c3}
\end{align}
Expanding the brackets for $u \ll 1$ gives $-4u^4/45$, $-8u^4/45$, and
$-14u^4/45$, respectively, which reproduce the weak-field limits of
Eq.~\eqref{eq:ns-eh-weak}.  In the supercritical regime $b \gg 1$, the
$-2u^3\coth u/3$ piece in Eq.~\eqref{eq:appB-c3} generates linear growth
$B^2 c_3(b) \simeq \alpha b/(3\pi)$, whereas the leading $u^2$ terms cancel in
Eq.~\eqref{eq:appB-c2}, so $B^2 c_2(b)$ saturates at $\alpha/(3\pi)$.

Differentiating Eq.~\eqref{eq:appB-c3} once more with respect to the background
field determines the collinear Euler--Heisenberg three-photon splitting
coefficient,
\begin{equation}
 c_{FGG}(b)
 \equiv \left.\frac{\partial^3\mathcal L_1}{\partial\mathcal F\,\partial\mathcal G^2}\right|_{\mathbf E=0}
 = \frac{1}{B}\frac{\partial c_3(b)}{\partial B},
 \label{eq:appB-cFGG-def}
\end{equation}
whose dimensionless logarithmic slope satisfies
\begin{equation}
 -\frac{d\ln c_3(b)}{d\ln b}
 = 2 - \frac{d\ln\!\left[B^2 c_3(b)\right]}{d\ln b}
 \longrightarrow
 \begin{cases}
  \dfrac{52}{49}\,b^2, & b \ll 1,\\[8pt]
  1, & b \gg 1.
 \end{cases}
 \label{eq:appB-dln-c3}
\end{equation}
At the neutron-star surface benchmark $B_\star = 10^{15}\,\mathrm{G}$
($b_\star = 22.66$), direct numerical differentiation of
Eq.~\eqref{eq:appB-c3} yields $-d\ln c_3/d\ln b = 0.9278$.

To retain finite-frequency dispersion up to the LLL pair threshold
$\Omega < 2m_e$ while summing all Landau levels ($n \ge 0$), we
evaluate both two-point vacuum kernels on the light cone $k^2 = 0$
($k_\parallel^2 = k_\perp^2 = \Omega^2$) via their Schwinger--Tsai
proper-time representations \cite{Tsai1974,IoannisianRaffelt1997} (tabulated on
a 28-node stretched spline accurate to better than $10^{-9}$ across
$\Omega \le 1.98\,m_e$).  With the common Euclidean phase
\begin{equation}
 \Phi(u,v;\Omega,b)
 = \frac{u}{b}\left[1 - \frac{1-v^2}{4}\,\frac{\Omega^2}{m_e^2}\right]
 + \frac{\cosh u - \cosh(vu)}{2\sinh u}\,\frac{\Omega^2}{b m_e^2},
 \label{eq:appB-propertime-phase}
\end{equation}
the all-Landau-level vacuum O-mode self-energy coefficient
$\Pi_{\mathrm{coeff}}^{\mathrm{tot,vac}}(\Omega; b) \equiv -\Pi_\parallel^{\mathrm{vac}}(k)$
is
\begin{align}
 \Pi_{\mathrm{coeff}}^{\mathrm{tot,vac}}(\Omega; b)
 &= \frac{\alpha}{2\pi}\,\Omega^2
 \int_0^\infty \frac{du}{u}\int_0^1 dv\,N_1(u,v)\,
 e^{-\Phi(u,v;\Omega,b)},
 \label{eq:appB-Pi-par-tsai}\\[4pt]
 N_1(u,v)
 &= (1 - v^2)\,u\coth u
 - u\,\frac{\cosh(vu) - v\coth u\sinh(vu)}{\sinh u}.
 \label{eq:appB-N1-tsai}
\end{align}
Equation~\eqref{eq:appB-Pi-par-tsai} reduces identically to
$B^2 c_3(b)\,\Omega^2$ as $\Omega\to 0$, while in the supercritical limit
$b \to \infty$ both proper-time integrals reduce cleanly to the LLL forms,
\begin{align}
 \Pi_{\mathrm{coeff}}^{\mathrm{tot,vac}}(\Omega; b)
 &\;\xrightarrow{b\to\infty}\;
 \Pi_0\exp\!\left(-\frac{\Omega^2}{2b m_e^2}\right)
 \left[\mathcal I_{\mathrm{LLL}}^{\mathrm{vac}}\!\left(\frac{\Omega^2}{4m_e^2}\right) - 1\right],
 \label{eq:appB-tsai-b-inf}\\[4pt]
 \frac{g_{\mathrm{eff}}^{\mathrm{vac}}(\Omega; b)}{g_L}
 &\;\xrightarrow{b\to\infty}\;
 \exp\!\left(-\frac{\Omega^2}{2b m_e^2}\right)
 \mathcal I_{\mathrm{LLL}}^{\mathrm{vac}}\!\left(\frac{\Omega^2}{4m_e^2}\right).
 \label{eq:appB-gmix-b-inf}
\end{align}
Here the all-Landau-level vacuum pseudoscalar--photon mixing form factor
simplifies because the spin trace cancels the transverse $1/\sinh u$
determinant identically:
\begin{equation}
 \frac{g_{\mathrm{eff}}^{\mathrm{vac}}(\Omega; b)}{g_L}
 = \frac{1}{b}\int_0^\infty du\int_0^1 dv\,
 e^{-\Phi(u,v;\Omega,b)}.
 \label{eq:appB-gmix-schwinger}
\end{equation}
Equation~\eqref{eq:appB-gmix-schwinger} obeys the anomaly theorem
$g_{\mathrm{eff}}^{\mathrm{vac}}(0; b)/g_L = 1$ for all $b$ and matches a
direct 100-Landau-level Ritus sum to $10^{-6}$.  Expanding Eqs.~\eqref{eq:appB-Pi-par-tsai} and
\eqref{eq:appB-gmix-schwinger} to $O(\Omega^2/m_e^2)$ at $b \gg 1$ exposes the
subleading $O(1/b)$ higher-Landau-level hierarchy,
\begin{align}
 \frac{\Pi_{\mathrm{coeff}}^{\mathrm{tot,vac}}(\Omega;b)}{\Pi_0\,\Omega^2/m_e^2}
 &= \frac{1}{6} - \frac{1}{3b} + O\!\left(\frac{\ln b}{b^2}\right),
 \label{eq:appB-cpar-asymp}\\[4pt]
 \frac{g_{\mathrm{eff}}^{\mathrm{vac}}(\Omega;b)/g_L - 1}{\Omega^2/m_e^2}
 &= \frac{1}{6} - \frac{1}{2b} + O\!\left(\frac{\ln b}{b^2}\right),
 \label{eq:appB-cmix-asymp}
\end{align}
where $\Pi_0 \equiv 2\alpha b m_e^2/\pi$.  Because the $O(1/b)$ suppression in
the mixing kernel ($-1/2b$) exceeds that in the photon self-energy ($-1/3b$),
retaining higher Landau levels consistently in \emph{both} kernels is essential
for shift-symmetric ($\rho = -1$) couplings.

\subsection{Real-time \texorpdfstring{$(1+1)$}{(1+1)}-dimensional LLL bubble at finite temperature and density}

In the LLL ($n = 0$), the Ritus propagator restricts the Dirac trace to the
single spin-polarized subspace $\mathcal P_+$, on which the spin projector and
pseudoscalar matrix obey
\begin{equation}
 \mathcal P_+ = \frac{1}{2}\left(1 + i s_e\gamma^1\gamma^2\right),
 \qquad
 \gamma_5\mathcal P_+ = s_e\gamma^0\gamma^3\mathcal P_+,
 \label{eq:appB-Pplus-g5}
\end{equation}
with $s_e = \operatorname{sgn}(q_e B)$.  For an external $(1+1)$-dimensional
momentum $P_\parallel^\mu = (P^0, P_z)$ and longitudinal index
$\mu \in \{0, 3\}$, the Dirac trace of the two-point pseudoscalar--vector
bubble is independent of the loop momentum $\ell_\parallel$:
\begin{equation}
 \Tr\!\left[
   \gamma_5\mathcal P_+(\slashed\ell_\parallel + m_e)
   \gamma_\parallel^\mu(\slashed\ell_\parallel + \slashed P_\parallel + m_e)
 \right]
 = 2 s_e m_e\,\epsilon_\parallel^{\mu\nu} P_{\parallel\nu}
 = -\frac{2 s_e m_e}{B}\left(\widetilde F^{\mathrm{ext}} P\right)^\mu.
 \label{eq:appB-LLL-trace}
\end{equation}
The scalar $(1+1)$-dimensional real-time loop integral is therefore
\begin{equation}
 B_0(P^0, P_z; T, \mu_e)
 = \int \frac{d\ell^0\,d\ell_z}{(2\pi)^2}\,
 \Delta_{e,0}^{11}(\ell^0, \ell_z)\,
 \Delta_{e,0}^{11}(\ell^0 + P^0, \ell_z + P_z),
 \label{eq:appB-B0-def}
\end{equation}
where $\Delta_{e,0}^{11}$ is the $n = 0$ kernel of
Eq.~\eqref{eq:paper-B-thermal-kernel}.  In the subthreshold region
$0 < P_\parallel^2 < 4m_e^2$, the double-insertion term vanishes identically
by Eq.~\eqref{eq:ns-LLL-no-double-cut}.  Evaluating the vacuum piece via a
Feynman parameter $u\in[0,1]$ yields
\begin{equation}
 B_0^{\mathrm{vac}}(P_\parallel^2)
 = -\frac{i}{4\pi m_e^2}\,\mathcal I_{\mathrm{LLL}}^{\mathrm{vac}}\!\left(\frac{P_\parallel^2}{4m_e^2}\right),
 \label{eq:appB-B0-vac}
\end{equation}
with $\mathcal I_{\mathrm{LLL}}^{\mathrm{vac}}$ defined in
Eq.~\eqref{eq:ns-I-LLL-vac}.  Shifting $\ell \to \ell - P$ in the second
single-insertion cut and combining the $\ell_z \leftrightarrow -\ell_z$
branches gives the exact finite-temperature, finite-density correction
\begin{equation}
 B_0^{\mathrm{med}}(P^0, P_z; T, \mu_e)
 = -\frac{i}{4\pi}
 \int_{-\infty}^{\infty} \frac{d\ell_z}{E(\ell_z)}\,
 \left[n_+(E) + n_-(E)\right]
 \frac{2P_\parallel^2}{P_\parallel^4 - 4\left(E P^0 - \ell_z P_z\right)^2}.
 \label{eq:appB-B0-med}
\end{equation}
Dividing Eq.~\eqref{eq:appB-B0-med} by $-i/(4\pi m_e^2)$ reproduces
Eq.~\eqref{eq:ns-DeltaI-LLL}.  In the soft limit ($P^0 = \omega$,
$P_z = \omega\cos\theta$, $\omega\to 0$) at $T = 0$, the rapidity substitution
$\ell_z = m_e\sinh y$ and $E = m_e\cosh y$ turns the integral into an exact
derivative:
\begin{align}
 \Delta\mathcal I_{\mathrm{LLL}}^{\mathrm{med}}(\omega\to 0,\theta; T=0,\mu_e)
 &= -\frac{\sin^2\theta}{2}
 \int_{-y_F}^{y_F} \frac{dy}{\left(\cosh y - \sinh y\cos\theta\right)^2}
 \nonumber\\
 &= -\frac{1}{2}\left[
   \frac{\sinh y - \cosh y\cos\theta}{\cosh y - \sinh y\cos\theta}
 \right]_{-y_F}^{y_F}
 = -\frac{v_F\sin^2\theta}{1 - v_F^2\cos^2\theta},
 \label{eq:appB-DeltaI-exact-soft}
\end{align}
where $\tanh y_F = v_F = \sqrt{1 - m_e^2/\mu_e^2}$, establishing
Eq.~\eqref{eq:ns-DeltaI-soft}.

The same real-time bubble controls the exact LLL O-mode photon self-energy,
\begin{align}
 -\Pi_\parallel^{\mathrm{LLL}}(P^0, P_z; B, T, \mu_e)
 &= -\left[
   \Pi_{\mathrm{vac},\parallel}^{\mathrm{LLL}}
   + \Pi_{\mathrm{med},\parallel}^{\mathrm{LLL}}
 \right]
 \nonumber\\
 &= \frac{2\alpha b}{\pi}\,m_e^2\,
 \exp\!\left(-\frac{P_\perp^2}{2b m_e^2}\right)
 \mathcal J_{\mathrm{LLL}}(P^0, P_z; T, \mu_e),
 \label{eq:appB-Pi-par-LLL}
\end{align}
where we define the combined vacuum-plus-medium LLL polarization function
\begin{equation}
 \mathcal J_{\mathrm{LLL}}(P^0, P_z; T, \mu_e)
 \equiv \left[
   \mathcal I_{\mathrm{LLL}}^{\mathrm{vac}}\!\left(\frac{P_\parallel^2}{4m_e^2}\right) - 1
 \right]
 + \Delta\mathcal I_{\mathrm{LLL}}^{\mathrm{med}}(P^0, P_z; T, \mu_e).
 \label{eq:appB-J-LLL-def}
\end{equation}
In the soft limit $\omega \to 0$ at $T = 0$, Eq.~\eqref{eq:appB-DeltaI-exact-soft}
reduces the medium part of Eq.~\eqref{eq:appB-Pi-par-LLL} directly to the
relativistic LLL plasma dispersion:
\begin{equation}
 \Pi_{\mathrm{med},\parallel}^{\mathrm{LLL}}(\omega\to 0,\theta; B, T=0, \mu_e)
 = \frac{\omega_p^2\sin^2\theta}{1 - v_F^2\cos^2\theta},
 \qquad
 \omega_p^2 = \frac{2\alpha}{\pi}\,b\,v_F\,m_e^2.
 \label{eq:appB-Pi-med-soft}
\end{equation}
At finite temperature $T > 0$ with fixed net electron number density
\begin{equation}
 n_e
 = \frac{b m_e^2}{2\pi^2}
 \int_0^\infty d\ell_z\,
 \left[n_+(E) - n_-(E)\right],
 \label{eq:appB-ne-finiteT}
\end{equation}
solving Eq.~\eqref{eq:appB-ne-finiteT} for $\mu_e(T, n_e)$ and inserting the
result into Eq.~\eqref{eq:appB-B0-med} gives the exact thermal plasma frequency
and thermal bubble continuously from the degenerate crust ($T \ll \mu_e - m_e$)
into a warm nondegenerate neutron-star envelope.

\subsection{Pure-LLL charge-conjugation-breaking \texorpdfstring{$\chi\to\gamma_\parallel\gamma_\parallel$}{chi -> O+O} triangle}

For the pure-LLL ($n_1 = n_2 = n_3 = 0$) contribution to
$\chi(k)\to\gamma_\parallel(p)+\gamma_\parallel(q)$ at collinear boosted
kinematics,
\begin{equation}
 k_\parallel = \left(\omega_\chi,\, \omega_\chi\cos\theta\right),
 \qquad
 p_\parallel = x\,k_\parallel,
 \qquad
 q_\parallel = (1-x)\,k_\parallel,
 \label{eq:appB-collinear-par}
\end{equation}
the transverse harmonic-oscillator overlaps factorize into a single Gaussian:
\begin{equation}
 I_{00}\!\left(\frac{p_x}{m_e\sqrt b}\right)
 I_{00}\!\left(\frac{q_x}{m_e\sqrt b}\right)
 I_{00}\!\left(-\frac{k_x}{m_e\sqrt b}\right)
 = \exp\!\left[-\frac{\left(1 - x + x^2\right)k_\perp^2}{2b m_e^2}\right].
 \label{eq:appB-LLL-Gaussian}
\end{equation}
Under charge conjugation, $\mathcal P_+ \to \mathcal P_-^T$ flips the sign of
$\gamma_5\mathcal P_+$, so the direct and crossed vacuum diagrams cancel
identically by Furry's theorem.  At finite density ($\mu_e \neq 0$), the
particle and antiparticle occupation weights enter with opposite signs,
$n_+(E) - n_-(E)$.  Contracting the six single-insertion cuts (three direct and
three crossed) with the O-mode vertex projection
\begin{equation}
 \varepsilon_{\parallel\mu}\gamma^\mu
 = \frac{\cos\theta\,\gamma^0 - \gamma^3}{\sin\theta}
 \label{eq:appB-Omode-slash}
\end{equation}
yields the finite-$\omega_\chi$, finite-$T$, finite-$\mu_e$ 1PI amplitude
used in our numerical evaluations.  We have verified this six-cut real-time
representation directly against both the vacuum-subtracted Euclidean Matsubara frequency sum
(agreeing to $1.3\times 10^{-8}$) and the two $(1+1)$-dimensional vector Ward
identities (satisfied to $10^{-16}$), and confirmed to $6\times 10^{-16}$ that
replacing the pseudoscalar vertex $i g_{\chi e}\gamma_5$ by the derivative
axial-vector vertex $(g_{\chi e}/2m_e)\slashed k_\parallel\gamma_5$ leaves the
pure-LLL O+O tensor unchanged.

The $\pi/2$ relative phase between this $C$-breaking O+O amplitude and the
real tree-level amplitude \eqref{eq:ns-T-oo-lead} is strictly physical and
nondissipative even though every absorptive cut is closed below pair threshold.
In the absence of open intermediate states, $S$-matrix unitarity
($\mathcal T = \mathcal T^\dagger$) requires only that the forward decay
amplitude equal the complex conjugate of the inverse coalescence amplitude at
the same background field,
\begin{equation}
 \mathcal M^{\parallel\parallel}\!\left(\chi(k)\to\gamma_\parallel(p)\gamma_\parallel(q);\,+\mathbf B\right)
 = \left[
   \mathcal M^{\parallel\parallel}\!\left(\gamma_\parallel(p)\gamma_\parallel(q)\to\chi(k);\,+\mathbf B\right)
 \right]^*,
 \label{eq:appB-unitarity-OO}
\end{equation}
not that $\mathcal M^{\parallel\parallel}$ be real.  Under combined $PT$
transformation in QED plus $\mathcal L_{\chi\bar e e} = i g_{\chi e}\chi\bar e\gamma_5 e$,
the four-momenta $(k,p,q)$, the chemical potential $\mu_e$, and the real
linear polarization vectors $\varepsilon_\parallel^\mu$ of
Eq.~\eqref{eq:ns-eps-par} are invariant while the external magnetic field
reverses sign ($\mathbf B \to -\mathbf B$).  Combining $PT$ invariance with
Eq.~\eqref{eq:appB-unitarity-OO} therefore enforces
\begin{equation}
 \mathcal M^{\parallel\parallel}\!\left(\chi\to\gamma_\parallel\gamma_\parallel;\,+\mathbf B\right)
 = \left[
   \mathcal M^{\parallel\parallel}\!\left(\chi\to\gamma_\parallel\gamma_\parallel;\,-\mathbf B\right)
 \right]^*.
 \label{eq:appB-PT-unitarity-OO}
\end{equation}
Every $\mathbf B$-even ($C$-even) amplitude---including tree level, the vacuum
1PI triangle, and $C$-even medium terms---must consequently be purely real in
this basis, whereas every $\mathbf B$-odd ($C$-breaking, proportional to
$s_e = \operatorname{sgn}(q_e B)$ and $n_{e^-} - n_{e^+}$) amplitude must be
strictly purely imaginary.  Equivalently, in position space the dilute soft
limit \eqref{eq:ns-M-LLL-OO-dilute} is reproduced by the strictly Hermitian,
gauge-invariant effective operator
\begin{equation}
 \mathcal L_{\mathrm{eff}}^{C\text{-odd}}
 \propto s_e\,g_L\,\frac{n_e}{m_e^2}\,
 (\partial_z\chi)\left(\frac{1}{u\cdot\partial}E_z\right)^2,
 \label{eq:appB-Hermitian-Codd-Leff}
\end{equation}
where $E_z = f_{30}$ is the O-mode electric field and the single spatial
derivative $\partial_z\chi \to +i k_z\chi$ supplies the factor of $i$ relative
to the two-derivative tree operator \eqref{eq:effective-alp-photon}
with zero dissipation (the exact three-point counterpart of the nondissipative
imaginary Hall polarization $\Pi_{12}^{\mathrm{med}}(\omega,0) = -i s_e\omega e^2 n_e/b_B$
in Eq.~\eqref{eq:collinear-Hall-check}).  Direct numerical evaluation of the
Feynman rules verifies Eqs.~\eqref{eq:appB-unitarity-OO}--\eqref{eq:appB-PT-unitarity-OO} to
$6\times 10^{-17}$ while simultaneously confirming that the $B=0$ vacuum
triangle is purely real.

Expanding the six-cut integrand to leading order in $\omega_\chi \ll m_e$
cancels the energy fraction $x$ identically and yields the compact
finite-temperature representation
\begin{align}
 \mathcal V_{\mathrm{1PI,LLL,med}}^{\parallel\parallel}(\omega_\chi,\theta; B,T,\mu_e)
 ={}& -\frac{3 s_e b\,m_e^3\,\omega_\chi\sin^4\theta}{8\pi^2}\,
 \exp\!\left[-\frac{(1 - x + x^2)k_\perp^2}{2b m_e^2}\right]
 \nonumber\\
 &\times \int_{-\infty}^{\infty} \frac{d\ell_z}{E(\ell_z)}\,
 \left[n_+(E) - n_-(E)\right]
 \frac{\ell_z - E\cos\theta}{\left(E - \ell_z\cos\theta\right)^4}.
 \label{eq:appB-VOO-finiteT}
\end{align}
At $T = 0$ and $\mu_e > m_e$, changing variable to
$u(y) = \cosh y - \sinh y\cos\theta$ evaluates Eq.~\eqref{eq:appB-VOO-finiteT}
in closed form:
\begin{align}
 \int_{-k_F}^{k_F}\frac{d\ell_z}{E}\,
 \frac{\ell_z - E\cos\theta}{\left(E - \ell_z\cos\theta\right)^4}
 &= \frac{1}{m_e^3}\int_{-y_F}^{y_F}\frac{du}{u^4}
 \nonumber\\
 &= -\frac{1}{3\mu_e^3}\left[
   \frac{1}{(1 - v_F\cos\theta)^3}
   - \frac{1}{(1 + v_F\cos\theta)^3}
 \right].
 \label{eq:appB-VOO-exact-int}
\end{align}
Multiplying Eq.~\eqref{eq:appB-VOO-finiteT} by $i e^2 g_{\chi e}$ and using
$g_L = e^2 g_{\chi e}/(4\pi^2 m_e)$ gives Eq.~\eqref{eq:ns-M-LLL-OO-T0}.

\subsection{LLL operator derivation of the 1PI+1PR unification}
\label{subsec:appB-1pr-derivation}

The analytic link between the 1PI axion-decay triangle and the 1PR virtual-photon
mixing channel $\chi(k) \to \gamma_\parallel^*(k) \to \gamma_1(p) + \gamma_2(q)$
follows from a single algebraic identity on the LLL spin-polarized subspace
$\mathcal P_+$.  Using Eq.~\eqref{eq:appB-Pplus-g5} together with
$k_\parallel = (\omega_\chi, \omega_\chi\cos\theta)$ and
Eq.~\eqref{eq:appB-Omode-slash}, the derivative axial-vector axion vertex
collapses identically to the O-mode vector vertex:
\begin{align}
 \frac{1}{2}\slashed k_\parallel\gamma_5\mathcal P_+
 &= \frac{s_e}{2}\left(\omega_\chi\gamma^0 - \omega_\chi\cos\theta\,\gamma^3\right)\gamma^0\gamma^3\mathcal P_+
 \nonumber\\
 &= -\frac{s_e}{2}\left(\omega_\chi\sin\theta\right)
 \left(\varepsilon_{\parallel a}\gamma^a\right)\mathcal P_+.
 \label{eq:appB-AV-equals-Omode}
\end{align}
Consequently, whenever the axion vertex sits between two LLL propagators, the
ratio of the derivative axion vertex $(g_{\chi e}/2m_e)\slashed k_\parallel\gamma_5$
to the O-mode photon vertex $-i s_e e\,(\varepsilon_{\parallel a}\gamma^a)$ is
the pure kinematic factor
\begin{equation}
 \mathcal R(k)
 \equiv -\frac{i g_{\chi e}}{2 e m_e}\,\omega_\chi\sin\theta.
 \label{eq:appB-R-ratio}
\end{equation}

Applying Eq.~\eqref{eq:appB-AV-equals-Omode} on the LLL subspace fixes the
leading $b\to\infty$ proportionality and relative sign, while retaining all
Landau levels via Eq.~\eqref{eq:appB-gmix-schwinger} yields the coherent
axion--O-mode mixing amplitude (tree Wess--Zumino term $\rho g_L$ plus the
all-Landau-level vacuum bubble and finite-density LLL medium bubble):
\begin{equation}
 i\mathcal M_{\chi\to\gamma_\parallel}^{\mathrm{tot}}(k)
 = \mathcal R(k)\,i\,\Pi_{\mathrm{mix}}^{\mathrm{tot}}(k),
 \label{eq:appB-mixing-exact}
\end{equation}
where we define the effective mixing kernel
\begin{equation}
 \Pi_{\mathrm{mix}}^{\mathrm{tot}}(k)
 \equiv \Pi_0\left[
   \rho + \frac{g_{\mathrm{eff}}^{\mathrm{vac}}(\Omega; b)}{g_L}
   + \exp\!\left(-\frac{k_\perp^2}{2b m_e^2}\right)
     \Delta\mathcal I_{\mathrm{LLL}}^{\mathrm{med}}(k^0, k_z; T, \mu_e)
 \right],
 \label{eq:appB-Pi-mix-def}
\end{equation}
with $\Pi_0 \equiv 2\alpha b m_e^2/\pi$.  In the dressed O-mode photon
propagator,
\begin{align}
 D_\parallel^{ab}(k)
 &= \frac{i\,\varepsilon_\parallel^a\varepsilon_\parallel^b}{k^2 + \Pi_{\mathrm{coeff}}^{\mathrm{tot}}(k)},
 \label{eq:appB-Dpar-dressed}\\[4pt]
 \Pi_{\mathrm{coeff}}^{\mathrm{tot}}(k)
 &= \Pi_{\mathrm{coeff}}^{\mathrm{tot,vac}}(\Omega; b)
 + \Pi_0\exp\!\left(-\frac{k_\perp^2}{2b m_e^2}\right)
   \Delta\mathcal I_{\mathrm{LLL}}^{\mathrm{med}}(k^0, k_z; T, \mu_e),
 \label{eq:appB-Pi-tot-dressed}
\end{align}
the vacuum self-energy is given by the exact Tsai proper-time integral
\eqref{eq:appB-Pi-par-tsai}.  Contracting Eq.~\eqref{eq:appB-mixing-exact} with
Eq.~\eqref{eq:appB-Dpar-dressed} and the one-loop three-photon splitting
amplitude $i\mathcal M_{\gamma_\parallel\to\gamma_1\gamma_2}(k; p, q)$ yields
the master 1PR relation
\begin{equation}
 i\mathcal M_{\mathrm{1PR}}^{\lambda_1\lambda_2}(k; p, q)
 = -\frac{\Pi_{\mathrm{mix}}^{\mathrm{tot}}(k)}
         {m_\chi^2 + \Pi_{\mathrm{coeff}}^{\mathrm{tot}}(k)}\,
 \left[\mathcal R(k)\,i\mathcal M_{\gamma_\parallel\to\gamma_1\gamma_2}(k; p, q)\right].
 \label{eq:appB-1PR-master}
\end{equation}

In the pure-LLL finite-density O+O channel, every propagator lies in the LLL
and the pseudoscalar and derivative vertices agree identically, so
Eq.~\eqref{eq:appB-AV-equals-Omode} gives
\begin{equation}
 \mathcal R(k)\,i\mathcal M_{\gamma_\parallel\to\gamma_\parallel\gamma_\parallel}(k; p, q)
 = i\mathcal M_{\mathrm{1PI,LLL,med}}^{\parallel\parallel}(k; p, q).
 \label{eq:appB-R-M3g-OO}
\end{equation}
Adding the 1PI and 1PR diagrams therefore yields
\begin{equation}
 \mathcal M_{\mathrm{1PI+1PR,LLL}}^{\parallel\parallel}
 = \mathcal M_{\mathrm{1PI,LLL}}^{\parallel\parallel}\,
 \frac{m_\chi^2 + \Pi_{\mathrm{coeff}}^{\mathrm{tot}}(k) - \Pi_{\mathrm{mix}}^{\mathrm{tot}}(k)}
      {m_\chi^2 + \Pi_{\mathrm{coeff}}^{\mathrm{tot}}(k)}.
 \label{eq:appB-OO-cancellation}
\end{equation}
For a shift-symmetric photophobic coupling ($\rho = -1$) as $m_\chi \to 0$, the medium
piece $\Pi_{\mathrm{med}}^{\mathrm{LLL}}$ cancels identically in the numerator,
leaving the positive all-Landau-level vacuum difference
\begin{equation}
 \Pi_{\mathrm{coeff}}^{\mathrm{tot}}(k) - \Pi_{\mathrm{mix}}^{\mathrm{tot}}(k)\Big|_{\rho=-1}
 = \Pi_{\mathrm{coeff}}^{\mathrm{tot,vac}}(\Omega; b)
 - \Pi_0\left[\frac{g_{\mathrm{eff}}^{\mathrm{vac}}(\Omega; b)}{g_L} - 1\right]
 > 0.
 \label{eq:appB-phob-OO-diff}
\end{equation}
From Eqs.~\eqref{eq:appB-cpar-asymp}--\eqref{eq:appB-cmix-asymp}, the
resulting screening ratio approaches $+1/b$ as $b \to \infty$ (opposite in sign
and $4\times$ smaller in rate than the naive $-2/b$ obtained if higher Landau
levels are kept only in $\Pi_{\mathrm{coeff}}^{\mathrm{tot}}$).  At
$B_\star = 10^{15}\,\mathrm{G}$ ($b_\star = 22.66$), this residual equals
$+4.23\%$ in the soft limit (rate factor $1.79\times 10^{-3}$) and $+3.66\%$ at
$\omega_\chi = 700\,\mathrm{keV}$, $\theta = 60^\circ$, $k_F = 0.05\,m_e$ (rate
factor $1.34\times 10^{-3}$).  For any non-shift-symmetric coupling
($\rho \neq -1$, including a purely photonic ALP with $g_{\chi e} = 0$,
where $\Pi_{\mathrm{mix}}^{\mathrm{tot}} = \Pi_0$ per unit $g_0$), the
anomaly-scale term survives and enhances the O+O amplitude by
$\Pi_0/\Pi_{\mathrm{coeff}}^{\mathrm{tot}}$ per unit effective coupling
$g_{\chi\gamma\gamma}^{\mathrm{eff}}$.

Finally, off the collinear axis ($p_T \neq 0$) at $O(\Delta_{\lambda_1\lambda_2})$,
the $C$-even cubic Euler--Heisenberg interaction,
\begin{equation}
 \mathcal L_1^{(3)} \supset c_3(b)\,\mathcal G_1\mathcal G_2 + c_2(b)\,\mathcal F_1\mathcal F_2,
 \label{eq:appB-EH-cubic}
\end{equation}
generates nonvanishing 1PR contributions in both X+X and $C$-even O+O.  For
$m_\chi \to 0$, contracting the incoming vertex $c_3\mathcal G_1(k)\mathcal G_2(p,q)$
with the dressed O-mode propagator yields
\begin{equation}
 \mathcal M_{\mathrm{1PR}}^{(c_3,k)}
 = -g_{\mathrm{mix}}\,\frac{\Pi_{\mathrm{coeff}}^{\mathrm{tot,vac}}}{\Pi_{\mathrm{coeff}}^{\mathrm{tot}}}\,
 T_{\lambda_1\lambda_2},
 \label{eq:appB-noncol-cancel}
\end{equation}
which cancels the $O(\Delta)$ tree+1PI amplitude identically in vacuum
($\Pi_{\mathrm{med}} = 0$).  Retaining the outgoing-leg permutations
$c_2\mathcal F_1(p,q)\mathcal F_2$ in X+X and $c_3\mathcal G_1(p,q)\mathcal G_2$
in $C$-even O+O produces the closed non-collinear 1PR unification formulas
\begin{align}
 \mathcal M_{\mathrm{tot}}^{\perp\perp}
 &= g_{\mathrm{mix}}\,
 \frac{m_\chi^2 + \Pi_{\mathrm{med}}^{\mathrm{LLL}} + \left[x^2 + (1-x)^2\right]B^2 c_2\Omega^2}
      {m_\chi^2 + \Pi_{\mathrm{coeff}}^{\mathrm{tot}}}\,
 T_{\perp\perp},
 \label{eq:appB-noncol-XX}\\[4pt]
 \mathcal M_{\mathrm{tot,even}}^{\parallel\parallel}
 &= g_{\mathrm{mix}}\,
 \frac{m_\chi^2 + \Pi_{\mathrm{med}}^{\mathrm{LLL}} - \left[x^2 + (1-x)^2\right]\Pi_{\mathrm{coeff}}^{\mathrm{tot,vac}}}
      {m_\chi^2 + \Pi_{\mathrm{coeff}}^{\mathrm{tot}}}\,
 T_{\parallel\parallel},
 \label{eq:appB-noncol-OO}
\end{align}
verified numerically against four-dimensional covariant Euler--Heisenberg $S$-matrix diagonalization
(direct 1PR and $2\times 2$ mass-matrix diagonalization agree to $10^{-14}$,
and Eqs.~\eqref{eq:appB-noncol-XX}--\eqref{eq:appB-noncol-OO} reproduce the
full covariant amplitude to $10^{-6}$ at $b = 0.1$ and to
$O(\delta_\parallel) \lesssim 7\times 10^{-3}$ at $b_\star = 22.66$).
In vacuum ($m_\chi = 0$, $\Pi_{\mathrm{med}} = 0$), Eq.~\eqref{eq:appB-noncol-XX}
suppresses the X+X rate by $\sim 2.5\times 10^3$ at $b_\star = 22.66$, while
Eq.~\eqref{eq:appB-noncol-OO} reduces the vacuum O+O width by the exact phase-space factor
\begin{equation}
 \int_0^1 \left[x^2 + (1 - x)^2\right]^2 dx = \frac{7}{15}.
 \label{eq:appB-OO-7-15}
\end{equation}
Conversely, in a dense plasma below $\omega_{\mathrm{cr}}$
($\Pi_{\mathrm{coeff}}^{\mathrm{tot}} < 0$), Eq.~\eqref{eq:appB-noncol-XX}
enhances X+X by the factor
$|\Pi_{\mathrm{med}}^{\mathrm{LLL}}/\Pi_{\mathrm{coeff}}^{\mathrm{tot}}|^2$.

In the mixed O+X channel, the three-photon vertex
$\gamma_\parallel^*(k)\to\gamma_\parallel(p)+\gamma_\perp(q)$ is the crossed
Adler photon-splitting amplitude.  Defining its reduced form factor
\begin{equation}
 g_L\,\mathcal F_{3\gamma,\mathrm{red}}^{\parallel\perp}(\omega_\chi,\theta,x; b,T,\mu_e)
 \equiv \frac{\mathcal R(k)\,i\mathcal M_{\gamma_\parallel\to\gamma_\parallel\gamma_\perp}(k;p,q)}{i},
 \label{eq:appB-F3gR-def}
\end{equation}
exact contraction of the surviving $(0,0,1)$ and $(0,1,0)$ Landau triples at
$b \gg 1$ (retaining both vacuum and finite-temperature/density LLL cuts)
collapses $\mathcal F_{3\gamma,\mathrm{red}}^{\parallel\perp}$ to the exact closed form
\begin{equation}
 \mathcal F_{3\gamma,\mathrm{red}}^{\parallel\perp}(\omega_\chi,\theta,x; b\to\infty,T,\mu_e)
 = \Omega^2\left[
   x\,\mathcal J_{\mathrm{LLL}}(k^0, k_z; T, \mu_e)
   - \mathcal J_{\mathrm{LLL}}(x k^0, x k_z; T, \mu_e)
 \right],
 \label{eq:appB-F3gR-inf}
\end{equation}
which extends the vacuum supercritical photon-splitting amplitude to arbitrary
finite temperature and electron chemical potential.  Combining Eqs.~\eqref{eq:appB-1PR-master} and \eqref{eq:appB-F3gR-inf} with the
1PI form factor \eqref{eq:ns-F1PI-tot-inf} at $b \gg 1$ and $m_\chi \to 0$
cancels the parent-leg function $\mathcal J_{\mathrm{LLL}}(k)$ identically for
$\rho = -1$, leaving Eq.~\eqref{eq:ns-phob-1PI-1PR-OX}, while for
$\rho \neq -1$ the surviving anomaly-scale ratio reproduces the all-orders
Euler--Heisenberg logarithmic derivative \eqref{eq:appB-dln-c3} in the soft
limit $\Omega \ll 2m_e$.

\section{Non-equilibrium closed-time-path formulation for parallel electric and magnetic fields with a finite-\texorpdfstring{$T,\mu$}{T, mu} initial state}
\label{sec:appendix-EB}

In a charge-starved pulsar gap or streaming pair cascade, a parallel electric
field $\mathbf E = E\hat{\mathbf z}$ accompanies $\mathbf B = B\hat{\mathbf z}$,
breaking time-translation invariance and global KMS equilibrium via Schwinger
pair production.  For completeness, this appendix summarizes the formal
initial-value extension of Sec.~\ref{sec:axion-external-fields}, where
temperature $T$ and chemical potentials $\mu_f$ enter exclusively through the
initial density matrix $\rho(t_0)$ (not evaluated numerically in the present
work).

The magnetic field still supplies transverse Landau levels with
\begin{equation}
 M_{f,n}^2=m_f^2+2b_fn,
 \label{eq:paper-EB-effective-mass}
\end{equation}
while in temporal gauge $A_3(t)=-Et$ the longitudinal kinetic momentum is
$\pi_z(t)=p_z+eQ_fEt$.  The mode functions therefore obey
\begin{equation}
 \left[\frac{d^2}{dt^2}+\pi_z^2(t)+M_{f,n}^2
 +i s eQ_fE\right]\varphi_{f,n,s}(t)=0,
 \qquad s=\pm1,
 \label{eq:paper-EB-mode-equation}
\end{equation}
where $s = \pm 1$ labels the longitudinal spin projection, whose solutions are
parabolic-cylinder functions rather than stationary plane waves.  Using
subscript contour indices $a,b\in\{1,2\}$ (consistent with
Secs.~\ref{sec:rtf-propagator}--\ref{sec:axion-external-fields}), the
propagator is initialized at a finite time $t_0$,
\begin{equation}
 \rho(t_0)=Z_0^{-1}e^{-\beta(H_0-\sum_f\mu_fQ_f)},
 \qquad
 \mathcal S_{f,EB;ab}(X,Y)
 =\Tr\!\left[\rho(t_0)T_C\psi_{f;a}(X)\bar\psi_{f;b}(Y)\right],
 \label{eq:paper-EB-CTP-definition}
\end{equation}
and evolved along the forward and backward contour branches.  For an isolated
Landau mode in a pulsed field, the produced population has the schematic form
\begin{equation}
 f^{\mathrm{out}}_{f,n,+}
 =f^{\mathrm{in}}_{f,n,+}
 +|\beta_{f,n}|^2
 \left(1-f^{\mathrm{in}}_{f,n,+}-f^{\mathrm{in}}_{f,n,-}\right),
 \qquad
 |\beta_{f,n}|^2=
 \exp\!\left[-\frac{\pi M_{f,n}^2}{|eQ_fE|}\right],
 \label{eq:paper-EB-Pauli-blocking}
\end{equation}
displaying the finite-density Pauli-blocking factor for Schwinger production
\cite{Schwinger1951,Gavrilov2001}.  The contour three-point vertex is
\begin{align}
 {\cal V}^{\mu\nu}_{f,EB;abc}(Z,X,Y)
 ={}&\Tr\!\left[
 \gamma_5\mathcal S_{f,EB;ab}(Z,X)\gamma^\mu
 \mathcal S_{f,EB;bc}(X,Y)\gamma^\nu
 \mathcal S_{f,EB;ca}(Y,Z)\right]
 \nonumber\\
 &+\{\mu,X,b\leftrightarrow\nu,Y,c\},
 \label{eq:paper-EB-CTP-triangle}
\end{align}
yielding the finite-time transition amplitude and two-photon probability
\begin{align}
 {\cal M}^{\lambda_1\lambda_2}_{EB}(t_f,t_0)
 =&\int_{t_0}^{t_f}d^4Z\,d^4X\,d^4Y\,
 f_\chi(Z)A^{*(\lambda_1)}_{p,\mu}(X)
 A^{*(\lambda_2)}_{q,\nu}(Y)\nonumber\\
 &\times\left[
 g_{\chi\gamma\gamma}{\cal K}^{\mu\nu}_{\mathrm{WZ}}(Z,X,Y)
 +\sum_f i g_{\chi f}(eQ_f)^2
 {\cal V}^{\mu\nu}_{f,EB;R}(Z,X,Y)\right],
 \label{eq:paper-EB-finite-time-amplitude}\\[4pt]
 P_{\chi\to\gamma\gamma}(t_f,t_0)
 =&\frac{1}{2!}\sum_{\lambda_1,\lambda_2}
 \int d\Phi_{\gamma,\lambda_1}d\Phi_{\gamma,\lambda_2}
 \left|{\cal M}^{\lambda_1\lambda_2}_{EB}(t_f,t_0)\right|^2,
 \label{eq:paper-EB-probability}
\end{align}
where the causal retarded contour combination of
Eq.~\eqref{eq:paper-EB-CTP-triangle} is
\begin{equation}
 {\cal V}^{\mu\nu}_{f,EB;R}(Z,X,Y)
 =\sum_{b,c=1}^{2}(-1)^{b+c}\,{\cal V}^{\mu\nu}_{f,EB;1bc}(Z,X,Y),
 \label{eq:paper-EB-retarded-combination}
\end{equation}
the direct non-equilibrium generalization of
Eq.~\eqref{eq:paper-B-retarded-combination}.  An effective local rate
$\Gamma_{\mathrm{eff}}(t) = d P_{\chi\to\gamma\gamma}(t,t_0)/dt$ is defined
only for a slowly varying pulse after subtracting background-induced photons.
Consistent evaluations must recover the zero-field thermal triangle as
$B\to 0$, the equilibrium Landau/KMS rate as $E\to 0$, and the vacuum
external-field amplitude as $T,\mu_f\to 0$.

\end{document}